\documentclass[11pt,a4paper]{amsart}
\usepackage{amsmath,amssymb}
\usepackage[a4paper,margin=27mm]{geometry}
\usepackage[T1]{fontenc}
\usepackage{lmodern,mathrsfs,hyperref}
\newtheorem{theorem}{Theorem}
\newtheorem{lemma}{Lemma}
\newtheorem{proposition}{Proposition}
\newtheorem{remark}{Remark}
\newtheorem{corollary}{Corollary}

\begin{document}
\title[Ergodicity, spectral gaps, and Schatten asymptotics]{Universal Ergodicity, Spectral Gaps, and Schatten Asymptotics on the Noncommutative Two-Torus}
\author{Mahouton Norbert Hounkonnou}
\email{norbert.hounkonnou@cipma.uac.bj}
\email{hounkonnou@yahoo.fr}
\address{International Chair in Mathematical Physics and Applications (ICMPA--UNESCO Chair), University of Abomey-Calavi, 072 BP 50, Cotonou, Benin}
\date{8 December 2026}
\begin{abstract}
We establish ergodicity of the quantum Markov dynamics associated with a two-parameter family of inner-perturbed Fourier derivations on rotation algebras at every real deformation. An exact Bessel representation of the overlap of their kernels yields uniform Poincar\'e inequalities on bounded parameter sets and global spectral gaps at fixed rational deformation. Rational limiting singular values depend on the denominator parity, whereas irrational anisotropic limits yield an elliptic spectral density, moment asymptotics and a counting law. In balanced commutative scaling $S\theta_S\to c$ as $S\to\infty$, the limiting overlap is Hilbert--Schmidt exactly when $4\pi|c|<1$. Nevertheless, convergence holds in every fixed Schatten class of order $p>2$, and the limiting overlap is strictly contractive. The regularized determinant has a positive limit and the asymptotic spectral gap is bounded below by $(1+16\pi^2c^2)^{-1}$. These estimates imply exponential relaxation of the associated quantum Markov semigroup.
\end{abstract}
\maketitle
\section{Introduction}
The noncommutative two-torus is a basic setting in which
Fourier analysis, operator algebras, and noncommutative differential
geometry meet. Its canonical trace provides a natural Hilbert-space
representation, while its coordinate derivations admit bounded inner
perturbations. A central spectral question is whether two such perturbed
derivations can have a common zero mode other than the constants.
This is not merely a question about the separate kernels: their
relative position determines the fixed-point space of a natural
symmetric quantum Markov dynamics.

We study the explicit two-parameter family
\[
 A_1(t_1)=D_1+t_1\operatorname{ad}_{U+U^*},\qquad
 A_2(t_2)=D_2+t_2\operatorname{ad}_{V+V^*},
 \qquad t\in\mathbb R^2.
\]
To situate these questions within the existing literature, we recall that Fourier derivations and elliptic operators on irrational rotation algebras
belong to the foundational framework of noncommutative geometry
\cite{Connes1980,Connes1994,Rieffel1981,Rosenberg2008,NeiraJimenez2024}. The derivation--Dirichlet-form
correspondence and quantum Markov semigroups have an extensive prior
literature \cite{CiprianiSauvageot2003,Evans1977,Lindblad1976,VernooijWirth2023}; neither the
Gaussian averaging of the unitary group nor the general compact-resolvent
principle is claimed as new. Recent studies of quantitative ergodicity for quantum Markov semigroups also provide relevant spectral context \cite{BertiniDeSolePosta2024}.

Earlier investigations of inner perturbations on noncommutative tori have addressed geometric invariants and quantum stochastic processes \cite{ChakrabortyGoswamiSinha2003,HounkonnouMelong2024,HounkonnouMelong2025}. The latter two works motivate the present study of magnetic geometry and probability, while classical magnetic Fourier analysis and the noncommutative formulation of the quantum Hall effect provide further context \cite{SakamotoTanimura2003,Bellissard1994}. Here the question is different: we study the relative position of the kernels of two explicitly gauged Fourier derivations, for rational as well as irrational deformation. Neither the introduction of inner perturbations nor the construction of magnetic stochastic processes is claimed as new.

The organizing principle is the geometry of the two directional kernels. The gauge identities identify them with unitary images of the Fourier axes, and their overlap $M_t$ on the trace-zero space has an exact Bessel matrix representation. The comparison of the two kernel projections gives the lower bound $\lambda_0(\theta,t)\ge 1-\|M_t\|$ for the bottom of the nonconstant spectrum of the common covariant operator. This bound is not an identification of the gap with the overlap norm. It provides a common route from the Fourier representation to spectral exclusion and, ultimately, to relaxation of the associated quantum Markov semigroup.

The first group of results concerns ergodicity and stability at finite parameters. Theorem~\ref{thm:universal} establishes a scalar common kernel for every real deformation and every real covariant parameter pair, including rational and commutative cases. The proof combines recurrence of rotations with nonvanishing of high-order Bessel coefficients. Theorem~\ref{thm:uniform-poincare} gives explicit uniform Poincar\'e inequalities on bounded parameter sets, while Theorem~\ref{thm:rational-global} establishes a positive global gap at each fixed rational deformation. The entire overlap construction also yields ordinary and regularized Fredholm determinants; their leading nonconstant Taylor terms have total degrees four and eight, respectively, at noninteger deformation.

The second group of results identifies how the overlap spectrum changes in large-parameter regimes. For a reduced rational deformation $p/q$, the exact finite-rank reduction has dimension $(q-1)^2$ and the limiting singular values depend on the parity of $q$. Theorem~\ref{thm:joint-rational} gives a joint limit when $q\to\infty$ and $\min(|t_1|,|t_2|)/q^3\to\infty$. At fixed irrational deformation, Theorem~\ref{thm:anisotropic-operator} instead gives a trace-norm limit in which one covariant parameter tends to infinity while the other is held fixed. The subsequent large-parameter rescaling produces the density
\[
 f(x)=\frac{2}{\pi^2}K(\sqrt{1-x^2}),\qquad 0<|x|<1,
\]
where $K$ is the complete elliptic integral of the first kind, and $f$ vanishes outside $[-1,1]$. Strong density convergence yields exact moment equivalents and a counting law (Theorems~\ref{thm:strong-density} and \ref{thm:counting}). Quantitative Diophantine estimates permit simultaneous growth under explicit anisotropy conditions. These results do not assert a balanced large-parameter limit at fixed irrational deformation.

The third group of results concerns balanced commutative scaling, in which $S\to\infty$ and $S\theta_S\to c\in\mathbb R$. The limiting overlap $L_c$ has a sharp Hilbert--Schmidt threshold at $4\pi|c|=1$. Nevertheless, its geometric representation by two shears gives compactness and strict contractivity for every finite coupling (Theorem~\ref{thm:shear-universal}). At and above the threshold it belongs to $\mathcal S_p$ exactly for $p>2$ among the Schatten classes with $p\ge1$. Theorem~\ref{thm:global-coupled-four} and Corollary~\ref{cor:global-coupled-p} establish
\[
 \|M_{\theta_S,(S,S)}-L_c\|_{\mathcal S_p}\longrightarrow0
 \qquad (p>2),
\]
without a Diophantine condition or a restriction on the rate of approach to the critical coupling. In particular, the ordinary determinant tends to zero at and above threshold, whereas the regularized determinant tends to $\det_2(I-L_c^*L_c)>0$. The same convergence yields the quantitative lower bound
\[
 \liminf_{S\to\infty}\lambda_0(\theta_S,(S,S))
 \ge \frac{1}{1+16\pi^2c^2}.
\]
Thus the transition in spectral summability is not a loss of spectral stability.

The main analytical difficulty in this last result is not entrywise convergence, but the exclusion of spectral mass escaping to increasing Fourier frequencies. The proof combines uniform Bessel turning-region estimates, cancellation of discrete oscillatory phases on full rectangular cells, and uniform dyadic summability at intermediate scales. Concavity of the sine controls mixed-phase degeneracy there; analyticity excludes open degeneracies at macroscopic scales. Explicit polynomial bounds on derivatives and stationary-phase remainders, together with the treatment of boundary cells and signed frequencies, connect these local estimates to the global Schatten limit.

The geometry of pairs of projections is classical \cite{Halmos1969}, as are uniform Bessel bounds \cite{Landau2000}. The analysis of mixed phase derivatives is related to the continuous oscillatory-integral theory of Greenleaf and Seeger \cite{GreenleafSeeger2002}. Here the discrete matrices require control of phase increments modulo $2\pi$ and uniform summation over frequency scales. These claims concern the specified family, not arbitrary inner connections. The singular-value estimates for the limiting shear overlap belong to the broader setting of integral-operator approximation and interpolation developed by Birman and Solomyak \cite{BirmanSolomyak1977}; the coupling threshold and the discrete convergence concern the particular family studied here. The Fredholm analysis uses standard trace-ideal theory \cite{Simon1977,Simon2005,Kato1976}; the singular-value asymptotics for quantised derivatives in \cite{SukochevXiongZanin2023} provide a complementary perspective, rather than an analysis of the parameter-dependent overlap considered here. The paper is organized as follows. Sections 2--5 establish the analytic framework, Bessel representation, entire determinants and quantitative gaps. Sections 6 and 7 develop the rational and anisotropic irrational spectral laws, respectively. Section 8 treats balanced commutative scaling, from the limiting shear geometry to global Schatten convergence and its spectral consequences. Section 9 establishes the closure property of tracial Markov maps under $L^2$ convergence, constructs the quantum Markov dynamics and translates the gap estimates into exponential relaxation. Section 10 summarizes the scope and limitations of the results.

\section{Analytic framework and covariant Fourier geometry}
The common covariant kernel is governed by the relative position of two
Fourier-axis subspaces. We first establish the gauge identities on their
natural operator domains, and then estimate the overlap of the deformed
axes. The gauge identities also provide the basis for the Bessel compressions below.

\subsection{The tracial Fourier model and covariant derivatives}
\label{subsec:fourier-model}
Fix real $\theta$ and put $\omega=e^{2\pi i\theta}$.
Let $A_\theta$ be generated by unitaries $U,V$ with
$UV=\omega VU$. Its canonical trace $\tau$ gives the Hilbert
space $\mathcal H=L^2(A_\theta,\tau)$ with orthonormal basis
$W_{m,n}=U^mV^n$ and $\mathcal H_0=1^\perp$.
Let $D_1W_{m,n}=mW_{m,n}$ and $D_2W_{m,n}=nW_{m,n}$,
with their maximal weighted-$\ell^2$ domains. Write
$X_1=U-U^*$, $X_2=V-V^*$, $B_1=U+U^*$,
$B_2=V+V^*$, $T_j=\operatorname{ad}_{X_j}$ and
$G_j(z)=e^{zT_j}$. The bounded $T_j$ are skew-adjoint
on $\mathcal H$, and $\|T_j\|\le4$. Define
$A_j(t)=D_j+t\operatorname{ad}_{B_j}$ for $t\in\mathbb R$.
Let $E_V$ and $E_U$ project onto the full Fourier axes
$\overline{\operatorname{span}}\{V^n\}$ and
$\overline{\operatorname{span}}\{U^m\}$ respectively.
These projections preserve $\mathcal H_0$; their restrictions
are onto the nonconstant axis modes. Throughout, $\|\cdot\|$ denotes the operator norm for bounded operators, $\|x\|_2$ the tracial Hilbert space norm for vectors, and $\|\cdot\|_{\mathcal S_p}$ the Schatten norm of order $p\ge1$.
\begin{lemma}[Closed-domain gauge identity]
For real $t$, $G_j(t)$ preserves $\operatorname{Dom}(D_j)$ and
\begin{equation}\label{eq:gauge}
G_j(-t)D_jG_j(t)=D_j+t\operatorname{ad}_{B_j}
\end{equation}
on that domain. Thus the kernels are
\[\begin{aligned}
\ker A_1(t)&=\operatorname{Ran}(G_1(-t)E_VG_1(t)),\\
\ker A_2(t)&=\operatorname{Ran}(G_2(-t)E_UG_2(t)).
\end{aligned}\]
\end{lemma}
\begin{proof}
On Fourier polynomials,
$[D_j,T_j]=\operatorname{ad}_{B_j}$ and
$[T_j,\operatorname{ad}_{B_j}]=0$.
The Fourier polynomial space is invariant under both bounded
commutators and is a core for $D_j$. Writing $K_j=\operatorname{ad}_{B_j}$,
induction on this space gives
\[
 D_jT_j^kx=T_j^kD_jx+kT_j^{k-1}K_jx\qquad(k\ge1).
\]
The exponential series and the series obtained by applying $D_j$
converge absolutely in $\mathcal H$, since $T_j$ and $K_j$ are bounded.
Closedness of $D_j$ therefore gives
\[
 D_jG_j(t)x=G_j(t)D_jx+tG_j(t)K_jx.
\]
Approximation by Fourier polynomials in the graph norm extends this
identity to every $x\in\operatorname{Dom}(D_j)$. Applying the same
argument with $-t$ proves equality of the transformed and original
domains. Multiplication by $G_j(-t)$ now yields \eqref{eq:gauge}.
The kernels of $D_1,D_2$
are the $V$- and $U$-axes.\end{proof}
The gauge identity identifies the directional kernels. To compare their
relative position with the spectrum, we first construct the common
quadratic form and its self-adjoint operator.
\begin{proposition}[Common form domain, kernel, and compact embedding]
\label{prop:common-form}
For every real $t$, the operators $A_j(t_j)$ are self-adjoint on
$\operatorname{Dom}(D_j)$, and the closed form
\[
 \mathfrak q_t[x]=\sum_{j=1}^2\|A_j(t_j)x\|_2^2,
 \qquad \operatorname{Dom}(\mathfrak q_t)=H^1
 :=\operatorname{Dom}(D_1)\cap\operatorname{Dom}(D_2),
\]
has a form norm equivalent to the standard $H^1$ norm. If $\mathcal L_t$ denotes
the nonnegative operator represented by $\mathfrak q_t$, then
\[
 \ker \mathcal L_t=\ker A_1(t_1)\cap\ker A_2(t_2),
 \qquad (I+\mathcal L_t)^{-1}\text{ is compact}.
\]
The form domain $H^1$ is not asserted to coincide with
$\operatorname{Dom}(\mathcal L_t)$.
\end{proposition}
\begin{proof}
Write $A_j=D_j+K_j$ with $K_j=t_j\operatorname{ad}_{B_j}$.
Since $B_j=B_j^*$, $K_j$ is bounded and self-adjoint on the tracial
$L^2$ space, with $\|K_j\|\le4|t_j|$. The bounded perturbation
theorem gives self-adjointness on $\operatorname{Dom}(D_j)$.
For $x\in H^1$, the triangle inequality in $\mathcal H\oplus\mathcal H$
gives
\[
 \left|\left(\sum_j\|A_jx\|_2^2\right)^{1/2}
 -\left(\sum_j\|D_jx\|_2^2\right)^{1/2}\right|
 \le4\|t\|_2\|x\|_2.
\]
Thus the form norm $\bigl(\|x\|_2^2+\mathfrak q_t[x]\bigr)^{1/2}$
is equivalent to the $H^1$ norm, proving closedness.
For the represented operator, $x\in\ker \mathcal L_t$ implies
$\mathfrak q_t[x]=0$ and hence $A_1x=A_2x=0$; conversely, if both
operators annihilate $x\in H^1$, then the polarized form
$\mathfrak q_t(x,y)$ vanishes for every $y\in H^1$, so $x\in
\operatorname{Dom}(\mathcal L_t)$ and $\mathcal L_tx=0$.
Finally, the embedding $H^1\hookrightarrow L^2$ is compact by
Fourier truncation: the squared $L^2$ norm outside the disc of
radius $R$ is bounded by $(1+R^2)^{-1}\|x\|_{H^1}^2$.
Compactness of the form embedding implies compactness of the
resolvent of $\mathcal L_t$.
\end{proof}

Define the nonconstant spectral bottom by
\begin{equation}\label{eq:spectral-bottom}
\lambda_0(t)=\inf_{\substack{x\in H^1(A_\theta,\tau)\cap\mathcal H_0\\\|x\|_2=1}}
\bigl(\|A_1(t_1)x\|_2^2+\|A_2(t_2)x\|_2^2\bigr).
\end{equation}
We write $\lambda_0(\theta,t)$ when the dependence on the deformation is explicit, and $\lambda_0(t)$ when it is fixed. Compactness of the form embedding ensures that this infimum is attained.
We prove below that this quantity is strictly positive for every real parameter pair.

\section{Bessel compressions and universal ergodicity}
The gauge operators preserve individual Fourier fibres. Their diagonal coefficients can therefore be evaluated by a scalar entire series.
\begin{lemma}[Bessel compressions]\label{lem:bessel}
For every complex $z$ and integer $n$, the coefficient of $V^n$ in $G_1(z)V^n$ is $J_0(4z\sin(\pi n\theta))$. The analogous coefficient of $U^m$ in $G_2(z)U^m$ is $J_0(4z\sin(\pi m\theta))$.
\end{lemma}
\begin{proof}
On the fibre with fixed second index $n$, $T_1=a_n S-\overline{a_n}S^*$, where $a_n=1-\omega^{-n}$ and $S$ is the bilateral shift in the first index. Since $S$ and $S^*$ commute, the diagonal coefficient of its exponential is
\begin{equation}\label{eq:bessel-series}
\sum_{k\ge0}\frac{(-1)^k z^{2k}|a_n|^{2k}}{(k!)^2}=J_0(2z|a_n|).
\end{equation}
The exponential series converge absolutely in operator norm. The equality follows from the defining series of $J_0$, and $|a_n|=2|\sin(\pi n\theta)|$. For $T_2$ the shift coefficient is $\omega^{-m}-1$, of the same modulus with $n$ replaced by $m$. This proves both assertions.
\end{proof}
\begin{lemma}[Covariant Fourier recurrences]
For every $m,n\in\mathbb Z$, $x\in\operatorname{Dom}(A_1)$
with $A_1x=0$ satisfies the first recurrence below, while
$x\in\operatorname{Dom}(A_2)$ with $A_2x=0$ satisfies the second:
\begin{align}
0&=mc_{m,n}+t_1\bigl((1-\omega^{-n})c_{m-1,n}
 +(1-\omega^n)c_{m+1,n}\bigr),\\
0&=nc_{m,n}+t_2\bigl((\omega^{-m}-1)c_{m,n-1}
 +(\omega^m-1)c_{m,n+1}\bigr).
\end{align}
\end{lemma}
\begin{proof}
The commutators with $B_j$ are bounded on $L^2$, while $D_1,D_2$
are closed diagonal Fourier multipliers. Taking the continuous Fourier
coordinate functionals in the two operator equations gives the formulas.
The coefficients follow from
$[U,W_{m,n}]=(1-\omega^{-n})W_{m+1,n}$,
$[U^*,W_{m,n}]=(1-\omega^n)W_{m-1,n}$,
$[V,W_{m,n}]=(\omega^{-m}-1)W_{m,n+1}$, and
$[V^*,W_{m,n}]=(\omega^m-1)W_{m,n-1}$.
\end{proof}

The diagonal compression alone need not be invertible. To handle its zeros, we use the full fibre expansion and a simple recurrence property of rotations. This avoids any arithmetic restriction on the deformation parameter.
\begin{lemma}[High-order Bessel coefficients]\label{lem:high-bessel}
For $m\ge0$ and real $a\ne0$,
\[
J_m(a)=\frac{(a/2)^m}{m!}\sum_{k\ge0}\frac{(-1)^km!}{k!(m+k)!}(a^2/4)^k.
\]
If $m+1>a^2/4$, this coefficient is nonzero; if $m+1\ge a^2/2$, its modulus is at least $(|a|/2)^m/(2m!)$.
\end{lemma}
\begin{proof}
The displayed series follows by extracting the coefficient of $S^m$ in the product of exponentials used in Lemma~\ref{lem:bessel}. The ratio of successive absolute terms in the sum is $a^2/[4(k+1)(m+k+1)]$. The alternating-series estimate bounds the sum below by $1-a^2/[4(m+1)]$, proving both assertions. In particular, for $a_n=1-\omega^{-n}\ne0$, the coefficient of $W_{m,n}$ in $G_1(-t)V^n$ for $m\ge0$ is
\begin{equation}\label{eq:full-fibre}
 (a_n/|a_n|)^m J_m(-2t|a_n|).
\end{equation}
If $a_n=0$, the fibre is fixed pointwise.
\end{proof}
\begin{lemma}[Uniform recurrence of rotations]\label{lem:rotation-return}
For positive integers $L,N$ and any real $\theta$, some integer $m$ satisfies $L\le m\le LN$ and $|\sin(\pi m\theta)|\le\pi/N$.
\end{lemma}
\begin{proof}
Partition $[0,1)$ into $N$ intervals of equal length. Two of the $N+1$ fractional parts of $kL\theta$, $0\le k\le N$, lie in the same interval. Their difference gives $m$ with distance of $m\theta$ to an integer at most $1/N$. Use $|\sin(\pi y)|\le\pi\operatorname{dist}(y,\mathbb Z)$.
\end{proof}
\begin{theorem}[Universal ergodicity]\label{thm:universal}
For every real $\theta$ and every real $t$, $\ker\mathcal L_t=\mathbb C1$ and $\lambda_0(t)>0$.
\end{theorem}
\begin{proof}
Let $x$ be a common zero mode of trace zero. The first Fourier recurrence at $n=0$ gives $E_Ux=0$. The gauge identities give $x=G_2(-t_2)u=G_1(-t_1)v$, with $u=\sum_{m\ne0}u_mU^m$ and $v=\sum_{n\ne0}v_nV^n$. The diagonal compression implies
\begin{equation}\label{eq:resonance}
J_0(4t_2\sin(\pi m\theta))u_m=0.
\end{equation}
Choose $N$ so large that $J_0(a)$ is nonzero for $|a|\le4\pi|t_2|/N$, using continuity at zero. Lemma~\ref{lem:rotation-return}, with arbitrarily large $L$, yields unbounded positive indices $m$ with $u_m=0$. The entire column of $x$ at each such index vanishes because $G_2$ preserves the first index. If $v_n\ne0$ and $t_1a_n\ne0$, formula \eqref{eq:full-fibre} and Lemma~\ref{lem:high-bessel} imply that the corresponding row is nonzero at every sufficiently large positive index. This contradicts the vanishing columns. Thus $v$ is supported on fibres fixed by $G_1(-t_1)$, so $x=v$ belongs to the vertical axis. On that axis $[B_2,x]=0$ and $D_2x=0$ forces $x=0$. Compact resolvent from Proposition~\ref{prop:common-form} gives strict spectral positivity.
\end{proof}
\section{Entire overlaps and Fredholm determinants}
The universal kernel result does not require Fredholm theory. We now use the overlap to obtain complex analytic invariants and quantitative spectral estimates.
\subsection{Factorial Fourier overlap}
The gauge description turns the kernel problem into an estimate for an
operator between the two nonconstant Fourier axes. We complexify the
parameters at this stage, since the resulting decay will also control
the holomorphic dependence of the associated Fredholm operators.

For complex $z=(z_1,z_2)$, define
\[
 Q_1(z_1)=G_1(-z_1)E_VG_1(z_1),\qquad
 Q_2(z_2)=G_2(-z_2)E_UG_2(z_2),
\]
and put $K(z)=Q_1(z_1)Q_2(z_2)|_{\mathcal H_0}$.
\begin{lemma}[Explicit factorial bound]
Let $S(z)=E_VG_1(z_1)G_2(-z_2)E_U|_{\mathcal H_0}$.
For nonzero integers $m,n$,
\[
|\langle V^n,S(z)U^m\rangle|
\le e^{4(|z_1|+|z_2|)}
\frac{(4|z_1|)^{|m|}}{|m|!}
\frac{(4|z_2|)^{|n|}}{|n|!}.
\]
Consequently $S$ and $K$ are entire trace-class-valued
functions of $(z_1,z_2)\in\mathbb C^2$.
\end{lemma}
\begin{proof}
The Fourier commutators are
\begin{align*}
[U,W_{m,n}]&=(1-\omega^{-n})W_{m+1,n},&
[U^*,W_{m,n}]&=(1-\omega^n)W_{m-1,n},\\
[V,W_{m,n}]&=(\omega^{-m}-1)W_{m,n+1},&
[V^*,W_{m,n}]&=(\omega^m-1)W_{m,n-1}.
\end{align*}
For clarity, the directional estimate is proved without
assuming that individual paths are unique.  Each $T_j$ is the
difference of two left and two right unitary multiplications,
so $\|T_j\|\le4$.  Moreover $T_1$ preserves the second
Fourier index and changes the first by exactly $+1$ or $-1$;
$T_2$ preserves the first index and changes the second by exactly
$+1$ or $-1$.  Therefore, if two Fourier modes are separated by
$d$ in the moving coordinate, then
$\langle W_{p,q},T_j^k W_{m,n}\rangle=0$ for $k<d$.
For any complex $z$ the remaining exponential series satisfies
\[
\begin{split}
|\langle W_{p,q},e^{zT_j}W_{m,n}\rangle|
&\le\sum_{k=d}^{\infty}\frac{(4|z|)^k}{k!}\\
&\le\frac{(4|z|)^d}{d!}e^{4|z|},
\end{split}
\]
where the last inequality follows from
$(d+\ell)!\ge d!\,\ell!$.
In the product $E_Ve^{z_1T_1}e^{-z_2T_2}E_U$, a
nonzero contribution from input $(m,0)$ to output $(0,n)$
requires the intermediate mode $(m,n)$: the right exponential
preserves the first coordinate, and the left exponential preserves
the second.  This uniqueness concerns the intermediate Fourier
\emph{mode}, not the paths within either exponential.  The two
one-directional estimates multiply to give the asserted bound. Set $a=4|z_1|$ and $b=4|z_2|$. Summing the factorial
majorant in absolute value gives
\[
 \sum_{m,n\ne0}|\langle V^n,S(z)U^m\rangle|
 \le 4e^{a+b}(e^a-1)(e^b-1).
\]
The rank-one matrix expansion therefore converges absolutely in
trace norm, locally uniformly on $\mathbb C^2$. Since its
coefficients are entire, $S$ is an entire $\mathcal S_1$-valued
function, with trace-norm bounded by the displayed majorant.
The exact factorization
$K=G_1(-z_1)S(z)G_2(z_2)|_{\mathcal H_0}$
and bounded-entire multiplication show that $K$ is likewise
entire with values in $\mathcal S_1$. In particular, both
families are entire with values in $\mathcal S_2$.\end{proof}

\begin{proposition}[Complex factorization and real fixed-vector criterion]
\label{prop:factorization-criterion}
For every $z\in\mathbb C^2$, the operators $Q_j(z_j)$ are bounded
idempotents on $\mathcal H_0$, and
\[
 K(z)=G_1(-z_1)S(z)G_2(z_2)|_{\mathcal H_0}.
\]
Consequently $K$ is an entire $\mathcal S_1$-valued map. For real
$t$, $Q_j(t_j)$ are orthogonal projections and
\[
 \ker(I-K(t))
 =\operatorname{Ran}Q_1(t_1)\cap\operatorname{Ran}Q_2(t_2)
 \quad\text{in }\mathcal H_0.
\]
In particular, $I-K(t)$ is invertible precisely when the common
covariant zero-mode space consists of the scalars.
\end{proposition}
\begin{proof}
The exponential $G_j(z)$ is bounded and invertible with inverse
$G_j(-z)$, and it preserves $\mathcal H_0$ because $T_j1=0$ and
$T_j$ preserves the trace-zero subspace. Hence conjugation of the
axis projection gives a bounded idempotent even for complex $z$.
Inserting the definitions and cancelling the adjacent factors
$G_1(z_1)G_1(-z_1)$ and $G_2(z_2)G_2(-z_2)$ gives the displayed
factorization. The factorial estimate implies that $S$ is locally
uniformly approximable in $\mathcal S_1$ by its finite matrix
truncations; multiplication by the norm-entire exponentials preserves
$\mathcal S_1$-holomorphy.
For real $t$, skew-adjointness of $T_j$ makes $G_j(t)$ unitary, so
$Q_j(t_j)$ are orthogonal projections. If $PQx=x$ for two orthogonal
projections, then
$\|x\|\le\|Qx\|\le\|x\|$; equality for the
orthogonal projection $Q$ gives $Qx=x$, and then $Px=x$.
The converse is immediate. Finally, $K(t)$ is compact, so
$I-K(t)$ is invertible if and only if its kernel vanishes, by the
Fredholm alternative. The gauge identity identifies the ranges with
the two covariant kernels restricted to $\mathcal H_0$.
\end{proof}

\begin{proposition}[Ordinary Fredholm determinant and regularization]
\label{prop:ordinary-holomorphic-det}
The function $\mathscr D_1(z)=\det(I-K(z))$ is entire on
$\mathbb C^2$, and
\begin{equation}\label{eq:det-relation}
 \det{}_2(I-K(z))=e^{\operatorname{Tr}K(z)}\mathscr D_1(z).
\end{equation}
We write $\mathscr D(z)=\det_2(I-K(z))$ for the regularized determinant. When the deformation varies, the notation $\mathscr D_1(\theta,t_1,t_2)$ and $\mathscr D(\theta,t_1,t_2)$ makes the suppressed dependence on $\theta$ explicit. Both determinants have exactly the same zero set. For real $t$, with $M_t=S(t)$,
$\mathscr D_1(t)=\det(I-M_t^*M_t)$.
\end{proposition}
\begin{proof}
The preceding lemma gives trace-norm holomorphy of $K$;
standard continuity and analyticity of the trace-class Fredholm
determinant yield the first assertion and the determinant identity.
For real $t$, the nonzero eigenvalues, with algebraic
multiplicity, of $K(t)=Q_1(t_1)Q_2(t_2)$ coincide with those of
$M_t^*M_t$ by the two-projection $AB$--$BA$ correspondence.
The trace-class determinant is determined by these nonzero
eigenvalues, proving the last identity. No holomorphicity of
$M_z^*M_z$ is asserted.
\end{proof}

\begin{proposition}[Global Hilbert--Schmidt estimate]\label{prop:global-hs}
For $a=4|z_1|$, $b=4|z_2|$, put
\[
F(u)=2\sum_{k=1}^{\infty}\frac{u^{2k}}{(k!)^2}
=2\bigl(I_0(2u)-1\bigr).
\]
Then, for all $z\in\mathbb C^2$,
\[
\|S(z)\|_{\mathcal S_2}\le e^{a+b}\sqrt{F(a)F(b)},
\qquad
\|K(z)\|_{\mathcal S_2}\le e^{2(a+b)}\sqrt{F(a)F(b)}.
\]
For real parameters $t$, the sharper identity
$\|K(t)\|_{\mathcal S_2}=\|S(t)\|_{\mathcal S_2}$ holds.
\end{proposition}
\begin{proof}
Square the coefficient estimate of the preceding factorial-overlap lemma and sum over
$m,n\in\mathbb Z\setminus\{0\}$. The resulting product of two
absolutely convergent factorial series gives the bound for $S$.
Since $\|G_j(z)\|\le e^{4|z|}$, the factorization of $K$
gives the complex bound. For real $t$, both exterior factors
are unitaries preserving $\mathcal H_0$, so the Hilbert--Schmidt
norm is unchanged. Local uniform summability also proves
holomorphy with values in $\mathcal S_2$.
\end{proof}

\begin{proposition}[Compact-uniform holomorphy and parameter derivatives]
\label{prop:uniform-holomorphy}
For $R_1,R_2>0$ put
\[
 H(R_1,R_2)=e^{8(R_1+R_2)}
 \sqrt{F(4R_1)F(4R_2)}.
\]
On the closed polydisc $|z_j|\le R_j$, one has
$\|K(z)\|_{\mathcal S_2}\le H(R_1,R_2)$ and
\[
 |\mathscr D(z)|\le \exp\!\bigl(\tfrac12H(R_1,R_2)^2\bigr).
\]
Moreover, if $|z_j|\le r_j<R_j$ and $p,q\ge0$, then
\[
 \bigl\|\partial_{z_1}^{p}\partial_{z_2}^{q}K(z)
 \bigr\|_{\mathcal S_2}
 \le \frac{p!q!\,H(R_1,R_2)}
 {(R_1-r_1)^p(R_2-r_2)^q}.
\]
In particular, all mixed parameter derivatives exist in the
Hilbert--Schmidt topology and are uniformly bounded on compact
subsets of $\mathbb C^2$.
\end{proposition}
\begin{proof}
The global factorial estimate gives the asserted uniform
Hilbert--Schmidt bound. The standard regularized determinant
inequality $|\det_2(I-T)|\le\exp(\|T\|_{\mathcal S_2}^2/2)$
then gives the determinant bound. Apply the Banach-valued
Cauchy integral formula successively in the two variables,
using circles of radii $R_j-r_j$ centered at $z_j$; the circles
remain inside the stated polydisc. The operator-norm estimate
for each contour integral yields the displayed derivative bound.
\end{proof}

For real $t$ write $M_t=S(t)$, viewed as a map between the nonconstant axes. By Theorem~\ref{thm:universal} and Proposition~\ref{prop:factorization-criterion}, the real overlap has norm strictly less than one: if its norm were one, compactness would give a unit vector realizing equality in the orthogonal projection, hence a common nonconstant zero mode. Thus $C_t=M_t^*M_t$ is a positive trace-class strict contraction. Both determinants are positive on the real plane, and
\[
-\log\mathscr D_1(t)=\sum_{k\ge1}\frac{\operatorname{Tr}C_t^k}{k},\qquad
-\log\mathscr D(t)=\sum_{k\ge2}\frac{\operatorname{Tr}C_t^k}{k}.
\]
These series converge locally uniformly by continuity in trace norm and the strict norm bound on compact sets. Both determinants equal one on either complex coordinate axis, since the overlap vanishes there.
\begin{proposition}[Axis divisibility of the entire determinant]
\label{prop:axis-divisibility}
There is an entire function $\mathscr H:\mathbb C^2\to\mathbb C$ such that
\[
 \mathscr D(z_1,z_2)=1+z_1z_2\mathscr H(z_1,z_2).
\]
In particular, every complex exceptional point satisfies
$z_1z_2\mathscr H(z_1,z_2)=-1$.
\end{proposition}
\begin{proof}
The entire function $F=\mathscr D-1$ vanishes on both
coordinate axes.  Applying the fundamental theorem of calculus
first in $z_1$ and then in $z_2$ gives
\[
 F(z_1,z_2)=z_1z_2\int_0^1\!\int_0^1
 (\partial_1\partial_2\mathscr D)(u z_1,v z_2)\,du\,dv.
\]
The integral is entire, as follows from locally uniform
convergence of the power series of the integrand.
\end{proof}

\begin{theorem}[Independent sign symmetries and strengthened entire factorization]
\label{thm:independent-parity-factorization}
For the covariant family considered here, the regularized
Fredholm determinant is separately even:
\[
 \mathscr D(-z_1,z_2)=\mathscr D(z_1,-z_2)
 =\mathscr D(z_1,z_2),\qquad (z_1,z_2)\in\mathbb C^2.
\]
There exists an entire function $\Phi:\mathbb C^2\to\mathbb C$
such that
\[
 \mathscr D(z_1,z_2)=1+z_1^2z_2^2
 \Phi(z_1^2,z_2^2).
\]
Consequently the Taylor coefficient of $z_1^p z_2^q$
in $\mathscr D-1$ vanishes unless $p,q$ are both even
and $p,q\ge2$.
\end{theorem}
\begin{proof}
On the Fourier basis $W_{m,n}$ define the unitary
$R_1W_{m,n}=(-1)^mW_{m,n}$ and
$R_2W_{m,n}=(-1)^nW_{m,n}$. These implement the
trace-preserving $*$-automorphisms
$U\mapsto-U$, $V\mapsto V$ and
$U\mapsto U$, $V\mapsto-V$, respectively. Both commute
with $D_1,D_2$. Moreover,
\[
 \rho_1(B_1)=-B_1,\quad \rho_1(B_2)=B_2,
 \qquad
 \rho_2(B_1)=B_1,\quad \rho_2(B_2)=-B_2.
\]
Here $\rho_j$ denotes the automorphism implemented by $R_j$.
Thus, for real parameters, $R_1$ conjugates the two
covariant derivatives at $(t_1,t_2)$ to those at
$(-t_1,t_2)$, and $R_2$ does the same for
$(t_1,-t_2)$. Their individual kernel projections,
and hence their ordered product $K$, are conjugated
by the same unitary. Unitary invariance of $\det_2$
proves both determinant identities on $\mathbb R^2$.
Since $\mathscr D$ is entire in two variables, the
one-variable identity theorem, applied successively
with the other variable real and then complex,
extends both identities to $\mathbb C^2$.

Write the globally convergent Taylor series
$\mathscr D(z_1,z_2)=\sum_{p,q\ge0}d_{pq}z_1^p z_2^q$.
Separate evenness forces $d_{pq}=0$ whenever $p$
or $q$ is odd. The axis identities
$\mathscr D(z_1,0)=\mathscr D(0,z_2)=1$
force $d_{p0}=d_{0q}=0$ except $d_{00}=1$.
Hence
\[
 \mathscr D(z_1,z_2)-1
 =z_1^2z_2^2\sum_{a,b\ge0}d_{2a+2,2b+2}
 (z_1^2)^a(z_2^2)^b.
\]
The last power series converges locally uniformly
for all $(z_1^2,z_2^2)\in\mathbb C^2$: for any
fixed radii in the squared variables, choose larger
radii in the original variables and use absolute
convergence of the entire Taylor series. It therefore
defines an entire function $\Phi$.
\end{proof}

\begin{theorem}[Vanishing of the bidegree $(2,2)$ coefficient and leading eighth-order term]
\label{thm:first-nonzero-det-coefficient}
Let $\theta\in\mathbb R\setminus\mathbb Z$ and $\omega=e^{2\pi i\theta}$. On the
nonconstant Fourier axes set
\[
 M_{11}=-E_VT_1T_2E_U:\mathcal H_U\longrightarrow\mathcal H_V,
 \qquad \Xi_\theta=\operatorname{Tr}[(M_{11}^*M_{11})^2].
\]
Then $M_{11}$ has finite rank, $\Xi_\theta>0$, and the
holomorphic regularized determinant has the Taylor expansion
\[
 \mathscr D(z_1,z_2)
 =1-\tfrac12\Xi_\theta z_1^4z_2^4
   +O((|z_1|+|z_2|)^{10})
 \quad\text{as }(z_1,z_2)\to(0,0).
\]
In particular the coefficient $c_{22}$ of $z_1^2z_2^2$ is
exactly zero, and the first nonconstant homogeneous term of
$\mathscr D$ has total degree eight and is strictly negative
on the real off-axis directions.
\end{theorem}
\begin{proof}
The axis identities and the entire Hilbert--Schmidt-valued
factorial overlap imply that $M_z=S(z)$ is divisible by
$z_1z_2$ in Hilbert--Schmidt norm. Differentiating its
factorization at the origin gives
\[
 M_z=z_1z_2M_{11}+O_{\mathcal S_2}
   (|z_1z_2|(|z_1|+|z_2|)).
\]
Indeed, the first mixed derivative of
$E_Ve^{z_1T_1}e^{-z_2T_2}E_U$ is
$-E_VT_1T_2E_U$. Each $T_j$ shifts only its own Fourier
coordinate by one unit, so $M_{11}$ is supported on the
input modes $U^{\pm1}$ and output modes $V^{\pm1}$;
in particular it has rank at most two.

For real $t$, the nonzero eigenvalues of the product of
orthogonal projections $K(t)=Q_1(t_1)Q_2(t_2)$ agree,
with multiplicity, with those of $M_t^*M_t$. Hence,
for sufficiently small real $t$,
\[
 \log\mathscr D(t)
 =-\sum_{n=2}^{\infty}\frac1n
     \operatorname{Tr}[(M_t^*M_t)^n].
\]
Here the $n=1$ term is absent because the determinant is
$\det_2$, not the ordinary Fredholm determinant. Since
$\|M_t\|_{\mathcal S_2}=O(|t_1t_2|)$, the terms with
$n\ge3$ are $O(|t_1t_2|^6)$, whereas
\[
 \operatorname{Tr}[(M_t^*M_t)^2]
 =t_1^4t_2^4\Xi_\theta+O(|t|^9).
\]
Separate evenness of $\mathscr D$ removes all odd-total-degree
Taylor monomials, and thus improves the displayed remainder
in the determinant expansion to $O(|t|^{10})$.
The determinant is holomorphic in two complex variables, so
uniqueness of its Taylor coefficients from its restriction to
$\mathbb R^2$ gives the same expansion for complex $z$.

Finally, the commutator identities give
\[
 \langle V,M_{11}U\rangle
 =-(\omega-1)(\omega^{-1}-1)
 =-|1-\omega|^2\ne0.
\]
Therefore $M_{11}\ne0$ and
$\Xi_\theta=\|M_{11}^*M_{11}\|_{\mathcal S_2}^2>0$.
\end{proof}

\begin{remark}[Analytic versus positive determinant in the leading-order calculation]
The equality of nonzero spectra between $Q_1(t_1)Q_2(t_2)$ and
$M_t^*M_t$ is used here only for real parameters.  It yields the
real-parameter trace expansion of the regularized determinant.
The coefficient identity for complex parameters then follows from
holomorphic uniqueness, not from treating $M_z^*M_z$ as a holomorphic
family.  In particular, the adjoint in $M_t^*M_t$ must not be
interpreted as a complex-holomorphic operation.
\end{remark}

\begin{theorem}[Closed Fourier formula for the first nonconstant determinant coefficient]
\label{thm:explicit-eighth-order-coefficient}
For $\theta\in\mathbb R\setminus\mathbb Z$, write $\omega=e^{2\pi i\theta}$ and
$a_\theta=\omega+\omega^{-1}-2=-4\sin^2(\pi\theta)$.
In the ordered Fourier bases $(U,U^{-1})$ of the input space and
$(V,V^{-1})$ of the output space, the nonzero finite block of
$M_{11}=-E_V\operatorname{ad}_{U-U^*}\operatorname{ad}_{V-V^*}E_U$
is exactly
\[
 M_{11}=a_\theta
 \begin{pmatrix}1&-1\\-1&1\end{pmatrix}.
\]
In particular $M_{11}$ has rank one, its unique nonzero singular
value is $2|a_\theta|$, and
\[
 \Xi_\theta=\operatorname{Tr}[(M_{11}^*M_{11})^2]
 =16|a_\theta|^4=4096\sin^8(\pi\theta).
\]
Consequently the regularized Fredholm determinant satisfies
\[
 \mathscr D(z_1,z_2)=1-2048\sin^8(\pi\theta)z_1^4z_2^4
 +O\bigl((|z_1|+|z_2|)^{10}\bigr).
\]
\end{theorem}
\begin{proof}
Use the Fourier convention $UV=\omega VU$, so that
$(U^mV^n)(U^pV^q)=\omega^{-np}U^{m+p}V^{n+q}$.
For $m=\pm1$, the first commutator with $V-V^*$ gives
\[
 [V-V^*,U^m]
 =(\omega^{-m}-1)U^mV
 -(\omega^{m}-1)U^mV^{-1}.
\]
The projection of the subsequent commutator with $U-U^*$
onto the pure $V$-axis comes only from the $U^{-m}$ term of
$U-U^*$. A direct multiplication yields
\[
 -E_V[U-U^*,[V-V^*,U]]
 =a_\theta(V-V^{-1}),
\]
\[
 -E_V[U-U^*,[V-V^*,U^{-1}]]
 =-a_\theta(V-V^{-1}).
\]
All other input Fourier modes on the $U$-axis are annihilated:
two nearest-neighbour commutators can reach exponent zero
only from $m=\pm1$. These identities give the displayed matrix.
The matrix $\begin{smallmatrix}1&-1\\-1&1\end{smallmatrix}$
is twice the orthogonal projection onto $(1,-1)/\sqrt2$.
Thus the sole nonzero eigenvalue of $M_{11}^*M_{11}$ is
$4|a_\theta|^2$, whose square is $16|a_\theta|^4$.
Substitution into Theorem~\ref{thm:first-nonzero-det-coefficient}
completes the proof.
\end{proof}
\begin{remark}[Exact angular dependence]
The coefficient is invariant under $\theta\mapsto\theta+k$
and $\theta\mapsto-\theta$. It is strictly negative for
nonintegral $\theta$, but approaches zero as $\theta$ approaches
an integer. This local Taylor coefficient alone does not imply
absence or presence of exceptional parameters away from the origin.
\end{remark}

\begin{corollary}[Leading coefficient of the ordinary determinant]
The ordinary Fredholm determinant satisfies
\begin{equation}\label{eq:ordinary-leading}
\mathscr D_1(z)=1-64\sin^4(\pi\theta)z_1^2z_2^2
+O((|z_1|+|z_2|)^6).
\end{equation}
\end{corollary}
\begin{proof}
For real $t$, the Hilbert--Schmidt expansion in
Theorem~\ref{thm:first-nonzero-det-coefficient} gives
$M_t=t_1t_2M_{11}+O_{\mathcal S_2}(\|t\|^3)$.
The Schatten product inequality implies
\[
 C_t=t_1^2t_2^2M_{11}^*M_{11}+O_{\mathcal S_1}(\|t\|^5).
\]
In particular $\|C_t\|_{\mathcal S_1}=O(\|t\|^4)$.
The trace-class determinant expansion
$\det(I-C_t)=1-\operatorname{Tr}C_t+O(\|C_t\|_{\mathcal S_1}^2)$
therefore gives the stated coefficient, since
$\operatorname{Tr}(M_{11}^*M_{11})=4|a_\theta|^2$.
The real identity in Proposition~\ref{prop:ordinary-holomorphic-det}
identifies this Taylor polynomial with that of the entire function
$\mathscr D_1$. The unitary conjugations in
Theorem~\ref{thm:independent-parity-factorization} preserve the ordinary
Fredholm determinant as well. Separate evenness extends to complex
parameters by the successive one-variable identity theorem and eliminates
all degree-five terms. The holomorphic Taylor remainder is thus of order six.
\end{proof}
The trace-linear term is removed by regularization, explaining why
$\mathscr D$ first varies at degree eight rather than degree four.

\begin{theorem}[Necessary form of algebraic exceptional components]
\label{thm:algebraic-component-shape}
Let $P\in\mathbb C[z_1,z_2]$ be nonconstant and irreducible.
Suppose its complex affine zero locus
$C=\{z\in\mathbb C^2:P(z)=0\}$ is contained in
$\{\mathscr D=0\}$. Then, after multiplication by a
nonzero scalar,
\[
 P(z_1,z_2)=1+z_1z_2Q(z_1,z_2),
 \qquad Q\in\mathbb C[z_1,z_2].
\]
Consequently, an irreducible algebraic curve whose defining
polynomial has a nonconstant restriction to either coordinate
axis cannot be a component of the complex exceptional locus.
\end{theorem}
\begin{proof}
The determinant equals one on either complex coordinate axis,
so $C$ is disjoint from both axes. Thus neither
$P(z_1,0)$ nor $P(0,z_2)$ has a complex root. By the
fundamental theorem of algebra, each is a nonzero constant;
they share the value $c=P(0,0)\ne0$. Every monomial of
$P-c$ must therefore have strictly positive exponent in
both variables. Hence $P=c+z_1z_2\widetilde Q$; division
by $c$ gives the assertion.
\end{proof}

\section{Quantitative spectral gaps and stability}
\begin{proposition}[Exact projection comparison and its scope]
\label{prop:exact-projection-gap-comparison}
Let $t\in\mathbb R^2$, and write $P=Q_1(t_1)$,
$Q=Q_2(t_2)$ on $\mathcal H_0$. With
$M_t=E_VG_1(t_1)G_2(-t_2)E_U$ and
$L_t^{\rm proj}=2I-P-Q$, one has
\begin{equation}\label{eq:projection-bottom}
 \|PQ\|=\|M_t\|,
 \qquad
 \inf\sigma(L_t^{\rm proj})=1-\|M_t\|.
\end{equation}
Consequently, for the nonconstant spectral bottom of the
covariant Laplacian,
\begin{equation}\label{eq:covariant-bound}
 \lambda_0(t)\ge 1-\|M_t\|.
\end{equation}
The last inequality is not asserted to be an equality: the
nonzero Fourier frequencies of the two covariant derivatives
may produce an additional positive contribution beyond their
kernel projections. If $\|M_t\|<1$, the semigroup satisfies
\[
 \|e^{-s\mathcal L_t}x-\tau(x)1\|_2
 \le e^{-s(1-\|M_t\|)}\|x-\tau(x)1\|_2
 \qquad(s\ge0).
\]
\end{proposition}
\begin{proof}
The gauge transformations identify the restrictions of $P,Q$
to their ranges with the coordinate Fourier projections, so
$\|PQ\|=\|M_t\|$. The two-projection identity
$\|P+Q\|=1+\|PQ\|$ holds here: the standard principal-angle
decomposition gives eigenvalues $1\pm\sigma$ for every
nonzero singular value $\sigma$ of the overlap, and the
remaining summands contribute only $0,1$, or $2$; the
last possibility is already covered by $\sigma=1$.
If the overlap vanishes, $P$ and $Q$ have orthogonal ranges,
and the nonzero projections in this model give
$\|P+Q\|=1$. Hence
$\inf\sigma(2I-P-Q)=1-\|PQ\|$.
The gauge identity $A_j(t_j)^2\ge I-Q_j(t_j)$ gives the
quadratic-form inequality
$\mathcal L_t\ge L_t^{\rm proj}$ on $\mathcal H_0$.
Taking infima proves the spectral bound \eqref{eq:covariant-bound}; the semigroup estimate
follows from self-adjoint spectral calculus.
\end{proof}

\begin{theorem}[Bilateral Bessel bound]\label{thm:bessel-gap}
Let $j_{0,1}$ denote the first positive zero of $J_0$ and put $b(s)=J_0(4s)$ for $4|s|<j_{0,1}$, and $b(s)=0$ otherwise. Then
\begin{equation}\label{eq:bessel-gap}
\lambda_0(t)\ge 1-\sqrt{(1-b(t_1)^2)(1-b(t_2)^2)}.
\end{equation}
In particular the bound is positive on either strip $|t_j|<j_{0,1}/4$.
\end{theorem}
\begin{proof}
On $\mathcal H_0$ put $R=I-E_U-E_V$. Since $G_1$ fixes the horizontal axis and $G_2$ preserves the first index, $M_t=E_VG_1(t_1)RG_2(-t_2)E_U$. By unitarity, the squared norm of the first factor $E_VG_1(t_1)R$ equals the norm of $I-C_1C_1^*$ on the vertical axis, where $C_1=E_VG_1(t_1)E_V$ restricted to that axis. The second factor has the corresponding bound on the horizontal axis. Lemma~\ref{lem:bessel} diagonalizes these compressions. On $[0,j_{0,1}]$, $J_0$ is nonnegative and decreasing: its defining series implies $(sJ_0'(s))'=-sJ_0(s)$, which gives the monotonicity by integration. Hence each diagonal modulus is at least $b(t_j)$. Multiplying the two factor bounds and using \eqref{eq:covariant-bound} proves the claim.
\end{proof}
\begin{corollary}
For every real $\theta$, $\inf_{t\in[-2/5,2/5]^2}\lambda_0(t)>1/5$.
\end{corollary}
\begin{proof}
For $0\le s\le8/5$, the alternating defining series gives $J_0(s)\ge1-s^2/4>0$. At $s=8/5$, retaining four terms gives
\[
J_0(8/5)\ge 1-16/25+64/625-1024/140625>9/20.
\]
The preceding theorem gives the uniform lower bound $J_0(8/5)^2>81/400>1/5$.
\end{proof}
\begin{corollary}[Exact entire divisibility]
For every real deformation there are entire functions $F_1,F_2$ on $\mathbb C^2$ such that
\begin{align*}
 \mathscr D_1(z)&=1+z_1^2z_2^2 F_1(z_1^2,z_2^2),\\
 \mathscr D(z)&=1+z_1^4z_2^4 F_2(z_1^2,z_2^2).
\end{align*}
Their values at the origin are $-64\sin^4(\pi\theta)$ and
$-2048\sin^8(\pi\theta)$, respectively. For integral deformation both functions vanish identically.
\end{corollary}
\begin{proof}
For real parameters near zero, the factorial estimate gives
$\|M_t\|_2\le C|t_1t_2|$. The logarithmic determinant series then gives
$\mathscr D_1(t)-1=O(t_1^2t_2^2)$ and
$\mathscr D(t)-1=O(t_1^4t_2^4)$, with constants uniform on a sufficiently small real square.
Fixing either real coordinate in that square shows that the derivatives in the other coordinate of orders below the indicated powers vanish on its zero axis. Holomorphic uniqueness extends these derivative identities to the complex axes. The entire Taylor series thus have the stated divisibility in each variable. Separate evenness, proved in Theorem~\ref{thm:independent-parity-factorization}, gives entire quotients in the squared variables (the even power series converge on every polydisc). The preceding coefficient formulas identify their constant terms. At integral deformation all inner commutators vanish and the two nonconstant axes are orthogonal, so both determinants are identically one.
\end{proof}

\subsection{Global stability of the bottom of the nonconstant spectrum}
\begin{theorem}[Global Lipschitz stability of the square-root spectral bottom]\label{thm:spectral-stability}
For all $s,t\in\mathbb R^2$,
\begin{equation}\label{eq:spectral-stability}
\bigl|\sqrt{\lambda_0(t)}-\sqrt{\lambda_0(s)}\bigr|
\le 4\|t-s\|_{\mathbb R^2}.
\end{equation}
Consequently, for every $t^0\in\mathbb R^2$,
\[
\lambda_0(t)\ge
\bigl(\sqrt{\lambda_0(t^0)}-4\|t-t^0\|\bigr)_+^2.
\]
In particular, any rigorously established strictly positive lower bound
$\lambda_0(t^0)\ge\delta>0$ guarantees scalar ergodicity throughout
$\|t-t^0\|<\sqrt\delta/4$.
\end{theorem}
\begin{proof}
On the parameter-independent form domain $H^1\cap\mathcal H_0$,
let $\mathcal A(t)x=(A_1(t_1)x,A_2(t_2)x)$. Since
$\|\operatorname{ad}_{B_j}\|_{2\to2}\le4$,
\[
\|\bigl(\mathcal A(t)-\mathcal A(s)\bigr)x\|
\le4\|t-s\|\,\|x\|_2.
\]
For unit vectors in this domain, the reverse triangle inequality
yields $\|\mathcal A(t)x\|\ge\|\mathcal A(s)x\|-4\|t-s\|$.
Taking infima and exchanging $s,t$ proves \eqref{eq:spectral-stability}.
The form-domain embedding into $\mathcal H$ is compact, so
$\lambda_0(t)=0$ is attained and is equivalent to a nonconstant
common covariant zero mode. This gives the final conclusion.
\end{proof}
\begin{corollary}[Local Lipschitz continuity of the spectral bottom]
On the square $[-R,R]^2$,
\[
|\lambda_0(t)-\lambda_0(s)|\le
8\sqrt{1+16R^2}\,\|t-s\|.
\]
\end{corollary}
\begin{proof}
Testing the Rayleigh quotient on $U$ gives
$\lambda_0(t)\le 1+16t_2^2$, since $D_2U=0$ and
$\|\operatorname{ad}_{B_2}U\|_2\le4$.
Thus $\sqrt{\lambda_0(t)}\le\sqrt{1+16R^2}$ on the square.
Factor the difference of squares and apply the theorem.
\end{proof}
\begin{corollary}
For each compact $K\subset\mathbb R^2$, $\inf_{t\in K}\lambda_0(t)>0$.
\end{corollary}
\begin{proof}Apply continuity from Theorem~\ref{thm:spectral-stability} and strict positivity from Theorem~\ref{thm:universal}.\end{proof}
\subsection{Uniform Poincar\'e inequalities across deformation parameters}
The qualitative proof above identifies a column where the first gauge representation is small and a high-order Bessel coefficient that controls the second representation. We now quantify both observations. Write $\lambda_0(\theta,t)$ when the deformation parameter varies.
\begin{theorem}[Explicit uniform covariant Poincar\'e inequality]\label{thm:uniform-poincare}
For $R>0$ set
\[
 L=\lceil8R^2\rceil+1,\quad N=\max(1,\lceil4\pi R\rceil),\quad M=LN,
 \qquad \kappa_R=\frac{1}{2^{M+1}M!}.
\]
For every real $\theta$, $t\in[-R,R]^2$ and $x\in H^1\cap\mathcal H_0$,
\begin{equation}\label{eq:uniform-poincare}
 \mathfrak q_t[x]\ge\Delta_R\|x\|_2^2,
 \qquad \Delta_R=\frac{9\kappa_R^2}{196+73\kappa_R^2}>0.
\end{equation}
\end{theorem}
\begin{proof}
By homogeneity take $\|x\|_2=1$ and write $\varepsilon^2=\mathfrak q_t[x]$. Set $u=E_UG_2(t_2)x$, $v=E_VG_1(t_1)x$. The integer Fourier spectrum and the gauge identities give
\[
\|x-G_2(-t_2)u\|_2\le\varepsilon,\qquad
\|x-G_1(-t_1)v\|_2\le\varepsilon,
\qquad \|v\|_2^2\ge1-\varepsilon^2.
\]
The axis projections satisfy $E_U A_1x=D_1E_Ux$ and $E_V A_2x=D_2E_Vx$, so their norms on $x$ are at most $\varepsilon$. By Lemma~\ref{lem:bessel},
\begin{align}
\sum_{m\ne0}|J_0(4t_2\sin(\pi m\theta))u_m|^2&\le4\varepsilon^2,\\
\sum_{n\ne0}|J_0(4t_1\sin(\pi n\theta))v_n|^2&\le4\varepsilon^2.
\end{align}
Choose $m\in[L,M]$ by Lemma~\ref{lem:rotation-return}. Its horizontal compression argument has modulus at most one. Since $J_0(a)\ge1-a^2/4\ge3/4$ on this interval, $|u_m|\le8\varepsilon/3$. If $P_m$ projects onto the column of first index $m$, then $\|P_mG_2(-t_2)u\|_2=|u_m|$. Two triangle inequalities give
\[
 \|P_mG_1(-t_1)v\|_2\le14\varepsilon/3.
\]
Split $v$ into orthogonal parts according as $|a|\le1$ or $|a|>1$, where $a=4t_1\sin(\pi n\theta)$ on the $n$th fibre. The second diagonal estimate bounds the squared norm of the first part by $64\varepsilon^2/9$. For the second part, $1<|a|\le4R$ and $m+1\ge a^2/2$. Lemma~\ref{lem:high-bessel} gives $|J_m(a)|\ge 1/(2^{m+1}m!)\ge\kappa_R$. By orthogonality of the rows in the selected column, the squared norm of the second part is at most $196\varepsilon^2/(9\kappa_R^2)$. Combining the two bounds with $1-\varepsilon^2\le\|v\|_2^2$ proves \eqref{eq:uniform-poincare}.
\end{proof}
The constant is not claimed to be optimal. Its factorial form follows from the high-order coefficient estimate. The bilateral Bessel bound is substantially stronger near the coordinate axes.

\subsection{Joint stability and the commutative limit}
Identify the tracial Fourier spaces for all $\theta$ with $\ell^2(\mathbb Z^2)$ by matching their orthonormal Fourier bases. In this representation the $D_j$ are fixed, and write $F_{j,\theta}=\operatorname{ad}_{B_j}$. The Fourier coefficients in the recurrence lemma and $|e^{ia}-e^{ib}|\le|a-b|$ imply
\begin{align}
\|(F_{1,\theta}-F_{1,\eta})x\|_2&\le4\pi|\theta-\eta|\|D_2x\|_2,\\
\|(F_{2,\theta}-F_{2,\eta})x\|_2&\le4\pi|\theta-\eta|\|D_1x\|_2.
\end{align}
These inequalities follow by bounding each of the two weighted shifts separately. They assert continuity from $H^1$ to $L^2$, not operator-norm continuity on $L^2$.
\begin{theorem}[Joint Lipschitz stability]\label{thm:joint-stability}
For $s,t\in[-R,R]^2$ and real $\theta,\eta$,
\begin{equation}\label{eq:joint-stability}
 |\sqrt{\lambda_0(\theta,t)}-\sqrt{\lambda_0(\eta,s)}|
 \le4\|t-s\|_2+C_R|\theta-\eta|,
 \qquad C_R=4\pi R\sqrt{2+80R^2}.
\end{equation}
\end{theorem}
\begin{proof}
Write $q_0[x]=\|D_1x\|_2^2+\|D_2x\|_2^2$. Since $\|F_{j,\theta}\|\le4$, the triangle inequality squared gives $q_0[x]\le2\mathfrak q_t[x]+64R^2\|x\|_2^2$. Testing the Rayleigh quotient on $U$ and $V$ gives
\[
\lambda_0(\theta,t)\le1+8\min(t_1^2,t_2^2)\sin^2(\pi\theta)\le1+8R^2.
\]
Here the two shifted Fourier modes of each commutator are orthogonal. A normalized minimizing vector at $(\eta,s)$ exists by compact resolvent and satisfies $q_0[x]\le2+80R^2$. The two shift estimates above give
\[
\|\mathcal A_{\theta,t}x-\mathcal A_{\eta,s}x\|
\le4\|t-s\|_2+4\pi R|\theta-\eta|\sqrt{q_0[x]},
\]
where $\mathcal A$ is the pair of covariant derivatives in the Hilbert direct sum. Testing the variational infimum at this vector and exchanging the two parameter pairs proves the assertion.
\end{proof}
At integral $\theta$ the perturbations vanish and $\lambda_0=1$. Periodicity and \eqref{eq:joint-stability} therefore give
\[
\lambda_0(\theta,t)\ge(1-C_R\operatorname{dist}(\theta,\mathbb Z))_+^2.
\]
The maximum of this bound, \eqref{eq:uniform-poincare}, and \eqref{eq:bessel-gap} is a uniform analytical lower bound. Alternatively, joint continuity and universal ergodicity alone imply uniform positivity on $[0,1]\times[-R,R]^2$ by compactness. No Diophantine assumption is needed.
\section{Rational deformation and finite-rank spectral limits}
The arithmetic structure of a rational rotation provides a second mechanism for spectral exclusion. We first establish a global gap and then use the finite-dimensional reduction to identify the limiting spectra and determinants.
\subsection{Global gaps at fixed rational deformation}
The bounded-parameter Poincar\'e inequality leaves open whether the gap can tend to zero as the covariant parameters diverge. At a fixed rational deformation a different mechanism gives a bound independent of both covariant parameters. It uses the mass of a Bessel sequence on a sublattice, rather than an individual high-order coefficient.

For an integer $q\ge1$ and real $a$ define
\begin{equation}\label{eq:sublattice-mass}
 h_q(a)=\sum_{k\in\mathbb Z}|J_{kq}(a)|^2,
 \qquad c_q=\inf_{a\in\mathbb R}h_q(a).
\end{equation}
Here negative orders are defined by $J_{-m}(a)=(-1)^mJ_m(a)$. The fibre expansion follows by extracting all coefficients in the two exponential series of Lemma~\ref{lem:bessel}. In particular the Fourier coefficients of $e^{ia\sin u}$ are $J_m(a)$, and Parseval gives $\sum_m|J_m(a)|^2=1$.
\begin{lemma}[Uniform sublattice mass]\label{lem:sublattice-mass}
For every positive integer $q$, $c_q>0$. More precisely,
\begin{equation}\label{eq:sublattice-filter}
 h_q(a)=\frac1q\sum_{r=0}^{q-1}J_0\bigl(2a\sin(\pi r/q)\bigr),
 \qquad \lim_{|a|\to\infty}h_q(a)=\frac1q.
\end{equation}
\end{lemma}
\begin{proof}
The correlation of $e^{ia\sin u}$ with its translate by $v$ is, by Parseval,
\[
 \sum_{m\in\mathbb Z}|J_m(a)|^2 e^{imv}
 =\frac1{2\pi}\int_0^{2\pi}e^{ia(\sin(u+v)-\sin u)}\,du
 =J_0(2a\sin(v/2)).
\]
The last equality follows by expanding the exponential under the integral, or by the zero Fourier coefficient formula above. Averaging over $v=2\pi r/q$ gives \eqref{eq:sublattice-filter}, since the average of $e^{2\pi imr/q}$ is one for $q\mid m$ and zero otherwise. The integral representation
\[
 J_0(x)=\frac1\pi\int_{-1}^1\frac{\cos(xy)}{\sqrt{1-y^2}}\,dy
\]
implies $J_0(x)\to0$ as $|x|\to\infty$: approximate the integrable density in $L^1$ by step functions, whose oscillatory integrals tend to zero by direct integration. Thus only the term $r=0$ survives in the limit. The function $h_q$ is continuous by the finite sum formula. At $a=0$ it equals one; at $a\ne0$ Lemma~\ref{lem:high-bessel} gives a nonzero coefficient $J_{kq}(a)$ for sufficiently large positive $k$. Hence $h_q$ is everywhere positive. Its positive limit at infinity and continuity on compact intervals prove $c_q>0$.
\end{proof}
\begin{theorem}[Global gap for rational rotation parameters]\label{thm:rational-global}
If $\theta=p/q$ in lowest terms, then for all $t\in\mathbb R^2$,
\begin{equation}\label{eq:rational-global}
 \|M_t\|\le1-c_q,\qquad \lambda_0(\theta,t)\ge c_q>0.
\end{equation}
\end{theorem}
\begin{proof}
On $\mathcal H_0$, let $P_m$ and $P_n$ project onto the Fourier modes whose first and second indices, respectively, are divisible by $q$ (including zero). These projections commute. The operator $G_2$ fixes the range of $P_m$ pointwise and preserves the first index. Similarly $G_1$ fixes the range of $P_n$ pointwise and preserves the second index. In the overlap $E_VG_1(t_1)G_2(-t_2)E_U$, the contribution with $P_m$ inserted vanishes: $P_mG_2(-t_2)E_U=P_mE_U$, and $G_1$ fixes the horizontal axis, orthogonal to the vertical axis on $\mathcal H_0$. The contribution with $P_n$ inserted also vanishes, because $E_VG_1(t_1)P_n=E_VP_n$ and $E_VG_2(-t_2)E_U=0$. The same reasoning gives zero for the contribution with $P_mP_n$. Therefore
\[
 M_t=E_VG_1(t_1)(I-P_m)(I-P_n)G_2(-t_2)E_U.
\]
For a unit vertical basis vector $V^n$, the squared norm of $(I-P_m)G_1(-t_1)V^n$ is $1-h_q(4t_1\sin(\pi n\theta))$. Distinct vertical indices give orthogonal fibres. Consequently the squared norm of $E_VG_1(t_1)(I-P_m)$ is at most $1-c_q$. The same argument on horizontal fibres bounds the squared norm of $(I-P_n)G_2(-t_2)E_U$ by $1-c_q$. Multiplication and \eqref{eq:covariant-bound} prove the theorem.
\end{proof}
\begin{corollary}[Half-integer deformation]
If $\theta\in\mathbb Z+1/2$, then $\lambda_0(\theta,t)\ge1/(2\pi)$ for all real $t$.
\end{corollary}
\begin{proof}
For $q=2$, $h_2(a)=(1+J_0(2a))/2$. The integral representation and $1+\cos(xy)\ge0$ give
\[
 1+J_0(x)\ge\frac1\pi\int_{-1}^1(1+\cos(xy))\,dy
 =\frac2\pi(1+\sin x/x),
\]
with the continuous interpretation at zero. For $|x|\le\pi$ the sinc term is nonnegative; otherwise it is at least $-1/\pi>-1/2$. Thus $h_2(a)\ge1/(2\pi)$, as required.
\end{proof}
For $q=1$ the theorem recovers the commutative gap one. For general $q$, the constant depends on the denominator and $c_q\le1/q$ by \eqref{eq:sublattice-filter}. The theorem therefore does not establish a positive bound uniform in all deformation parameters as $\|t\|\to\infty$, nor does it imply that the actual gaps degenerate. It isolates a regime in which divergence of the covariant parameters alone cannot close the gap.

\subsection{Exact finite-rank reduction at rational deformation}
The sublattice estimate can be complemented by an exact reduction of the overlap, rather than a finite-section approximation. For $\theta=p/q$ in lowest terms, decompose the two nonconstant axes into residue classes modulo $q$. Denote their closed subspaces by $\mathcal U_r$ and $\mathcal V_s$, respectively, with $0\le r,s<q$. For $1\le r,s<q$ write
\[
 a_s=1-\omega^{-s}=|a_s|e^{i\varphi_s},\qquad
 b_r=\omega^{-r}-1=|b_r|e^{i\psi_r}.
\]
Extracting the coefficient of each shift from the two commuting exponential series in Lemma~\ref{lem:bessel} gives, for $m\equiv r$ and $n\equiv s$,
\begin{equation}\label{eq:residue-overlap}
 M_t(n,m)=e^{-im\varphi_s}J_{-m}(2t_1|a_s|)
 e^{in\psi_r}J_n(-2t_2|b_r|).
\end{equation}
Indeed the second propagator changes only the second index, and the first propagator must then change the first index by $-m$ to reach the vertical axis. All blocks involving a zero residue vanish: the relevant shift coefficient is zero, and a nonzero displacement is required to reach the other axis.
\begin{theorem}[Exact rational reduction]\label{thm:rational-rank}
For $\theta=p/q$ in lowest terms and real $t$, the overlap has rank at most $(q-1)^2$. Its nonzero squared singular values are the nonzero eigenvalues of a positive matrix of dimension $(q-1)^2$.
\end{theorem}
\begin{proof}
For each pair $(s,r)$ of nonzero residues, define vectors $f_{sr}\in\mathcal V_s$ and $g_{sr}\in\mathcal U_r$ by their coefficients
\begin{align*}
 f_{sr}(n)&=e^{in\psi_r}J_n(-2t_2|b_r|),\
 g_{sr}(m)&=\overline{e^{-im\varphi_s}J_{-m}(2t_1|a_s|)}.
\end{align*}
The coefficients outside the indicated residue classes are zero. Parseval ensures that these vectors belong to the respective Hilbert spaces. Equation~\eqref{eq:residue-overlap} gives $M_t=FG^*$, where $F$ and $G$ map the standard basis of $\mathbb C^{(q-1)^2}$ to $f_{sr}$ and $g_{sr}$, respectively. Thus the rank bound follows. Put $H=F^*F$ and $L=G^*G$. The nonzero eigenvalues, including multiplicities, of $M_t^*M_t=GHG^*$ coincide with those of $H^{1/2}LH^{1/2}$: these are the two products of $GH^{1/2}$ and its adjoint. This also proves the assertion if either Gram matrix is singular. For $q=1$ the overlap vanishes and the matrix is empty.
\end{proof}
In particular, with $W=H^{1/2}LH^{1/2}$, the real Fredholm determinants admit the exact finite-dimensional expressions
\begin{equation}\label{eq:rational-determinants}
 \mathscr D_1(t)=\det(I-W),\qquad
 \mathscr D(t)=e^{\operatorname{Tr}W}\det(I-W).
\end{equation}
These formulas do not require the evaluation of large rational integers. The dimension bound is quadratic in $q$; the number of nonzero residue classes alone does not imply a rank bound of $q-1$.

\begin{corollary}[Exact half-integer overlap]\label{cor:half-overlap}
If $\theta\in\mathbb Z+1/2$, then
\begin{equation}\label{eq:half-overlap}
 \|M_t\|^2=\frac{(1-J_0(8t_1))(1-J_0(8t_2))}{4}.
\end{equation}
Consequently $\lambda_0(\theta,t)\ge1-\|M_t\|$, and $\mathscr D_1(t)=1-\|M_t\|^2$.
\end{corollary}
\begin{proof}
There is only one nonzero residue class. The overlap is a single outer product, so its squared norm is the product of the squared norms of the two vectors. Each is the mass of the odd Bessel coefficients with argument $4t_j$, equal to $1-h_2(4t_j)=(1-J_0(8t_j))/2$ by \eqref{eq:sublattice-filter}. The determinant formula follows because there is at most one nonzero squared singular value. The spectral comparison is \eqref{eq:covariant-bound}.
\end{proof}
The exact norm in \eqref{eq:half-overlap} describes the angle between the covariant kernels, not the exact first positive eigenvalue of the covariant Laplacian. If both $|t_j|$ tend to infinity, the norm tends to $1/2$, and the comparison yields $\liminf\lambda_0(\theta,t)\ge1/2$.

\subsection{Large-parameter limits of the rational overlap}
The finite-rank reduction also allows us to take the large-parameter limit without interchanging an uncontrolled infinite matrix limit with a spectral operation. The key is a correlation identity on each residue class.
For $z\in\mathbb C$, define $B_k(z)$ as the Fourier coefficient of $\exp(z e^{iu}-\bar z e^{-iu})$. Thus $B_k(z)=e^{ik\arg z}J_k(2|z|)$ for $z\ne0$, and $B_k(0)=\delta_{k0}$. Write $\rho=e^{2\pi i/q}$ and, for nonzero $z,w$, put
\begin{equation}\label{eq:limit-correlation}
 K_r(z,w)=\frac1q\sum_{\substack{0\le l<q\\w\rho^l=z}}\rho^{-rl}.
\end{equation}
An empty sum is zero. Parseval applied to the product of the conjugate of the first generating function and the translated second generating function gives
\begin{align*}
 \sum_k\overline{B_k(z)}B_k(w)e^{ikv}
 &=\frac1{2\pi}\int_0^{2\pi}\exp\big((we^{iv}-z)e^{iu}\\
 &\qquad-\overline{(we^{iv}-z)}e^{-iu}\big)\,du\\
 &=J_0(2|we^{iv}-z|).
\end{align*}
The series is absolutely convergent by Cauchy--Schwarz and Parseval. Filtering the residue class and using the decay of $J_0$ established above yields
\begin{equation}\label{eq:limit-filter}
 \lim_{|T|\to\infty}\sum_{k\equiv r\ (\mathrm{mod}\ q)}
 \overline{B_k(Tz)}B_k(Tw)=K_r(z,w).
\end{equation}
\begin{theorem}[Asymptotic rational singular values]\label{thm:rational-limit}
Let $\theta=p/q$ be in lowest terms, $q\ge2$, and let $d=(q-1)^2$. Define two $d$-dimensional matrices, indexed by pairs of nonzero residues, by
\begin{align}
 H_\infty[(s,r),(s',r')]&=\delta_{ss'}K_s(b_r,b_{r'}),\\
 L_\infty[(s,r),(s',r')]&=\delta_{rr'}K_r(a_s,a_{s'}).
\end{align}
Then, as $\min(|t_1|,|t_2|)\to\infty$, the squared singular values of $M_t$, padded with zeros to length $d$, converge to the eigenvalues of
\begin{equation}
 W_\infty=H_\infty^{1/2}L_\infty H_\infty^{1/2}.
\end{equation}
In particular the overlap norm has a limit. For odd $q$ every limiting squared singular value equals $q^{-2}$. For even $q$ the limiting norm is at most $2/q$.
\end{theorem}
\begin{proof}
In the notation of Theorem~\ref{thm:rational-rank}, the coefficients of $f_{sr}$ and $g_{sr}$ are respectively $B_n(-t_2 b_r)$ and $B_m(-t_1 a_s)$ on their residue classes. For the latter identity use $J_{-m}(x)=(-1)^mJ_m(x)$. Distinct residue subspaces are orthogonal. Equation~\eqref{eq:limit-filter} therefore gives entrywise convergence of the two Gram matrices to the displayed matrices. In fixed finite dimension this is norm convergence, and the limits are positive. Continuity of the positive square root and the variational characterization of ordered eigenvalues give the claimed convergence.

To identify the odd-denominator case, note that $|a_s|=|a_{s'}|$ implies $s'=s$ or $s'=q-s$, by coprimality of $p,q$. In the second case $a_{q-s}/a_s=-\omega^s$. For odd $q$ this ratio is not a $q$th root of unity, so only diagonal terms survive in \eqref{eq:limit-correlation}. The same argument applies to $b_r=-a_r$. Thus both limiting Gram matrices equal $I_d/q$. For even $q$ each row has at most two nonzero entries, each of modulus $1/q$ (there is at most one rotation mapping one nonzero complex number to another). The Hermitian row-sum bound gives $\|H_\infty\|,\|L_\infty\|\le2/q$, proving the stated norm bound.
\end{proof}
For odd $q\ge3$ the spectral comparison and the determinant formulas consequently give
\begin{align}
 \liminf\lambda_0(p/q,t)&\ge1-1/q,\\
 \lim\mathscr D_1(t)&=(1-q^{-2})^{(q-1)^2},\\
 \lim\mathscr D(t)&=e^{(q-1)^2/q^2}(1-q^{-2})^{(q-1)^2}.
\end{align}
All limits here concern simultaneous divergence of both absolute covariant parameters. For even $q\ge4$ the same comparison gives a lower limit at least $1-2/q$; the half-integer case has the sharper exact limit already obtained in Corollary~\ref{cor:half-overlap}. These are limits of the overlap and lower bounds for the Laplacian gap, not an identification of the limiting Laplacian spectrum. The argument is for fixed $q$ and does not establish uniform convergence as the denominator grows.

\subsection{Exact limiting spectrum for even denominators}
For even denominators the limiting matrices admit an explicit spectral decomposition. Write $q=2h$ and $k=h-1$. The involution $r\mapsto-r$ on nonzero residues has $k$ two-element orbits and the singleton $\{h\}$. The two limiting Gram matrices preserve the coordinate spaces indexed by products of these orbits. There are $k^2$ four-dimensional blocks, $2k$ two-dimensional blocks, and one singleton.
\begin{theorem}[Even-denominator limiting spectrum]\label{thm:even-limit}
For $q=2h$, the limiting singular values, padded to length $(q-1)^2$, are $2/q$ with multiplicity $k^2$, $\sqrt2/q$ with multiplicity $2k$, $1/q$ with multiplicity one, and zero with multiplicity $(q-1)^2-h^2$. In particular the limiting norm is $2/q$ for $q\ge4$ and $1/2$ for $q=2$.
\end{theorem}
\begin{proof}
On a product of two two-element orbits, order each orbit by a representative and its negative. Since $a_{-r}=-\omega^r a_r$ and $b_r=-a_r$, the off-diagonal entry of $qH_\infty$ from $r$ to $-r$ at fixed $s$ is $\alpha=(-1)^s\omega^{sr}$; at $-s$ it is $\bar\alpha$. Similarly the entry of $qL_\infty$ from $s$ to $-s$ at fixed $r$ is $\beta=(-1)^r\omega^{rs}$; at $-r$ it is $\bar\beta$. Hence $H_\infty=(2/q)P$ and $L_\infty=(2/q)Q$, with $P,Q$ orthogonal projections of rank two. A unit vector spanning the range of each two-by-two block of $P$ has coordinates $(1,\bar\alpha)/\sqrt2$ (or the conjugate vector at $-s$); the analogous vectors for $Q$ use $\beta$. The matrix of inner products between these two orthonormal bases is
\[
 C=\frac12\begin{pmatrix}1&\alpha\\\bar\beta&\bar\alpha\beta\end{pmatrix}.
\]
Because $\alpha\bar\beta=(-1)^{s-r}$ is real, $\det C=0$, while $\operatorname{Tr}(C^*C)=1$. Thus the squared singular values of $C$ are $1,0$. The compression $PQP$ on the range of $P$ has precisely these eigenvalues, so the four-dimensional block of $W_\infty$ has eigenvalues $4/q^2,0,0,0$.

On a product of a singleton and a two-element orbit, one Gram matrix is $I_2/q$ and the other is $2/q$ times a rank-one orthogonal projection. The eigenvalues of the corresponding block of $W_\infty$ are therefore $2/q^2,0$. On the product of two singletons both Gram matrices equal $1/q$, giving $1/q^2$. Counting the blocks and taking square roots proves the assertion, including $q=2$ when $k=0$.
\end{proof}
In particular the limiting rank is $h^2$ (the rank of the limiting squared-singular-value matrix, not necessarily the rank at finite parameters). The determinant formulas give
\begin{align}
 \lim\mathscr D_1(t)&=(1-4/q^2)^{k^2}(1-2/q^2)^{2k}(1-1/q^2),\\
 \lim\mathscr D(t)&=e^{(q-1)^2/q^2}\lim\mathscr D_1(t).
\end{align}
For $q=2$ the absent factors are interpreted as empty products. The trace in the exponential follows from $4k^2+4k+1=(q-1)^2$. As in the odd case, the iterated limit of the ordinary determinant as $q\to\infty$ through even denominators is $e^{-1}$, and that of the regularized determinant is $1$: the logarithm differs from minus the trace by a quantity tending to zero, since the largest limiting eigenvalue tends to zero and the trace stays bounded. These conclusions concern fixed-denominator large-parameter limits followed by a denominator limit, not a joint limit. The exact overlap norm limit does not identify the limiting first positive eigenvalue of the covariant Laplacian.

\subsection{Uniform rates and joint denominator limits}
The preceding classification concerns a fixed denominator. To pass to a joint limit, the distances between distinct rotated Bessel arguments must be controlled uniformly in the numerator and denominator.
\begin{lemma}[Separation of rational arguments]\label{lem:rational-separation}
For $q\ge2$, $z,w\in\{a_1,\ldots,a_{q-1}\}$ and $0\le l<q$, either $w\rho^l=z$ or $|w\rho^l-z|\ge4/q^2$. The same holds for the arguments $b_r$.
\end{lemma}
\begin{proof}
The distinct radii are $2\sin(\pi j/q)$, $1\le j\le\lfloor q/2\rfloor$. For distinct indices $i<j$ their difference is $4\cos(\pi(i+j)/(2q))\sin(\pi(j-i)/(2q))\ge4/q^2$, since both factors are at least $\sin(\pi/(2q))\ge1/q$. The reverse triangle inequality handles unequal radii. For equal radii the arguments coincide or correspond to opposite residues; their ratio is then a $2q$th root of unity, by the identity used in Theorem~\ref{thm:rational-limit}. A nonzero angular difference gives distance at least $2|z|\sin(\pi/(2q))\ge8/q^2$. Negating both arguments does not change distances.
\end{proof}
For completeness, there is an absolute constant $C$ such that $|J_0(x)|\le C|x|^{-1/2}$ for $x\ne0$. Indeed, use $J_0(x)=\pi^{-1}\int_0^\pi e^{ix\cos u}\,du$ (the imaginary part cancels). For $x\ge1$ remove the two endpoint intervals of length $d=x^{-1/2}$. Their contribution before division by $\pi$ is at most $2d$. Integration by parts on $[d,\pi-d]$ bounds the remaining integral by $4/(x\sin d)$, using the total variation of $1/\sin u$. Since $\sin d\ge2d/\pi$, the desired estimate follows. For $|x|<1$ use $|J_0(x)|\le1$, and for negative $x$ use evenness.
The minimum separation alone overestimates the contribution of most rotations. The following averaging argument retains their angular distribution.
\begin{lemma}[Averaged rational separation]\label{lem:averaged-separation}
For the arguments of Lemma~\ref{lem:rational-separation},
\begin{equation}
 \frac1q\sum_{\substack{0\le l<q\\w\rho^l\ne z}}|w\rho^l-z|^{-1/2}\le 2\sqrt q.
\end{equation}
\end{lemma}
\begin{proof}
Write $A=|z|$, $B=|w|$, and let $d_l\in[0,\pi]$ be the angular distance between $z$ and $w\rho^l$. Since $A,B\ge4/q$, the identity
\[
 |w\rho^l-z|^2=(A-B)^2+4AB\sin^2(d_l/2)
\]
gives $|w\rho^l-z|\ge8d_l/(\pi q)$. In increasing order the distances satisfy $d_{(j)}\ge\pi j/q$ for $1\le j<q$: an arc of length $2d_{(j)}<2\pi$ containing $j+1$ equally spaced points has length at least $2\pi j/q$. The closest term, if nonzero, is bounded using Lemma~\ref{lem:rational-separation}; if zero it is omitted. The average is therefore bounded by $1/2+8^{-1/2}\sum_{j=1}^{q-1}j^{-1/2}\le2\sqrt q$, using integral comparison.
\end{proof}
The complementary residue supports of the Gram matrices give a further simplification. Indeed $H_{(s,r),(s',r')}=0$ unless $s=s'$, and $L_{(s,r),(s',r')}=0$ unless $r=r'$. Consequently
\begin{equation}\label{eq:direct-trace}
 \operatorname{Tr}W=\sum_{s,r=1}^{q-1}H_{(s,r),(s,r)}L_{(s,r),(s,r)}.
\end{equation}
This identity explains why the trace limit does not depend on parity, even though the limiting singular spectrum does.
\begin{theorem}[Joint rational large-parameter limit]\label{thm:joint-rational}
Put $T=\min(|t_1|,|t_2|)>0$. There is an absolute constant $C_0$ such that, uniformly in reduced $p/q$, $q\ge2$,
\begin{equation}\label{eq:joint-gram}
 \|H-H_\infty\|,\ \|L-L_\infty\|\le C_0q^{3/2}/\sqrt T.
\end{equation}
In particular, with $\varepsilon=C_0q^{3/2}/\sqrt T$,
\begin{align}
 \|M_t\|&\le 2/q+\varepsilon,\\
 |\operatorname{Tr}W-(q-1)^2/q^2|&\le 2\varepsilon+\varepsilon^2.\label{eq:joint-trace}
\end{align}
Along any sequence with $q\to\infty$ and $T/q^3\to\infty$, the overlap norm tends to zero, $\operatorname{Tr}W\to1$, and
\begin{equation}\label{eq:joint-det}
 \mathscr D_1(t)\to e^{-1},\qquad \mathscr D(t)\to1,
 \qquad \liminf\lambda_0(p/q,t)\ge1.
\end{equation}
\end{theorem}
\begin{proof}
The zero arguments in the residue correlation formula cancel exactly against the limiting matrix. The Bessel decay estimate and Lemma~\ref{lem:averaged-separation} bound each remaining averaged coefficient by $C_0\sqrt{q/T}$, increasing the absolute constant if needed. Each Gram row has at most $q-1$ potentially nonzero entries. The Hermitian row-sum bound proves \eqref{eq:joint-gram}. The limiting Gram norms are at most $2/q$, hence $\|M_t\|\le\sqrt{\|H\|\|L\|}\le2/q+\varepsilon$.

For the trace, each diagonal entry of either limiting Gram matrix equals $1/q$. The diagonal errors have modulus at most $C_0\sqrt{q/T}=\varepsilon/q$. Thus each summand in \eqref{eq:direct-trace} differs from $1/q^2$ by at most $(2\varepsilon+\varepsilon^2)/q^2$. Summing proves \eqref{eq:joint-trace}. Under the stated scaling $\varepsilon\to0$. For a positive matrix $W$ of norm less than one, summation of the scalar logarithmic series gives
\[
 0\le-\log\det(I-W)-\operatorname{Tr}W
 \le\frac{\|W\|\operatorname{Tr}W}{2(1-\|W\|)}.
\]
The determinant formulas \eqref{eq:rational-determinants} and spectral comparison now give \eqref{eq:joint-det}.
\end{proof}
For fixed $q$, the same estimates also give a direct quantitative control of the determinant limits without estimating the square root of a possibly singular Gram matrix. Indeed, Sylvester's determinant identity gives $\det(I-W)=\det(I-HL)$, and
\[
 \|HL-H_\infty L_\infty\|
 \le e(4/q+e).
\]
For $T\ge1$ and fixed $q$, the matrices $I-HL$ and $I-H_\infty L_\infty$ have uniformly bounded norms. Multilinearity in their columns and Hadamard's inequality therefore bound the difference of their determinants by a constant depending only on $q$ times $\|HL-H_\infty L_\infty\|$. Together with \eqref{eq:joint-trace} and the mean-value theorem for the exponential, this proves
\begin{equation}
 |\mathscr D_1(t)-\mathscr D_{1,\infty}|
 +|\mathscr D(t)-\mathscr D_\infty|\le C_q T^{-1/2},
 \qquad T\ge1,
\end{equation}
where the limiting determinants are those computed above for the corresponding parity. This estimate does not require invertibility of either limiting Gram matrix.
The cubic scaling is sufficient, not claimed necessary or optimal. The lower limit for the covariant gap does not assert convergence of that gap to one.

\section{Irrational deformation and anisotropic spectral laws}
We now distinguish two routes to irrational spectral limits: transfer from rational approximants and a direct anisotropic analysis. The latter leads to a limiting density and quantitative spectral distribution results.
\subsection{Transfer from rational to irrational deformation}
The joint rational limit does not automatically imply an irrational limit, since the covariant parameters also vary. We quantify this obstruction in the common Fourier realization. Write $R=\max(|t_1|,|t_2|)$ and $d=|\theta-\eta|$.
\begin{theorem}[Deformation stability of the overlap]\label{thm:overlap-transfer}
For every integer $N\ge16e(R+1)$,
\begin{equation}
 \|M_{\theta,t}-M_{\eta,t}\|_{\mathcal S_2}
 \le 8\pi\sqrt2 RN^{3/2}d+2^{2-N}.
\end{equation}
\end{theorem}
\begin{proof}
On a fixed vertical fibre $n$, the difference of the two bounded skew-adjoint generators has norm at most $4\pi |n|d$, by the two shift coefficients and $|e^{iu}-e^{iv}|\le |u-v|$. Duhamel's identity and unitarity give the corresponding exponential difference bound $4\pi |t_1||n|d$. The horizontal fibre bound is $4\pi |t_2||m|d$.
Write the overlap entry as $A_\theta(n,m)B_\theta(n,m)$, where $A$ is the coefficient from $(m,n)$ to $(0,n)$ and $B$ from $(m,0)$ to $(m,n)$. Each row of $A$ and each column of $B$ has squared sum at most one by unitarity. The directional factorial bound proved above is $e^{4R}(4R)^k/k!$ at displacement $k$. For $k>N$, the inequality $k!\ge(k/e)^k$ (from integral comparison for $\log(k!)$) bounds this by $2^{-k}$, since $4eR/k\le1/4$ and $4R\le k\log2$. Thus the squared Hilbert--Schmidt mass in columns $|m|>N$ is at most $2\sum_{k>N}4^{-k}$, using the column normalization of $B$. The same estimate for rows $|n|>N$ follows from the row normalization of $A$. Their union has squared mass at most $4\sum_{k>N}4^{-k}\le 2^{2-2N}$. Denote the axis cutoffs by $P_N^U,P_N^V$.

On the retained rectangle, expand the difference as $A_\theta(B_\theta-B_\eta)+(A_\theta-A_\eta)B_\eta$. For the first term the pointwise bound on the second factor is $4\pi |t_2|Nd$, and the sum of squares of the first factor is at most $2N$ by row normalization. The second term is treated by column normalization. The triangle inequality gives $4\pi\sqrt2(|t_1|+|t_2|)N^{3/2}d$. Adding the two tails proves the assertion.
\end{proof}
\begin{corollary}[Conditional irrational large-parameter limit]\label{cor:irrational-transfer}
Let $\theta$ be fixed and irrational, and let reduced $p_j/q_j$ tend to $\theta$ with $q_j\to\infty$. Suppose $T_j=\min(|t_{1,j}|,|t_{2,j}|)$ and $R_j=\max(|t_{1,j}|,|t_{2,j}|)$ satisfy
\begin{equation}
 T_j/q_j^3\to\infty,\qquad
 (R_j+1)^{5/2}|\theta-p_j/q_j|\to0.
\end{equation}
Then at deformation $\theta$ along this sequence the overlap norm tends to zero, its squared Hilbert--Schmidt norm tends to one, the ordinary determinant tends to $e^{-1}$, the regularized determinant tends to one, and $\liminf\lambda_0(\theta,t_j)\ge1$.
\end{corollary}
\begin{proof}
Choose $N_j=\lceil16e(R_j+1)\rceil$. The preceding theorem gives convergence of the difference of overlaps to zero in Hilbert--Schmidt norm. Theorem~\ref{thm:joint-rational} gives the rational norm and squared Hilbert--Schmidt norm limits, which therefore transfer by the triangle inequality. The positive trace-class operator $M^*M$ has norm tending to zero and trace tending to one. The scalar logarithmic series estimate used in Theorem~\ref{thm:joint-rational} applies equally to its summable eigenvalues, giving the determinant limits. Spectral comparison yields the gap lower limit.
\end{proof}
For example, if $|\theta-p_j/q_j|\le q_j^{-\mu}$ along a sequence with $\mu>15/2$, take $t_{1,j}=t_{2,j}=q_j^\alpha$ with $3<\alpha<2\mu/5$. This includes Liouville numbers. The usual approximation bound of order $q_j^{-2}$ alone does not imply the two hypotheses; no unconditional large-parameter limit for every irrational deformation follows from this argument.

\subsection{Direct anisotropic limits at irrational deformation}
The preceding transfer theorem concerns two growing covariant parameters. A different limit can be determined directly when one parameter is fixed. The dispersion of individual Bessel coefficients does not imply disappearance of the total mass: it is the distribution of that mass modulo the rotation which matters.
\begin{lemma}[Bessel mass along an irrational rotation]\label{lem:weighted-bessel}
Let $\theta$ be irrational and let $f$ be a continuous one-periodic function. Then
\begin{equation}
 \lim_{|a|\to\infty}\sum_{n\in\mathbb Z}|J_n(a)|^2 f(n\theta)=\int_0^1 f(y)\,dy.
\end{equation}
\end{lemma}
\begin{proof}
For $f(y)=e^{2\pi i k y}$ the correlation identity in Lemma~\ref{lem:sublattice-mass} gives the sum $J_0(2a\sin(\pi k\theta))$. This equals one for $k=0$ and tends to zero for every nonzero integer $k$. The assertion follows for trigonometric polynomials by linearity, and for continuous periodic functions by uniform approximation by trigonometric polynomials, since the Bessel weights are nonnegative and sum to one. For completeness, such approximation follows by convolution with the Fej\'er kernels $K_N(y)=N^{-1}|\sum_{j=0}^{N-1}e^{2\pi i j y}|^2$: they have integral one and their integral outside any neighbourhood of the integers tends to zero by the geometric sum formula. Uniform continuity then gives uniform convergence of the convolutions.
\end{proof}
\begin{theorem}[Direct anisotropic trace limit]\label{thm:anisotropic}
For every irrational $\theta$ and every fixed real $s$,
\begin{equation}\label{eq:anisotropic}
 \lim_{|T|\to\infty}\|M_{\theta,(s,T)}\|_{\mathcal S_2}^2
 =1-\int_0^1 J_0(4s\sin(\pi y))^2\,dy.
\end{equation}
The analogous assertion holds with the two covariant coordinates exchanged.
\end{theorem}
\begin{proof}
The exact fibre coefficients give the squared overlap entry as
\[
 |J_m(4s\sin(\pi n\theta))|^2 |J_n(4T\sin(\pi m\theta))|^2,
\]
for $m,n\ne0$. For each fixed $m\ne0$, apply Lemma~\ref{lem:weighted-bessel} with $a=4T\sin(\pi m\theta)$ and $f(y)=|J_m(4s\sin(\pi y))|^2$. This function is continuous and one-periodic by the parity of integer-order Bessel functions. The omitted term $n=0$ vanishes because $J_m(0)=0$. The resulting column mass tends to $\int_0^1 f(y)\,dy$. The Bessel series bounds the column mass uniformly in $T$ by $e^{8s^2}(2|s|)^{2|m|}/(|m|!)^2$, using Parseval for the second factor. This summable majorant permits passage to the limit in the sum over $m\ne0$. Parseval for the first factor gives the displayed integral. Exchanging the coordinates proves the other assertion.
\end{proof}
For $s\ne0$ the right-hand side of \eqref{eq:anisotropic} is strictly positive and strictly less than one: $J_0(0)=1$, and its series gives $J_0(x)=1-x^2/4+O(x^4)$ near zero. Thus the trace does not vanish in this anisotropic regime. By dominated convergence the right-hand side tends to one as $|s|\to\infty$, giving an iterated irrational trace limit, not a joint limit.

The preceding trace formula supplies the summable column majorant used below. The trace formula can in fact be strengthened to an operator limit. The essential issue is to exclude correlations between distinct columns, rather than merely to control their individual masses.
\begin{theorem}[Anisotropic trace-norm limit]\label{thm:anisotropic-operator}
For irrational $\theta$ and fixed $s\in\mathbb R$, let $D_s$ be the diagonal operator on the nonconstant horizontal axis with entries
\begin{equation}
 d_m(s)=\int_0^1 J_m(4s\sin(\pi y))^2\,dy,\qquad m\ne0.
\end{equation}
Then $M_{\theta,(s,T)}^*M_{\theta,(s,T)}\to D_s$ in trace norm as $|T|\to\infty$. In particular the limiting squared singular values are the decreasing rearrangement of the $d_m(s)$.
\end{theorem}
\begin{proof}
Write $b_m=\omega^{-m}-1$. If $b_{m'}\omega^k=b_m$, equality of moduli and irrationality imply $m'=m$ or $m'=-m$. In the first case $k=0$; in the second, $b_{-m}=-\omega^m b_m$ would imply $\omega^{m+k}=-1$, impossible for irrational $\theta$. Thus the only resonance is $m'=m$, $k=0$.

The exact overlap entry is $B_{-m}(s(1-\omega^{-n}))B_n(-Tb_m)$, with $B_j$ as defined in the rational correlation calculation. For fixed $m,m'$, the product of the first factors in the column inner product is the continuous periodic function
\[
 f(y)=\overline{B_{-m}(s(1-e^{-2\pi iy}))}B_{-m'}(s(1-e^{-2\pi iy})).
\]
For a Fourier character $e^{2\pi iky}$ the correlation of the second factors is exactly $J_0(2|T|\,|b_{m'}\omega^k-b_m|)$. The resonance calculation and the decay of $J_0$ therefore give the limit $\delta_{mm'}\int_0^1 f(y)\,dy$ for trigonometric polynomials in place of $f$. Uniform approximation extends this to $f$, since Cauchy--Schwarz and Parseval bound the sum of the absolute products of the second factors by one. The omitted zero row contributes nothing for nonzero $m,m'$. This proves entrywise convergence to $D_s$.

To justify the stronger topology, let $P_N$ project onto $0<|m|\le N$, and write $M=M_{\theta,(s,T)}$. The summable column majorant in Theorem~\ref{thm:anisotropic} gives $\sup_T\|M\|_2<\infty$ and $\sup_T\|M(I-P_N)\|_2\to0$, where the norms here are Hilbert--Schmidt norms. The trace-ideal product inequality gives
\[
 \|M^*M-P_NM^*MP_N\|_1
 \le 2\|M\|_2\|M(I-P_N)\|_2.
\]
The same summable majorant bounds the diagonal entries of $D_s$, so its trace-norm tail tends to zero. For fixed $N$, entrywise convergence implies trace-norm convergence of the finite compressions. Taking first $|T|\to\infty$ and then $N\to\infty$ proves the assertion. The variational principle gives convergence of the ordered eigenvalues.
\end{proof}
\begin{corollary}[Anisotropic determinants and iterated limits]
For irrational $\theta$ and fixed $s$, the overlap norm tends to $\sqrt{\sup_{m\ne0}d_m(s)}$, and the ordinary and regularized determinants tend respectively to
\[
 \prod_{m\ne0}(1-d_m(s)),\qquad
 \prod_{m\ne0}(1-d_m(s))e^{d_m(s)}.
\]
Taking subsequently $|s|\to\infty$, these limits tend to $e^{-1}$ and $1$, respectively, and the limiting overlap norm tends to zero. In particular the corresponding iterated lower limit of the covariant gap is at least one.
\end{corollary}
\begin{proof}
Trace-norm continuity of the determinants gives the products. Their positivity follows from $\sum_{m\ne0}d_m(s)<1$, by Theorem~\ref{thm:anisotropic}. For the second limit, Parseval applied to the Bessel correlation identity yields
\[
 \sum_{m\in\mathbb Z}|J_m(a)|^4
 =\frac1{2\pi}\int_0^{2\pi}J_0(2a\sin(v/2))^2\,dv\longrightarrow0
\]
by dominated convergence. Thus $\sup_m|J_m(a)|^2\to0$. Dominated convergence in $y$ gives $\sup_m d_m(s)\to0$, whereas the trace formula gives $\sum_{m\ne0}d_m(s)\to1$. The logarithmic determinant estimate used in the joint rational limit proves the claimed iterated limits. The gap assertion follows from the overlap comparison. No joint irrational limit is asserted.
\end{proof}

\subsection{Generating functions and limiting spectral distributions}
The diagonal limit separates the dependence on the deformation from the distribution of Fourier indices. To describe the latter, we temporarily restore the zero index, setting $d_0(s)=\int_0^1 J_0(4s\sin(\pi y))^2\,dy$. This does not add a zero mode to the covariant operator: it simply completes the sequence to a probability distribution by Parseval.
\begin{proposition}[Generating function and convolution]\label{prop:generating}
For real $s,v$,
\begin{equation}\label{eq:generating}
 \sum_{m\in\mathbb Z}d_m(s)e^{imv}=J_0(4s\sin(v/2))^2.
\end{equation}
In particular,
\begin{equation}
 d_m(s)=\sum_{k\in\mathbb Z}J_k(2s)^2J_{m-k}(2s)^2.
\end{equation}
The second and fourth moments of this probability distribution are $4s^2$ and $4s^2+36s^4$, respectively.
\end{proposition}
\begin{proof}
The Bessel correlation identity and absolute summability give the generating function as $\int_0^1 J_0(8s\sin(\pi y)\sin(v/2))\,dy$. To evaluate it, use
\[
 \frac1\pi\int_0^\pi J_0(2z\sin u)\,du=J_0(z)^2.
\]
Indeed, integrating the entire series termwise gives the coefficient of $z^{2k}$ as
\[\frac{(-1)^k(2k)!}{4^k(k!)^4}.\]
Indeed, for $I_k=\pi^{-1}\int_0^\pi\sin^{2k}u\,du$, integration by parts gives $I_k=(2k-1)I_{k-1}/(2k)$, with $I_0=1$. The same coefficient follows from the Cauchy product and the identity
\[\sum_{j=0}^k\binom{k}{j}^2=\binom{2k}{k},\]
obtained by extracting the coefficient of $x^k$ in $(1+x)^{2k}$. This proves \eqref{eq:generating}. The correlation identity for $J_k(2s)^2$ and uniqueness of Fourier coefficients give the convolution formula. The factorial bound justifies differentiation termwise at zero. Expanding the right-hand side gives
\[1-2s^2v^2+(s^2/6+3s^4/2)v^4+O(v^6),\]
which yields the stated moments.
\end{proof}
The convolution identifies the index distribution as the law of a sum of two independent integer-valued variables with probabilities $J_k(2s)^2$. The second moment identifies the natural scale as $|s|$.
\begin{theorem}[Rescaled spectral distribution]\label{thm:rescaled-law}
As $|s|\to\infty$, the probability measures
\begin{equation}
 \mu_s=\sum_{m\in\mathbb Z}d_m(s)\delta_{m/(4|s|)}
\end{equation}
converge weakly to the law of $(X+Y)/2$, where $X,Y$ are independent with density $\mathbf1_{(-1,1)}(x)/(\pi\sqrt{1-x^2})$. The limiting density on $0<|x|<1$ is
\begin{equation}\label{eq:elliptic-density}
 f(x)=\frac{2}{\pi^2}K(\sqrt{1-x^2}),\qquad
 K(k)=\int_0^{\pi/2}\frac{du}{\sqrt{1-k^2\sin^2u}}.
\end{equation}
It vanishes outside $[-1,1]$.
\end{theorem}
\begin{proof}
By \eqref{eq:generating}, the characteristic function converges pointwise to $J_0(\xi/2)^2$. The substitution $x=\cos u$ in the integral for $J_0$ identifies this as the characteristic function of $(X+Y)/2$. For completeness, the second moment of $\mu_s$ is $1/4$, so the measures are tight by Chebyshev's inequality. Every weakly convergent subsequence has the stated characteristic function, and uniqueness of Fourier transforms of probability measures identifies its limit. Tightness and subsequential compactness therefore imply weak convergence of the whole family. Equivalently one may apply the continuity theorem for characteristic functions.

By symmetry it suffices to compute the density for $0<x<1$. Convolution and the scaling by two give
\[
 f(x)=\frac2{\pi^2}\int_{2x-1}^1
 \frac{du}{\sqrt{(1-u^2)(1-(2x-u)^2)}}.
\]
Put $u=x+v$. The product under the radical becomes $((1-x)^2-v^2)((1+x)^2-v^2)$. The substitution $v=(1-x)\sin w$ gives
\[
 f(x)=\frac4{\pi^2(1+x)}K\left(\frac{1-x}{1+x}\right).
\]
To verify the equivalent form \eqref{eq:elliptic-density} directly, put $k=(1-x)/(1+x)$ and substitute $\sin\phi=(1+k)\sin w/(1+k\sin^2w)$ in $K(2\sqrt{k}/(1+k))$. The substitution is increasing from zero to one in sine coordinates; differentiation gives $d\phi/\sqrt{1-4k\sin^2\phi/(1+k)^2}=(1+k)dw/\sqrt{1-k^2\sin^2w}$. Thus $K(\sqrt{1-x^2})=2K(k)/(1+x)$, proving the formula. The singularity at zero is integrable because the density is a convolution of probability densities. As a normalization check, independence and the arcsine moments $\mathbb E X^2=1/2$, $\mathbb E X^4=3/8$ give
\[
 \int_{-1}^1 f(x)\,dx=1,\qquad
 \int_{-1}^1 x^2f(x)\,dx=\frac14,\qquad
 \int_{-1}^1 x^4f(x)\,dx=\frac9{64}.
\]
The arcsine moments follow by substituting $X=\cos u$ with $u$ uniform on $[0,\pi]$ and integrating the even powers of cosine.
\end{proof}
\begin{corollary}[Quantitative dispersion of the diagonal limit]
As $|s|\to\infty$,
\begin{equation}
 \|D_s\|\le d_0(s)=O\left(\frac{\log(2+|s|)}{|s|}\right).
\end{equation}
The limiting overlap norm is $O(\sqrt{\log|s|/|s|})$, and the anisotropic ordinary and regularized determinant limits differ from $e^{-1}$ and $1$, respectively, by $O(\log|s|/|s|)$.
\end{corollary}
\begin{proof}
The convolution formula and Cauchy--Schwarz give $d_m(s)\le\sum_k J_k(2s)^4=d_0(s)$, the last equality following from the same convolution formula and parity. Write $S=|s|\ge2$. On $0\le y\le1/2$, $\sin(\pi y)\ge2y$. The previously proved bound $|J_0(a)|\le\min(1,C|a|^{-1/2})$ and symmetry about $y=1/2$ give
\[
 d_0(s)\le 2\int_0^{1/S}\!dy+\frac{C^2}{4S}\int_{1/S}^{1/2}\frac{dy}{y}.
\]
This is $O(\log(2+S)/S)$. The trace equals $1-d_0(s)$ and the overlap norm limit equals $\sqrt{\|D_s\|}$. The logarithmic determinant remainder is bounded by $\|D_s\|\operatorname{Tr}D_s/(2(1-\|D_s\|))$ for large $S$. Exponentiation yields both determinant estimates. These are rates in the second stage of the iterated limit; no uniform rate in the first stage is asserted.
\end{proof}

\subsection{Sharp logarithmic dispersion and determinant corrections}
The preceding upper bound can be sharpened to an asymptotic equivalent. The logarithm arises from the nonoscillatory part of the squared Bessel function, rather than from a loss in the estimate.
\begin{theorem}[Sharp dispersion at fixed Fourier index]\label{thm:sharp-dispersion}
For each fixed integer $m$, as $S=|s|\to\infty$,
\begin{equation}
 d_m(s)=\frac{\log S}{2\pi^2 S}+O_m(S^{-1}).
\end{equation}
Consequently the same expansion holds for $\|D_s\|$, and the anisotropic limiting overlap norm is asymptotic to $\sqrt{\log S/(2\pi^2 S)}$.
\end{theorem}
\begin{proof}
We first recall the fixed-order asymptotic, with a short derivation to specify the required remainder. The Fourier integral for integer $m$ is
\[
 i^m J_m(x)=\frac1\pi\int_0^\pi e^{ix\cos u}\cos(mu)\,du.
\]
With $r=1-\cos u$, the amplitude becomes $\cos(m\arccos(1-r))/\sqrt{r(2-r)}$. The numerator is a polynomial in $1-r$ (by the cosine recurrence). Near $r=0$ the amplitude is $1/\sqrt{2r}+O_m(\sqrt r)$; near $r=2$ it is $(-1)^m/\sqrt{2(2-r)}+O_m(\sqrt{2-r})$. Subtract these leading terms with smooth cutoffs equal to one near the respective endpoints. The remainder is absolutely continuous with integrable derivative, so integration by parts bounds its Fourier integral by $O_m(x^{-1})$. For an endpoint cutoff $\chi$, the integral of $\chi(r)r^{-1/2}e^{-ixr}$ equals $\sqrt\pi e^{-i\pi/4}x^{-1/2}+O(x^{-1})$: the full improper integral follows by Abel damping from the Gaussian integral $\int_0^\infty r^{-1/2}e^{-zr}dr=\sqrt\pi z^{-1/2}$ for $\Re z>0$, and the cutoff error is $O(x^{-1})$ by integration by parts. The opposite endpoint gives the conjugate phase. Combining the two terms yields
\[
 J_m(x)=\sqrt{\frac2{\pi x}}\cos(x-m\pi/2-\pi/4)+O_m(x^{-1}).
\]
Thus $J_m(x)^2=(1+(-1)^m\sin(2x))/(\pi x)+O_m(x^{-3/2})$ for $x\ge1$.

Put $A=4S$ and $w_A(x)=(1-(x/A)^2)^{-1/2}$. Changing variables in the defining integral gives
\[
 d_m(s)=\frac2{\pi A}\int_0^A J_m(x)^2w_A(x)\,dx.
\]
For $A\ge2$, the portion below one is bounded. On $[1,A/2]$, $w_A(x)-1=O(x^2/A^2)$, and on $[A/2,A]$, $\int w_A(x)dx/x=O(1)$ by scaling. Hence $\int_1^A w_A(x)dx/x=\log A+O(1)$. The oscillatory term has bounded integral: on the first interval replace the weight by one at bounded cost and integrate $\sin(2x)/x$ by parts; on the second use the absolute bound just obtained. The integral of $x^{-3/2}w_A(x)$ is bounded by the same splitting. This proves the expansion. The convolution inequality $d_m\le d_0$ and the lower bound $d_1\le\|D_s\|$ give the norm expansion by squeezing. The overlap assertion follows from the trace-norm limit.
\end{proof}
The determinant correction can be separated from the norm estimate by using a second trace moment.
\begin{corollary}[Leading ordinary determinant correction]
Writing $\mathscr D_{1,\infty}(s)=\det(I-D_s)$ and $\mathscr D_{\infty}(s)=\det_2(I-D_s)$, one has
\begin{align}
 \mathscr D_{1,\infty}(s)&=e^{-1}\left(1+\frac{\log S}{2\pi^2 S}+O(S^{-1})\right),\\
 \mathscr D_{\infty}(s)&=1+O(S^{-1}).
\end{align}
\end{corollary}
\begin{proof}
Parseval applied to \eqref{eq:generating} gives $\sum_m d_m(s)^2=\int_0^1 J_0(4S\sin(\pi y))^4dy$. Using $|J_0(x)|\le\min(1,C|x|^{-1/2})$ and splitting at $y=1/S$ on the half interval gives $O(S^{-1})$, since the remaining integrand is bounded by $C^4/(64S^2y^2)$. Thus $\operatorname{Tr}D_s^2=O(S^{-1})$. The logarithmic series remainder after the linear term is at most $\operatorname{Tr}D_s^2/[2(1-\|D_s\|)]$. Since $\operatorname{Tr}D_s=1-d_0(s)$, the stated expansions follow by exponentiation. No joint large-parameter limit is used here.
\end{proof}

The second trace moment admits a sharper equivalent. This identifies the first nonzero correction to the regularized determinant, which cancels the linear trace term.
\begin{theorem}[Second Schatten moment and regularized determinant]\label{thm:second-moment}
Let $S=|s|$ and put $I_4=\int_0^\infty J_0(x)^4\,dx$. Then $0<I_4<\infty$ and, as $S\to\infty$,
\begin{align}
 \operatorname{Tr}D_s^2&=\frac{I_4}{2\pi S}+O(S^{-2}\log^2 S),\\
 \det_2(I-D_s)&=1-\frac{I_4}{4\pi S}+O(S^{-2}\log^2 S).
\end{align}
For every fixed real $p>2$,
\begin{equation}
 \operatorname{Tr}D_s^p=O_p\bigl(S^{1-p}(\log S)^{p-2}\bigr).
\end{equation}
\end{theorem}
\begin{proof}
Continuity at zero and the bound $|J_0(x)|\le Cx^{-1/2}$ show that $I_4$ is positive and finite. Set $A=4S$ and $w_A(x)=(1-(x/A)^2)^{-1/2}$. Parseval and the change of variable used above give
\[
 \sum_{m\in\mathbb Z}d_m(s)^2=\frac{2}{\pi A}\int_0^A J_0(x)^4w_A(x)\,dx.
\]
On $[0,A/2]$, $0\le w_A-1\le C_1 x^2/A^2$. Since $x^2J_0(x)^4$ is bounded, replacing the weight by one costs $O(A^{-1})$ in the integral. On $[A/2,A]$, the bound $J_0(x)^4=O(A^{-2})$ and $\int_0^A w_A(x)dx=\pi A/2$ give another $O(A^{-1})$ contribution. The omitted unweighted tail beyond $A/2$ is also $O(A^{-1})$. Hence the full sum equals $I_4/(2\pi S)+O(S^{-2})$. Subtracting $d_0(s)^2=O(S^{-2}\log^2 S)$ proves the first assertion.

For $p>2$, positivity and the diagonal spectral representation give
\[
 \operatorname{Tr}D_s^p\le \|D_s\|^{p-2}\operatorname{Tr}D_s^2.
\]
The sharp dispersion estimate proves the stated bound. In particular the logarithmic determinant series satisfies
\[
 0\le -\log\det_2(I-D_s)-\tfrac12\operatorname{Tr}D_s^2
 \le \frac{\|D_s\|\operatorname{Tr}D_s^2}{3(1-\|D_s\|)}.
\]
The right side is $O(S^{-2}\log S)$. Substitution and exponentiation give the second assertion.
\end{proof}
These asymptotics describe the second stage of the iterated irrational limit, not a joint limit.

\subsection{Strong spectral density limits and all Schatten moments}
Weak convergence of the rescaled spectral distributions does not by itself control their power sums. To obtain the integrability needed for the Schatten asymptotics, we replace each atom by a constant density on its natural lattice cell. This permits a direct Fourier proof that also handles the logarithmic singularity of the limiting density.
\begin{theorem}[Strong density convergence and Schatten equivalents]\label{thm:strong-density}
Put $A=4|s|>0$ and define $g_A(x)=A d_m(s)$ for $m/A\le x<(m+1)/A$, $m\in\mathbb Z$. Let $f$ be the probability density in \eqref{eq:elliptic-density}. Then, for every fixed $1\le p<\infty$,
\begin{equation}\label{eq:strong-density}
 \|g_A-f\|_{L^p(\mathbb R)}\longrightarrow0.
\end{equation}
In particular, for every real $p>1$,
\begin{equation}\label{eq:all-schatten}
 \operatorname{Tr}D_s^p\sim (4|s|)^{1-p}\int_{-1}^1 f(x)^p\,dx.
\end{equation}
\end{theorem}
\begin{proof}
Use the Fourier convention $\widehat f(u)=\int f(x)e^{iux}\,dx$. By \eqref{eq:generating}, the lattice inversion formula is
\[
 A d_m(s)=\frac1{2\pi}\int_{-\pi A}^{\pi A}F_A(u)e^{-imu/A}\,du,
\]
where $F_A(u)=J_0(A\sin(u/(2A)))^2$ on $[-\pi A,\pi A]$ and is zero elsewhere. The limiting transform is $F(u)=J_0(u/2)^2$. Pointwise $F_A\to F$, and the previously proved Bessel bound, together with $A|\sin(u/(2A))|\ge |u|/\pi$ on the inversion interval, gives $|F_A(u)|,|F(u)|\le C/(1+|u|)$ for an absolute constant $C$.

For an integrable frequency function $h$ supported in $[-\pi A,\pi A]$, denote by $E_A h$ the step function whose value on the $m$th cell is $(2\pi)^{-1}\int h(u)e^{-imu/A}\,du$. The triangle inequality and Fourier-series Parseval give
\[
 \|E_Ah\|_\infty\le (2\pi)^{-1}\|h\|_1,\qquad
 \|E_Ah\|_2^2=(2\pi)^{-1}\|h\|_2^2.
\]
The latter follows by rescaling $u=Av$ in the Fourier coefficients and multiplying the sum of squared cell values by the cell length $1/A$. The continuous inverse Fourier transform satisfies the same estimates by Plancherel.

On the dyadic bands $I_j=\{2^j\le |u|<2^{j+1}\}$, $j\ge0$, these estimates give an absolute bound in $L^\infty$ and an $O(2^{-j/2})$ bound in $L^2$ for the inverse transforms of $F_A\mathbf1_{I_j}$ and $F\mathbf1_{I_j}$. For $2\le p<\infty$, the elementary inequality $\|h\|_p^p\le\|h\|_\infty^{p-2}\|h\|_2^2$ therefore bounds each contribution in $L^p$ by $C_p2^{-j/p}$. Summing the geometric series gives tails $O_p(2^{-J/p})$, uniformly in $A$. The continuous sum represents $f$ by Plancherel and uniqueness of Fourier transforms; the discrete sum represents $g_A$ by lattice inversion.

For completeness, fix a frequency cutoff $B=2^J$. For $A>B/\pi$, dominated convergence gives $F_A\mathbf1_{[-B,B]}\to F\mathbf1_{[-B,B]}$ in both $L^1$ and $L^2$. The two estimates for $E_A$ imply convergence of their step inverses in $L^p$ for $p\ge2$. Let $h_B$ be the continuous inverse transform of $F\mathbf1_{[-B,B]}$. Its derivative belongs to $L^2$ by Plancherel and is bounded by the integral of $|uF(u)|$ on this interval. The step sampling of $h_B$ at $m/A$ differs from $h_B$ in $L^2$ by at most $A^{-1}\|h_B'\|_2$: on each cell apply Cauchy--Schwarz to the integral of the derivative, then integrate and sum. Its uniform error is at most $A^{-1}\|h_B'\|_\infty$. Interpolation by the same elementary inequality gives convergence in every finite $L^p$, $p\ge2$. Combining the fixed-cutoff convergence with the uniform dyadic tails proves \eqref{eq:strong-density} for these exponents.

For $p=1$, both densities are nonnegative with integral one. On any bounded interval, $L^2$ convergence implies $L^1$ convergence. Taking an interval containing $[-1,1]$, the integral of $g_A$ outside it tends to zero because the integral inside tends to one. Hence global $L^1$ convergence holds. H\"older interpolation between $L^1$ and $L^2$ gives the remaining exponents $1<p<2$.

Finally, $\int g_A^p=A^{p-1}\sum_m d_m(s)^p$. The excluded constant mode contributes $A^{p-1}d_0(s)^p=O_p(A^{-1}(\log A)^p)$, which tends to zero by the sharp dispersion estimate. Strong convergence proves \eqref{eq:all-schatten}; its constant is finite and positive since $f$ is a probability density and the proof gives $f\in L^p$ for every finite $p$.
\end{proof}
For $p=2$, the constant in \eqref{eq:all-schatten} agrees exactly with Theorem~\ref{thm:second-moment}. Indeed, Plancherel with the Fourier convention above gives
\begin{equation}\label{eq:elliptic-second-moment}
 \int_{-1}^1 f(x)^2\,dx
 =\frac1{2\pi}\int_{\mathbb R}J_0(u/2)^4\,du
 =\frac{2I_4}{\pi}.
\end{equation}
Multiplication by $A^{-1}=(4|s|)^{-1}$ recovers the coefficient $I_4/(2\pi|s|)$. This also checks the normalization of the spectral scale independently of the weighted Bessel integral.

This theorem determines every fixed finite Schatten exponent without requiring pointwise convergence of the rescaled densities. In particular, the asymptotic formula has no logarithmic factor for finite $p>2$. The operator norm still has the distinct logarithmic asymptotic proved above. The result concerns the diagonal operator after the first anisotropic limit; it does not assert a joint large-parameter limit.

\subsection{Spectral counting and ordered eigenvalue profiles}
The strong density limit also determines the distribution of eigenvalues above a fixed rescaled threshold. This yields an ordered spectral profile without requiring monotonicity of the individual diagonal coefficients.
Put $A=4|s|$ and let $N_s(a)=\#\{m\ne0:A d_m(s)>a\}$ for $a>0$.
\begin{theorem}[Spectral counting and ordered profiles]\label{thm:counting}
For every $a>0$,
\begin{equation}\label{eq:counting}
 A^{-1}N_s(a)\longrightarrow \mathcal N(a):=\operatorname{Leb}\{x:f(x)>a\}.
\end{equation}
Here $\mathcal N(a)=2$ for $0<a\le1/\pi$, and $\mathcal N(a)=2x_a$ otherwise, where $x_a\in(0,1)$ uniquely satisfies $K(\sqrt{1-x_a^2})=\pi^2a/2$. If $\lambda_k(s)$ are the decreasing eigenvalues of $D_s$, counted with multiplicity, and $k_s/A\to r\in(0,2)$, then
\begin{equation}\label{eq:ordered-profile}
 A\lambda_{k_s}(s)\longrightarrow f(r/2)=\frac{2}{\pi^2}K(\sqrt{1-r^2/4}).
\end{equation}
For $r>2$ the limit is zero.
\end{theorem}
\begin{proof}
For $0<\varepsilon<a$, the measure of $\{g_A>a\}$ is bounded below by $\operatorname{Leb}\{f>a+\varepsilon\}-e_A$ and above by $\operatorname{Leb}\{f>a-\varepsilon\}+e_A$, where $e_A=\operatorname{Leb}\{|g_A-f|>\varepsilon\}\le\|g_A-f\|_1/\varepsilon\to0$ by Theorem~\ref{thm:strong-density}. The integral defining $K$ is strictly increasing in its modulus on $(0,1)$; thus $f$ is strictly decreasing on $(0,1)$, with endpoint limits $+\infty$ and $1/\pi$. The divergence at zero follows by monotone convergence in the integral defining $K$. Every positive level set has measure zero. Letting $\varepsilon\downarrow0$ proves convergence of the superlevel measures. Each cell has length $1/A$, so $|A^{-1}N_s(a)-\operatorname{Leb}\{g_A>a\}|\le1/A$ due to the excluded zero mode. This proves \eqref{eq:counting} and the explicit description of $\mathcal N$.

For $0<r<2$, put $b=f(r/2)$. For $0<\varepsilon<b$, one has $\mathcal N(b+\varepsilon)<r<\mathcal N(b-\varepsilon)$. Equation~\eqref{eq:counting} and $k_s/A\to r$ give $N_s(b+\varepsilon)<k_s<N_s(b-\varepsilon)$ eventually. Hence $b-\varepsilon<A\lambda_{k_s}(s)\le b+\varepsilon$. For $r>2$, $\mathcal N(a)\le2<r$ for every $a>0$, so eventually $A\lambda_{k_s}(s)\le a$. This proves both assertions.
\end{proof}
The rank boundary $r=2$ is not covered by the theorem: the limiting counting function is constant below $1/\pi$. At that boundary the argument only yields $0\le\liminf A\lambda_{k_s}(s)\le\limsup A\lambda_{k_s}(s)\le1/\pi$. These statements concern the anisotropic diagonal limit, not a simultaneous limit of both covariant parameters.

\subsection{Quantitative anisotropic limits at Diophantine deformation}
The diagonal limit can describe simultaneous growth of the two covariant parameters if near resonances are controlled. Write $R=1+|s|$ and assume that $\|k\theta\|_{\mathbb R/\mathbb Z}\ge\gamma |k|^{-\tau}$ for every nonzero integer $k$, with $\gamma>0$ and $\tau\ge1$.
\begin{theorem}[Quantitative anisotropic convergence]\label{thm:diophantine-anisotropic}
Assume $\|k\theta\|_{\mathbb R/\mathbb Z}\ge\gamma |k|^{-\tau}$ for every nonzero integer $k$, with $\gamma>0$ and $\tau\ge1$. Put $R=1+|s|$. There are constants $C,c>0$, depending at most on $\gamma,\tau$, such that for all real $s,T$ with $|T|\ge1$,
\begin{equation}\label{eq:diophantine-anisotropic}
 \|M_{\theta,(s,T)}^*M_{\theta,(s,T)}-D_s\|_1
 \le C\left(\frac{R^{\tau+2}}{\sqrt{|T|}}+e^{-cR}\right).
\end{equation}
In particular, if $|s|\to\infty$ and $|T|/R^{2\tau+4}\to\infty$, the overlap norm tends to zero, its squared Hilbert--Schmidt norm tends to one, the ordinary and regularized determinants tend to $e^{-1}$ and one, respectively, and the lower limit of the spectral gap is at least one.
\end{theorem}
\begin{proof}
Use the notation of Theorem~\ref{thm:anisotropic-operator}. For $0<|m|,|m'|\le N$ and $|k|\le K$, outside the exact resonance $m=m',k=0$, we claim that
\[
 |b_{m'}\omega^k-b_m|\ge c_{\gamma,\tau}(N+K)^{-2\tau}.
\]
If $m'\ne\pm m$, the difference of squared moduli is $4\sin(\pi(m+m')\theta)\sin(\pi(m-m')\theta)$. Divide its absolute value by $|b_m|+|b_{m'}|\le4$ and use $|\sin(\pi x)|\ge2\|x\|_{\mathbb R/\mathbb Z}$. If $m'=m$ and $k\ne0$, the distance is $|b_m||\omega^k-1|$. If $m'=-m$, it is $|b_m||1+\omega^{m+k}|$. For $m+k\ne0$, the inequality $|1+\omega^{m+k}|\ge |1-\omega^{2(m+k)}|/2$ gives the required estimate; for $m+k=0$ the factor is two.

For the periodic function $f=f_{m,m'}$ in the proof of Theorem~\ref{thm:anisotropic-operator}, write its Fourier coefficients as $\widehat f(k)$. The integral defining $B_{-m}(s(1-e^{-2\pi iy}))$ has integrand
\[
 \exp\{s[(1-e^{-2\pi iy})e^{iu}-(1-e^{2\pi iy})e^{-iu}]\}e^{imu}.
\]
On the real axis its modulus is one, and the derivative of the exponential has modulus at most $4\pi |s|$. Hence $\|f\|_2\le1$ and $\|f'\|_2\le8\pi |s|$. Weighted Cauchy--Schwarz and Parseval give
\[
 \sum_k|\widehat f(k)|\le C\sqrt R,
\]
since $\sum_k(1+k^2/R^2)^{-1}\le C R$ and the weighted squared Fourier norm is bounded. The same integral extends holomorphically to $|\operatorname{Im}y|\le1$ with modulus at most $\exp(C_0R)$, uniformly in $m$. The conjugated factor extends by conjugation at $\bar y$, so the product has the same type of bound with a larger absolute $C_0$. Shifting the periodic Fourier integral to either edge of the strip yields $|\widehat f(k)|\le\exp(C_0R-2\pi|k|)$. Choose $K=\lceil C_3 R\rceil$ with a sufficiently large absolute $C_3$; the Fourier tail beyond $K$ is then $O(e^{-R})$.

Choose $N=\lceil16eR\rceil$. The correlation formula and the separation estimate bound each nonresonant term with $|k|\le K$ by $C R^\tau/\sqrt{|T|}$ times $|\widehat f(k)|$. The resonant term is exactly the corresponding entry of $D_s$. The remaining Fourier tail is bounded using $|J_0|\le1$. Thus each entry of the compressed difference is bounded by $C R^{\tau+1/2}/\sqrt{|T|}+Ce^{-R}$. In dimension $2N$, the trace norm is at most $(2N)^{3/2}$ times the largest entry modulus, by the Hilbert--Schmidt bound and Cauchy--Schwarz on singular values.

For $|m|>N$, the directional factorial bound $e^{4|s|}(4|s|)^{|m|}/|m|!\le2^{-|m|}$ from the preceding stability argument applies independently of $T$. Column normalization gives $\|M(I-P_N)\|_2\le C2^{-N}$ and $\|M\|_2\le C\sqrt R$ (each retained column has norm at most one). The diagonal tail of $D_s$ is at most $C4^{-N}$. The trace-ideal compression estimate in Theorem~\ref{thm:anisotropic-operator} now proves \eqref{eq:diophantine-anisotropic}, absorbing polynomial factors into the exponential. The stated limits follow from $\|D_s\|\to0$, $\operatorname{Tr}D_s\to1$, the logarithmic determinant estimate and the gap comparison.
\end{proof}
For example, bounded partial quotients give $\tau=1$, so growth $|T|/R^6\to\infty$ suffices. This is a sufficient anisotropic regime, not a claim about comparable covariant parameters. The same estimate transfers the macroscopic counting law: for positive compact operators the sum of absolute differences of ordered eigenvalues is bounded by the trace norm of their difference. Consequently, for any fixed $\epsilon>0$, the number of paired eigenvalues whose difference exceeds $\epsilon/(4|s|)$ is at most $4|s|\|M^*M-D_s\|_1/\epsilon$. Dividing by $4|s|$ and using the continuity of the limiting counting function gives the same counting limit for $M^*M$ in the stated joint regime.

\subsection{Relative Schatten stability in simultaneous growth}
The preceding quantitative estimate also controls the relative error of the vanishing Schatten moments, provided that the operator norm and trace norm are used together.
\begin{theorem}[Transfer of Schatten equivalents]\label{thm:relative-schatten}
Under the Diophantine hypothesis of Theorem~\ref{thm:diophantine-anisotropic}, put $R=1+|s|$, $A=4|s|$ and $C=M_{\theta,(s,T)}^*M_{\theta,(s,T)}$. For every fixed $1<p<\infty$, if $|s|\to\infty$ and
\begin{equation}\label{eq:relative-schatten}
 |T|/R^{2\tau+5-1/p}\longrightarrow\infty,
\end{equation}
then
\begin{equation}
 \operatorname{Tr}(C^p)\sim A^{1-p}\int_{-1}^1 f(x)^p\,dx.
\end{equation}
In particular, $|T|/R^{2\tau+5}\to\infty$ suffices for every fixed finite $p>1$. Under this common condition the overlap norm is asymptotic to $\pi^{-1}2^{-1/2}\sqrt{\log|s|/|s|}$, and the regularized determinant satisfies
\begin{equation}
 \mathscr D(\theta,s,T)=1-\frac{1}{4\pi|s|}\int_0^\infty J_0(x)^4\,dx+o(|s|^{-1}).
\end{equation}
\end{theorem}
\begin{proof}
Write $E=C-D_s$. In the proof of Theorem~\ref{thm:diophantine-anisotropic}, the compressed matrix has dimension $O(R)$ and entries bounded by $O(R^{\tau+1/2}|T|^{-1/2}+e^{-R})$. Its operator norm is bounded by its dimension times the largest entry modulus. The discarded tails are exponentially small in trace norm and hence in operator norm. Absorbing polynomial factors in the exponential gives
\begin{align*}
 \|E\|&\leq C_0(R^{\tau+3/2}|T|^{-1/2}+e^{-cR}),\\
 \|E\|_1&\leq C_0(R^{\tau+2}|T|^{-1/2}+e^{-cR}).
\end{align*}
For the singular values of $E$, summation of $\sigma_j(E)^p\leq\|E\|^{p-1}\sigma_j(E)$ gives $\|E\|_p\leq\|E\|^{1-1/p}\|E\|_1^{1/p}$. Equivalently, applying the same interpolation separately to the finite compression and its exponentially small remainder yields
\[
 \|E\|_p\leq C_p(R^{\tau+3/2+1/(2p)}|T|^{-1/2}+e^{-cR}).
\]
The reverse triangle inequality and Theorem~\ref{thm:strong-density} now imply $\|C\|_p/\|D_s\|_p\to1$ under \eqref{eq:relative-schatten}, since $\|D_s\|_p\sim A^{1/p-1}\|f\|_p$. Positivity identifies the $p$th powers of these norms with the moments. Under the common condition the operator norm error is $o(R^{-1})$, so the sharp logarithmic norm equivalent for $D_s$ transfers to $C$ and hence to $M$. The case $p=2$ transfers the second moment equivalent. Finally, the logarithmic series for the regularized determinant has quadratic term $-\operatorname{Tr}(C^2)/2$ and remainder bounded in modulus by $\|C\|\operatorname{Tr}(C^2)/(3(1-\|C\|))=o(R^{-1})$. Exponentiation proves the assertion.
\end{proof}
The growth condition is sufficient, not claimed optimal; the statement is for each fixed exponent, not uniform in $p$.

\section{Balanced commutative scaling and Schatten convergence}
The preceding limits concern fixed deformation or rational approximation under explicit growth conditions. We now investigate a different scaling in which the deformation tends to zero while both covariant parameters grow. The limiting overlap, its Schatten threshold and the convergence of the original overlaps are the central objects of this section.
\subsection{Balanced scaling near the commutative deformation}
In this section, $M_S$ abbreviates $M_{\theta_S,(S,S)}$ whenever a coupled sequence is fixed. For $S>0$ define the stochastic kernel on $\mathbb Z$ by
\[
 P_{\theta,S}(n,m)=J_m(4S\sin(\pi n\theta))^2.
\]
Parseval gives row sums one, and zero is absorbing. The exact overlap formula therefore yields
\begin{equation}
 \|M_{\theta,(S,S)}\|_{\mathcal S_2}^2
 =\sum_{n\ne0}P_{\theta,S}^2(n,n),
\end{equation}
where the square denotes composition of transition kernels, not entrywise squaring. No reversibility is assumed. To distinguish fixed-deformation asymptotics from uniform ones, we now let the deformation approach zero simultaneously with the growth of the covariant parameters.

\begin{theorem}[Subcritical commutative scaling]
Suppose $S\to\infty$ and $S\theta_S\to c\in\mathbb R$, with $4\pi|c|<1$. On the common Fourier-coordinate copies of $\ell^2(\mathbb Z\setminus\{0\})$, define
\begin{equation}
 L_c(n,m)=B_{-m}(2\pi i cn)B_n(2\pi i cm).
\end{equation}
Then $M_{\theta_S,(S,S)}\to L_c$ in Hilbert--Schmidt norm. Consequently the positive Gram operators converge in trace norm and both Fredholm determinants converge to those of $I-L_c^*L_c$ (ordinary and regularized, respectively). Moreover,
\begin{equation}
 \|L_c\|_{\mathcal S_2}^2=64\pi^4c^4+O(c^6)
 \qquad(c\to0).
\end{equation}
In particular the balanced trace limit cannot be uniformly one over irrational deformations, nor can the balanced overlap norm converge uniformly to zero over those deformations.
\end{theorem}
\begin{proof}
For real $x$, integer $k$ and $u>0$, shifting the contour in the Fourier integral of $\exp(ix\sin v)$ by $-i u$ for $k\ge0$ gives
\[
 |J_k(x)|\le \exp(-|k|u+|x|\sinh u).
\]
Periodicity cancels the vertical sides, and negative orders follow by symmetry. Choose $4\pi|c|<b<1$ and then $u>0$ sufficiently small that $\delta=u-b\sinh u>0$. Eventually $4\pi S|\theta_S|\le b$. The inequality $|\sin v|\le |v|$ and the two Bessel factors in the overlap give
\[
 |M_{\theta_S,(S,S)}(n,m)|
 \le e^{-\delta(|n|+|m|)}.
\]
The same bound holds for $L_c$. The exact complex Bessel formula gives entrywise convergence because $S(1-e^{-2\pi i n\theta_S})\to 2\pi i cn$. Summable domination proves Hilbert--Schmidt convergence. The trace-norm conclusion follows from
\[
 \|M^*M-L_c^*L_c\|_{\mathcal S_1}
 \le(\|M\|_{\mathcal S_2}+\|L_c\|_{\mathcal S_2})
 \|M-L_c\|_{\mathcal S_2}.
\]
Continuity of the Fredholm determinants then gives the asserted limits.

For the small-$c$ expansion take $u=\log(1/|c|)$ for $0<|c|<1$. Since $4\pi|c|\sinh u\le2\pi$, the same contour estimate gives $|L_c(n,m)|\le(e^{2\pi}|c|)^{|n|+|m|}$. The squared sum over $|n|+|m|\ge3$ is $O(c^6)$ by geometric summation for sufficiently small $|c|$. The four remaining entries have squared modulus $J_1(4\pi c)^4$, whose leading term is $(2\pi c)^4$. This proves the expansion. For any sufficiently small fixed nonzero $c$, the limiting trace is positive and less than one, and $L_c\ne0$. One may choose irrational $\theta_S$ with $|\theta_S-c/S|<S^{-2}$, by density, so both failures of uniformity hold even on the irrational set.
\end{proof}
The result concerns varying deformations, not a fixed irrational parameter. It identifies a distinct balanced scaling limit and shows why a fixed-deformation limit, if established, cannot be promoted to uniformity over all irrational deformations.

\subsection{Sharp Hilbert--Schmidt threshold in commutative scaling}
The exponential domination in the preceding theorem has a sharp threshold. The limiting matrix defines a contraction for every real $c$: entrywise convergence of the original contractions implies the contraction inequality on finitely supported vectors, by testing against finitely supported vectors, and hence gives a bounded extension. Put $a=4\pi|c|$ and
\[
 H_N(a)=\sum_{0<|m|,|n|\le N}J_m(an)^2J_n(am)^2.
\]
\begin{theorem}[Sharp threshold]
The operator $L_c$ is Hilbert--Schmidt if and only if $a<1$. For each $a\ge1$ there is $C_a>0$ such that $H_N(a)\ge C_a\log N$ for sufficiently large $N$. If $S\theta_S\to c$ with $a\ge1$, then
\begin{equation}
 \|M_{\theta_S,(S,S)}\|_{\mathcal S_2}^2\longrightarrow+\infty,
 \qquad \mathscr D_1(\theta_S,S,S)\longrightarrow0.
\end{equation}
\end{theorem}
\begin{proof}
The subcritical assertion was proved above. At $a=1$ use the classical uniform turning-point formula (NIST Digital Library of Mathematical Functions, \S10.19(iii))
\[
 J_n(n+u n^{1/3})=2^{1/3}n^{-1/3}\operatorname{Ai}(-2^{1/3}u)+o(n^{-1/3}),
\]
uniformly for bounded real $u$. Positivity of $\operatorname{Ai}(0)$ and continuity give a lower bound $C n^{-1/3}$ for both $J_n(m)$ and $J_m(n)$ when $n\le m\le n+\varepsilon n^{1/3}$, with sufficiently small fixed $\varepsilon>0$. Summing the product of their squares over this band gives at least $C'/n$. Restricting to $n\le N/2$ proves the logarithmic lower bound.

For $a>1$, choose a closed interval $I$ of positive length inside $(1/a,a)$, to be refined below, and write $r=m/n$. The classical oscillatory large-order Bessel expansion (NIST DLMF, \S10.19(ii)), uniformly on such compact intervals, gives
\begin{align*}
 J_m(an)&=n^{-1/2}A_1(r)\cos(n\phi(r)-\pi/4)+O(n^{-3/2}),\\
 J_n(am)&=n^{-1/2}A_2(r)\cos(n\psi(r)-\pi/4)+O(n^{-3/2}),
\end{align*}
where the positive continuous amplitudes are $A_1(r)=\sqrt{2/\pi}(a^2-r^2)^{-1/4}$ and $A_2(r)=\sqrt{2/\pi}(a^2r^2-1)^{-1/4}$, and
\begin{align*}
 \phi(r)&=\sqrt{a^2-r^2}-r\arccos(r/a),\\
 \psi(r)&=\sqrt{a^2r^2-1}-\arccos(1/(ar)).
\end{align*}
We show that the product of the two squared cosines has mean $1/4$ on a suitable interval $I$. The derivatives are
\[
 \phi'=-\arccos(r/a),\qquad \psi'=\sqrt{a^2r^2-1}/r.
\]
Each of $\phi',\psi',\phi'+\psi',\phi'-\psi'$ is analytic and nonconstant on $(1/a,a)$. Indeed the first two are strictly increasing, as is their sum; their difference cannot be constant because $\psi''$ diverges at $1/a$ whereas $\phi''$ stays finite there. Thus one can choose $I$ avoiding all points where any of these four derivatives belongs to $\pi\mathbb Z$: on any interior compact interval the excluded sets are finite. On $I$ the derivatives stay a positive distance from $\pi\mathbb Z$.

For any of the four phases $h$, the sum of $e^{2in h(m/n)}$ over $m/n\in I$ is $O(1)$. To see this, set $z_m=e^{2in h(m/n)}$ and $q_m=z_{m+1}/z_m$. The mean value theorem bounds $|1-q_m|$ below uniformly, and boundedness of $h''$ gives $|q_{m+1}-q_m|=O(n^{-1})$. Summation by parts using $z_m=(z_m-z_{m+1})/(1-q_m)$ proves the assertion (the last endpoint may be omitted at cost one). Expanding the product of squared cosines now gives
\[
 \sum_{m/n\in I}\cos^2(n\phi(m/n)-\pi/4)
 \cos^2(n\psi(m/n)-\pi/4)=\tfrac14 n|I|+O(1).
\]
The amplitudes are bounded below on $I$; squaring the two uniform expansions and multiplying gives an error $O(n^{-3})$ per term. Consequently the sum of the Bessel products over this interval is bounded below by $C_a/n$ for large $n$. Restricting to $n\le N/(1+\sup I)$ proves the desired logarithmic lower bound.

Finally, entrywise convergence to $L_c$ holds without a restriction on $a$. Each finite squared sum therefore converges to $H_N(a)$. Since these sums are bounded above by the full squared Hilbert--Schmidt norm, their unboundedness implies divergence of that norm. For the positive Gram contraction $C=M^*M$, the ordinary determinant satisfies $0\le\det(I-C)\le\exp(-\operatorname{Tr}C)$ by the scalar inequality $1-x\le e^{-x}$ on $[0,1]$. This proves the determinant limit.
\end{proof}
The threshold concerns Hilbert--Schmidt membership, not boundedness or compactness. The logarithmic lower bound does not identify a sharp divergence rate for the finite-parameter overlap. The regularized determinant in the critical and supercritical regimes is treated in Theorem~\ref{thm:global-coupled-four}; balanced growth at fixed irrational deformation remains open. The two classical Bessel asymptotic formulas used above are stated explicitly with their uniformity ranges; their proofs are not reproduced here.

\subsection{Critical Schatten classification}
At the critical value the divergence of the second moment does not preclude compactness. A contour estimate retaining its Gaussian prefactor gives the following sharper conclusion.
\begin{theorem}[Critical Schatten membership]
If $4\pi|c|=1$, then $L_c\in\mathcal S_p$ for every finite $p>2$, but $L_c\notin\mathcal S_2$. In particular $L_c$ is compact and $\det_2(I-L_c^*L_c)$ is defined.
\end{theorem}
\begin{proof}
For $k\ge0$, $x\ge0$ and $u>0$, shift the contour in the Fourier integral for $J_k(x)$. Taking absolute values and using $1-\cos v\ge2v^2/\pi^2$ for $|v|\le\pi$ gives
\begin{equation}\label{eq:critical-gauss}
 |J_k(x)|\le C(1+x\sinh u)^{-1/2}e^{-ku+x\sinh u}.
\end{equation}
Indeed the remaining normalized integral of $\exp[-x\sinh u(1-\cos v)]$ is bounded by both one and a constant times $(x\sinh u)^{-1/2}$.
By the parity identities it suffices to estimate positive indices. For $m\ge n\ge1$ put $h=m^{-1/3}$ and apply \eqref{eq:critical-gauss} to $J_m(n)$ with $u=2h$ and to $J_n(m)$ with $u=h$. The sum of the exponents is at most $-(m-n)h+C$, by $\sinh v=v+O(v^3)$ on $[0,2]$. If $n\ge m/2$, the product of the prefactors is at most $Cm^{-2/3}$. If $n<m/2$, dropping the prefactors gives $Ce^{-m^{2/3}/2}$. Thus, with $r=\max(|m|,|n|)$, the absolute matrix entries are bounded by
\[
 \begin{cases}
 Cr^{-2/3}e^{-||m|-|n||/r^{1/3}},&\min(|m|,|n|)\ge r/2,\\
 Ce^{-r^{2/3}/2},&\min(|m|,|n|)<r/2.
 \end{cases}
\]
The matrix of the second region is trace class, since the sum of its absolute entries is finite (each matrix unit has trace norm one). For the first region let $Q_j$ project onto rows $2^j\le |n|<2^{j+1}$, $j\ge0$, and write $A_j$ for the corresponding row block of that matrix. Its columns satisfy $2^{j-1}\le |m|<2^{j+2}$. Summing the geometric exponential bound over either index gives row and column absolute sums bounded by $C2^{-j/3}$. The Schur test gives $\|A_j\|\le C2^{-j/3}$. Summing squared entries first over columns gives a bound $C2^{-j}$ per row, hence $\|A_j\|_{\mathcal S_2}^2\le C$. For $p>2$,
\[
 \|A_j\|_{\mathcal S_p}^p\le \|A_j\|^{p-2}\|A_j\|_{\mathcal S_2}^2
 \le C_p2^{-j(p-2)/3}.
\]
The sum of the $\mathcal S_p$ norms converges. Completeness and entrywise identification therefore give the asserted membership. Nonmembership in $\mathcal S_2$ follows from the preceding theorem.
\end{proof}
The same contour estimate gives a direct proof of convergence when the critical coupling is approached from below, including exact critical scaling. Although Corollary~\ref{cor:global-coupled-p} removes this restriction, the following proof provides explicit uniform bounds for the dyadic row blocks without oscillatory cancellation.
\begin{proposition}[Uniform estimates for one-sided critical convergence]
Suppose $S\to\infty$, $S\theta_S\to c$, $4\pi|c|=1$, and $4\pi S|\theta_S|\le1$ eventually. Then for every finite $p>2$,
\begin{equation}\label{eq:critical-stability}
 \|M_{\theta_S,(S,S)}-L_c\|_{\mathcal S_p}\longrightarrow0.
\end{equation}
Consequently the regularized determinant converges to $\det_2(I-L_c^*L_c)$, whereas the ordinary determinant converges to zero.
\end{proposition}
\begin{proof}
The absolute Bessel arguments are bounded by $|n|$ and $|m|$, respectively, since $4S|\sin(\pi n\theta_S)|\le4\pi S|\theta_S||n|$. For fixed $u>0$ the function $e^{x\sinh u}(1+x\sinh u)^{-1/2}$ is increasing for $x\ge0$, as follows by logarithmic differentiation. Thus the bounds in the proof of critical Schatten membership apply uniformly to the finite-parameter matrices. The noncomparable region converges in trace norm by dominated summation of absolute entries. In the comparable region each row block has finitely many columns and rows and converges entrywise, hence in every Schatten norm. The uniform summable bound $C_p2^{-j(p-2)/(3p)}$ for its Schatten norm permits passage to the infinite sum, proving \eqref{eq:critical-stability}. Taking $p=4$ and writing $M=M_{\theta_S,(S,S)}$, Schatten H\"older gives
\[
 \|M^*M-L_c^*L_c\|_{\mathcal S_2}
 \le (\|M\|_{\mathcal S_4}+\|L_c\|_{\mathcal S_4})
 \|M-L_c\|_{\mathcal S_4}.
\]
The right side tends to zero. Continuity of the regularized determinant in the Hilbert--Schmidt norm gives the first determinant conclusion; the preceding sharp threshold theorem gives the ordinary determinant conclusion.
\end{proof}
The critical compactness result also permits a geometric proof of strict contraction. The proof uses only local changes of variables and does not require pointwise regularity of singular vectors.
\begin{proposition}[Intersection of the shear ranges and critical contraction]
For $4\pi|c|\le1$, one has $\|L_c\|<1$ and $\det_2(I-L_c^*L_c)>0$. Under the hypotheses of critical Schatten convergence,
\begin{equation}\label{eq:critical-positive-gap}
 \liminf_{S\to\infty}\lambda_0(\theta_S,(S,S))\ge1-\|L_c\|>0.
\end{equation}
\end{proposition}
\begin{proof}
Write $\alpha=4\pi c$ and use normalized Haar measure on the classical circle of period $2\pi$. Define isometries from the circle into the two-torus by
\[
 (\mathcal U f)(x,y)=f(x+\alpha\cos y),\qquad
 (\mathcal V g)(x,y)=g(y-\alpha\cos x).
\]
Translation invariance proves the isometry and mean preservation assertions. With the inner product conjugate linear in its first argument, the Fourier matrix of $\mathcal V^*\mathcal U$ has entries
\[
 \int_{\mathbb T^2} e^{i(mx-ny)}e^{i\alpha(n\cos x+m\cos y)}\,d\mu
 =B_{-m}(i\alpha n/2)B_n(i\alpha m/2).
\]
Thus its restriction to the mean-zero circle is precisely $L_c$.
Suppose $\mathcal U f=\mathcal V g$. The map
\[
 \Phi(x,y)=(x+\alpha\cos y,y-\alpha\cos x)
\]
has Jacobian determinant $1+\alpha^2\sin x\sin y$. For any circle point $u_0$, take $(x_0,y_0)=(u_0-\alpha,0)$, where the determinant equals one. The inverse function theorem gives a local diffeomorphism whose image contains an open rectangle $I\times J$ with $u_0\in I$. Local change of variables preserves null sets, so $f(u)=g(v)$ almost everywhere on this rectangle. Fubini's theorem implies that $f$ is almost everywhere constant on $I$. Such intervals cover the circle; constants agree on nonempty overlaps, and a finite subcover and connectedness show that $f$ is constant almost everywhere globally. Isometry then implies the same constant for $g$. This intersection argument works for every real $\alpha$.

For $|\alpha|\le1$, the preceding results give compactness of $L_c$. If its norm were one, compactness would give a unit mean-zero vector $f$ with $\|\mathcal V^*\mathcal U f\|=1$. Equality for the orthogonal projection $\mathcal V\mathcal V^*$ implies $\mathcal U f\in\operatorname{Ran}\mathcal V$, contradicting the intersection result. Hence $\|L_c\|<1$. Put $C=L_c^*L_c$. Since $C\in\mathcal S_2$, the series $\sum_{k\ge2}\operatorname{Tr}(C^k)/k$ converges, bounded above by $\operatorname{Tr}(C^2)/(2(1-\|C\|))$. Its negative exponential equals the regularized determinant and is strictly positive. Finally critical Schatten convergence implies operator norm convergence, and the overlap gap comparison gives \eqref{eq:critical-positive-gap}.
\end{proof}
The intersection argument above identifies the common range of the two shear isometries. The following theorem strengthens the contraction estimate and extends compactness to arbitrary coupling.

\subsection{Universal shear contraction and supercritical compactness}
The shear representation gives a quantitative contraction even without compactness. It also provides a direct compactness argument at arbitrary coupling.
\begin{theorem}[Universal shear contraction and compactness]\label{thm:shear-universal}
For every real $c$, writing $\alpha=4\pi c$, the limiting overlap $L_c$ is compact and
\begin{equation}\label{eq:shear-doeblin}
 \|L_c\|\le \frac{\alpha^2}{1+\alpha^2}<1.
\end{equation}
In particular, under the hypotheses of critical Schatten convergence, the lower limit of the covariant gap is at least $1/2$.
\end{theorem}
\begin{proof}
Use the shear representation above on the full circle, including constants, and write $P=\mathcal V^*\mathcal U$. The adjoint $P^*$ acts by averaging $g(h_u(y))$ in $y$, where
\[
 h_u(y)=y-\alpha\cos(u-\alpha\cos y).
\]
Indeed, the substitution $x=u-\alpha\cos y$ preserves Haar measure. The circle map $h_u$ has degree one and is onto, and its Lipschitz constant is at most $1+\alpha^2$. A Lipschitz circle map with constant $B$ maps a measurable set to a set of outer measure at most $B$ times its measure, by covering with intervals. Applying this to $h_u^{-1}(E)$ for Borel $E$ shows that $(h_u)_*\mu\ge\varepsilon\mu$, where $\varepsilon=(1+\alpha^2)^{-1}$ and $\mu$ is normalized Haar measure. Thus $P^*=\varepsilon\Pi+(1-\varepsilon)Q$ for $\alpha\ne0$, with $\Pi$ the constant projection and $Q$ a positive unital Haar-preserving operator. Jensen's inequality gives $\|Q\|\le1$. Restricting to mean-zero functions and taking adjoints proves \eqref{eq:shear-doeblin}; $\alpha=0$ is immediate. Critical norm convergence and the gap comparison give the asserted lower limit.

For compactness let $J=1+\alpha^2\sin x\sin y$ and define $P_\delta=\mathcal V^*\mathbf1_{\{|J|\ge\delta\}}\mathcal U$ for $\delta>0$. On the compact set $|J|\ge\delta$, the map $\Phi$ of the preceding proof has a finite cover by open sets on each of which it is injective and a local diffeomorphism. Partition the compact set measurably into pieces subordinate to this cover. Change of variables on each piece shows that $P_\delta$ has a bounded measurable integral kernel: each piece contributes a density bounded by $1/\delta$ relative to product normalized Haar measure. Hence $P_\delta$ is Hilbert--Schmidt.

In the coordinates $(u,y)$ the omitted set has fibre measure
\[
 a_\delta(u)=\mu\{y:|1+\alpha^2\sin(u-\alpha\cos y)\sin y|<\delta\}.
\]
For every $u$ the analytic function inside the absolute value is not identically zero, since its value at $y=0$ is one. Its zero set has measure zero. Moreover $\sup_u a_\delta(u)\to0$: otherwise choose $\delta_j\to0$ and $u_j\to u_*$ along a subsequence with fibre measures bounded below. Uniform convergence of the corresponding analytic functions implies that the indicators tend to zero outside the zero set at $u_*$, contradicting dominated convergence. In the coordinates $(x,v)$ with $y=v+\alpha\cos x$, the same reasoning gives $\sup_v b_\delta(v)\to0$ for the omitted fibre measures, since the analytic function in $x$ equals one at $x=0$.

For $f,g$ on the circle, Cauchy--Schwarz on the omitted set yields
\[
 |\langle g,(P-P_\delta)f\rangle|
 \le (\sup_u a_\delta(u)\sup_v b_\delta(v))^{1/2}\|f\|_2\|g\|_2.
\]
Thus $P$ is an operator-norm limit of Hilbert--Schmidt operators and is compact. Its mean-zero restriction is compact as well.
\end{proof}
This proves supercritical compactness despite the failure of Hilbert--Schmidt membership. The next refinement determines the supercritical Schatten classes.

\subsection{Supercritical Schatten classification}
The regularity of the zero level of the Jacobian improves the preceding compactness argument to a quantitative singular-value estimate.
\begin{theorem}\label{thm:super-schatten}
If $|\alpha|=4\pi|c|>1$, then
\begin{equation}\label{eq:super-sv}
 \sigma_j(L_c)\le C_\alpha\sqrt{\frac{\log(2+j)}{j}},\qquad j\ge1.
\end{equation}
Consequently $L_c\in\mathcal S_p$ exactly for $p>2$ among finite $p\ge1$. In particular $\det_2(I-L_c^*L_c)>0$.
\end{theorem}
\begin{proof}
Write $J=1+\alpha^2\sin x\sin y$. On $J=0$ both sines are nonzero. If both partial derivatives vanished, both cosines would vanish, forcing $|\alpha|=1$. Thus zero is a regular value. A finite collection of coordinate charts using $J$ as one coordinate near its compact zero set gives
\[
 \int_{|J|\ge\delta}|J|^{-1}\,d\mu(x)d\mu(y)
 \le C_\alpha(1+|\log\delta|),\qquad 0<\delta<1/2.
\]
Indeed, in each such chart the volume density is bounded and the integral in the $J$ coordinate is logarithmic; away from the charts the reciprocal is bounded.

We next justify uniform fibre estimates and multiplicity. The analytic functions $F_u(y)=h_u'(y)$ of the preceding proof satisfy $F_u(0)=1$. At every $(u,y)$ some derivative in $y$, possibly of order zero, is nonzero. Compactness gives a finite cover by coordinate rectangles on each of which a fixed derivative of order at most $k$ has modulus bounded below by a positive constant. For each fixed $u$ these rectangles give intervals covering the circle. On an interval with derivative of order $l\ge1$ bounded below by $b>0$, the measure $\ell$ of the set $|F_u|<\delta$ satisfies $\ell\le C_l(\delta/b)^{1/l}$. To see this, if $\ell>0$, select $l+1$ points of the set separated by at least $\ell/(2(l+1))$ (successively remove intervals of radius $\ell/(2(l+1))$). The divided difference at these points is bounded by $C_l\delta/\ell^l$, while the generalized mean value theorem, obtained by repeated Rolle's theorem, identifies it with $F_u^{(l)}(\xi)/l!$. Intervals of order zero have empty sublevel set for small $\delta$. The finite cover gives a uniform bound $C\delta^{1/k}$. The same argument in $(x,v)$ coordinates applies to the other fibre, whose analytic Jacobian equals one at $x=0$. Increasing $k$ if needed, the Cauchy--Schwarz estimate of the preceding proof gives $\|P-P_\delta\|\le C\delta^{1/k}$.

On each interval of the finite cover the function $F_u$ has at most $l$ distinct zeros by Rolle's theorem (none for order zero). Hence the number of zeros of $h_u'$ is uniformly bounded. Between consecutive zeros the real lift of $h_u$ is strictly monotone, and its range on a period lies in $[-|\alpha|,2\pi+|\alpha|]$. Thus the number of regular preimages of any circle value under $h_u$ is bounded by a constant $B_\alpha$, uniformly in $u$. Since $x=u-\alpha\cos y$, this is also a bound on the regular multiplicity of $\Phi$.

By change of variables the kernel of $P_\delta$ is the sum of $|J|^{-1}$ over the preimages with $|J|\ge\delta$. Cauchy--Schwarz for this finite sum, followed by change of variables, yields
\[
 \|P_\delta\|_{\mathcal S_2}^2\le B_\alpha
 \int_{|J|\ge\delta}|J|^{-1}\,d\mu(x)d\mu(y)
 \le C_\alpha(1+|\log\delta|).
\]
The singular-value variational principle therefore gives
\[
 \sigma_j(P)\le C_\alpha\left(\delta^{1/k}
 +j^{-1/2}\sqrt{1+|\log\delta|}\right).
\]
Choose $\delta=(2+j)^{-k/2}/2$. Compression to mean-zero functions cannot increase singular values, proving \eqref{eq:super-sv}. Summability for $p>2$ follows; nonmembership for $p\le2$ follows from the sharp Hilbert--Schmidt threshold. Finally $L_c^*L_c\in\mathcal S_2$ and the strict contraction bound \eqref{eq:shear-doeblin} imply positivity of the regularized determinant by its convergent logarithmic series.
\end{proof}
The estimate does not assert a sharp singular-value equivalent. Convergence of the original overlaps in $\mathcal S_4$ is established separately in Theorem~\ref{thm:global-coupled-four}.

\subsection{Two-sided critical stability and strong convergence}
The one-sided hypothesis in the preceding critical convergence proposition can be relaxed by retaining the curvature of the sine in the Bessel arguments, as well as their finite-parameter bound at very high frequencies. This yields the same explicit dyadic estimates in a two-sided neighborhood of the critical value, independently of the general oscillatory argument.
\begin{proposition}[Uniform estimates for two-sided critical convergence]
Suppose $S\to\infty$, $S\theta_S\to c$, $4\pi|c|=1$, and
\begin{equation}\label{eq:critical-window}
 (4\pi S|\theta_S|-1)_+=O(S^{-1/2}).
\end{equation}
Then $M_{\theta_S,(S,S)}\to L_c$ in every fixed $\mathcal S_p$, $p>2$. In particular the ordinary determinant tends to zero, the regularized determinant tends to $\det_2(I-L_c^*L_c)>0$, and the lower limit of the spectral gap is at least $1/2$.
\end{proposition}
\begin{proof}
Write $a_S=4\pi S|\theta_S|$, $\varepsilon=(a_S-1)_+$ and, by symmetry of absolute entries, take $m\ge n\ge1$, $r=m$, $h=r^{-1/3}$. Fix $B=8\sinh 1$. On the compact interval $[0,B/2]$ the function $(z-|\sin z|)/z^3$, extended by $1/6$ at zero, has a strictly positive minimum. Since $a_S\to1$, for $1\le k\le BS$ and all sufficiently large $S$ this gives
\[
 |4S\sin(\pi k\theta_S)|\le a_S k-b k^3/S^2
\]
with a constant $b>0$. We may decrease $b$ so that the upper bound is at least $k/4$ throughout this range. The contour estimate with shifts $2h$ and $h$, and monotonicity of its argument-dependent upper bound, give a combined exponent bounded by
\[
 -(m-n)h+C+C_1\varepsilon r^{2/3}-C_2r^{8/3}/S^2.
\]
Indeed, the linear terms give the first and third terms, the hyperbolic sine cubic remainders are bounded since $rh^3=1$, and the argument deficit for $k=m$ alone gives the last term. Maximizing $C_1\varepsilon X-C_2 X^4/S^2$ over $X\ge0$ gives an upper bound $C_3 S^{2/3}\varepsilon^{4/3}$, bounded under \eqref{eq:critical-window}. For $n\ge m/2$, the two Gaussian prefactors evaluated at the argument upper bounds give $Cr^{-2/3}$; otherwise the exponential is bounded by $Ce^{-r^{2/3}/2}$. If $r>BS$, choose $B=8\sinh 1$. The factor of order $r$ has argument at most $4S$ and is bounded by $e^{-r+4S\sinh 1}\le e^{-r/2}$, while the other factor is at most one. These estimates hold also for negative indices by Bessel parity. The comparable dyadic row blocks therefore have operator norm at most $C2^{-j/3}$ and Hilbert--Schmidt norm at most $C$, by the same row and column summations as in the critical classification. The noncomparable part is dominated by an absolutely summable matrix. Interpolation gives a summable uniform $\mathcal S_p$ bound $C_p2^{-j(p-2)/(3p)}$. Entrywise convergence on each finite block and dominated summation prove the assertion. The determinant conclusions follow from Schatten H\"older, continuity of the regularized determinant, and the sharp threshold theorem. The gap bound follows from the shear minorization and operator norm convergence.
\end{proof}
Strong convergence under unrestricted coupled scaling yields a one-sided determinant bound independently of the Schatten norm estimates in Theorem~\ref{thm:global-coupled-four}.
\begin{lemma}[Strong coupled convergence and determinant upper bound]
For every real $c$, if $S\theta_S\to c$, both $M_{\theta_S,(S,S)}$ and its adjoint converge strongly to $L_c$ and its adjoint, respectively. Moreover,
\begin{equation}\label{eq:coupled-upper}
 \limsup_{S\to\infty}\mathscr D(\theta_S,S,S)
 \le \det_2(I-L_c^*L_c).
\end{equation}
\end{lemma}
\begin{proof}
For a fixed column $m$, the Bessel factor of order $n$ has argument bounded by $4\pi S|\theta_S||m|$, uniformly bounded as $S\to\infty$. Its factorial majorant is square summable in $n$; the other factor is at most one. Entrywise convergence therefore gives convergence of each column in $\ell^2$. The identical argument for fixed rows gives convergence of the adjoints on the Fourier basis. Contractivity and density extend both convergences to all vectors. Consequently $C_S=M^*M$ converges strongly to $C_c=L_c^*L_c$. For a fixed $k$, compress to the span of the first $k$ eigenvectors of the compact positive $C_c$. The compressed matrices converge in norm, so the min--max principle yields $\liminf_S\lambda_j(C_S)\ge\lambda_j(C_c)$ for $1\le j\le k$. The function $(1-x)e^x$ decreases on $[0,1]$ and takes values in $[0,1]$. Bounding the determinant product by its first $k$ factors and taking the upper limit gives the corresponding finite product for $C_c$. Letting $k\to\infty$ proves \eqref{eq:coupled-upper}, since $C_c\in\mathcal S_2$. This argument does not give the reverse inequality or operator norm convergence.
\end{proof}

\subsection{Quantitative compressions and Gram matrix localization}
Strong convergence alone does not imply convergence in Schatten norm. The following compression estimate gives a quantitative upper bound on the ordinary determinant, independently of Theorem~\ref{thm:global-coupled-four}.
\begin{proposition}[Growing compressions]
Write $M_S=M_{\theta_S,(S,S)}$, $\alpha_S=4\pi S\theta_S$, $\alpha=4\pi c$, and $e_S=|\alpha_S-\alpha|$. If $S\theta_S\to c$, then for the projection $P_N$ onto $0<|m|\le N$,
\begin{equation}\label{eq:growing-compression}
 \|P_N(M_S-L_c)P_N\|_{\mathcal S_2}
 \le C_c(N^2e_S+N^3/S).
\end{equation}
If $|\alpha|\ge1$, set $N_S=\lfloor\min(S^{1/3},e_S^{-1/2})\rfloor$, with the second argument infinite when $e_S=0$. For sufficiently large $S$ there is $b_c>0$ such that
\begin{equation}\label{eq:growing-divergence}
 \|M_S\|_{\mathcal S_2}^2\ge b_c\log N_S,
 \qquad \mathscr D_1(\theta_S,S,S)\le N_S^{-b_c}.
\end{equation}
In particular, exact coupling $\theta_S=c/S$ gives a logarithmic lower bound for the squared Hilbert--Schmidt norm and an algebraic upper bound for the ordinary determinant.
\end{proposition}
\begin{proof}
The integral defining $B_k$ gives $|B_k(z)-B_k(w)|\le2|z-w|$ for complex $z,w$, since the exponents are imaginary. The elementary inequality $|1-e^{-ix}-ix|\le x^2/2$ for real $x$ yields
\[
 |S(1-e^{-2\pi in\theta_S})-2\pi icn|
 \le |n|e_S/2+C_c n^2/S.
\]
The exact product formula for the overlap and $|B_k|\le1$ bound the entrywise difference by $C_c((|m|+|n|)e_S+(m^2+n^2)/S)$. Summing squares over the $2N$ by $2N$ compression proves \eqref{eq:growing-compression}. The choice of $N_S$ makes its right-hand side bounded, while $N_S\to\infty$. The logarithmic lower bound for the truncated squared norm of $L_c$ at and above critical coupling, proved earlier, and the reverse triangle inequality give $\|M_S\|_{\mathcal S_2}\ge \sqrt{b'_c\log N_S}-C_c$. Squaring for sufficiently large $S$ proves the first inequality in \eqref{eq:growing-divergence}. The second follows from $\det(I-M_S^*M_S)\le\exp(-\|M_S\|_{\mathcal S_2}^2)$.
\end{proof}

\begin{proposition}[Fourth moment criterion]
Under unrestricted coupled scaling $S\theta_S\to c$, convergence $M_S\to L_c$ in $\mathcal S_4$ is equivalent to
\begin{equation}\label{eq:fourth-moment-criterion}
 \limsup_{S\to\infty}\operatorname{Tr}((M_S^*M_S)^2)
 \le \operatorname{Tr}((L_c^*L_c)^2).
\end{equation}
\end{proposition}
\begin{proof}
Necessity follows from norm continuity. For sufficiency, the bound in \eqref{eq:fourth-moment-criterion} gives boundedness in $\mathcal S_4$ for large $S$. Entrywise convergence and density of finite matrices in the dual class $\mathcal S_{4/3}$ give weak convergence in $\mathcal S_4$ to $L_c$. For completeness one can avoid invoking uniform convexity of Schatten spaces: write $E=M_S-L_c$. Expansion of $\operatorname{Tr}((M_S^*M_S)^2)$ into words in $L_c,E$ and their adjoints gives the pure terms $\|L_c\|_{\mathcal S_4}^4+\|E\|_{\mathcal S_4}^4$. Every mixed word tends to zero. Indeed approximate each occurrence of $L_c$ by a finite matrix in $\mathcal S_4$; the error is uniformly small by Schatten H\"older. In the resulting mixed words a finite-rank factor is adjacent cyclically to an $E$ or $E^*$ factor. Strong convergence of both $E$ and $E^*$ to zero makes that product tend to zero in $\mathcal S_2$ (and in $\mathcal S_4$), while the other two factors are bounded in $\mathcal S_4$. H\"older gives convergence of the trace to zero. Thus the fourth moment equals $\|L_c\|_{\mathcal S_4}^4+\|E\|_{\mathcal S_4}^4+o(1)$, proving sufficiency.
\end{proof}
The criterion isolates the upper estimate needed for convergence. Theorem~\ref{thm:global-coupled-four} establishes convergence directly by uniform control of frequency tails, and hence also verifies this criterion.

\begin{proposition}[Uniform diagonal and finite-band control]
There is an absolute constant $C$ such that, for every nonzero integer $m$ and all real deformation and covariant parameters, the overlap satisfies
\[
 q(m):=\|Me_m\|^2\le C|m|^{-2/3},\qquad
 \sum_{|m|>N}q(m)^2\le C N^{-1/3}.
\]
Under coupled scaling $S\theta_S\to c$, put $C_S=M_S^*M_S$ and $C_c=L_c^*L_c$. For every fixed nonnegative integer $H$,
\begin{equation}\label{eq:finite-band-fourth}
 \lim_{S\to\infty}\sum_{\substack{m,m'\ne0\\|m-m'|\le H}} |(C_S)_{m,m'}|^2
 =\sum_{\substack{m,m'\ne0\\|m-m'|\le H}} |(C_c)_{m,m'}|^2.
\end{equation}
\end{proposition}
\begin{proof}
First, $\sup_x|J_k(x)|\le C|k|^{-1/3}$ for $k\ne0$. By parity take $k\ge1$, $x\ge0$, and use the integral with phase $ku-x\sin u$. If $x\le k/2$, the first derivative is at least $k/2$ and is monotone on each half-period; integration by parts bounds the integral by $C/k$. Otherwise remove intervals of total length $O(k^{-1/3})$ around the zeros of $\sin u$. On each remaining interval the second derivative has constant sign and modulus at least $b k^{2/3}$. For a phase with $|\phi''|\ge\lambda>0$ of constant sign, the set $|\phi'|\le\sqrt\lambda$ has length at most $2/\sqrt\lambda$; on the at most two complementary intervals integration by parts using monotonicity of $\phi'$ bounds the integral by $C/\sqrt\lambda$. This proves the claimed uniform Bessel bound. Apply it to the factor of order $m$ in the exact overlap formula and use Parseval on the factor of order $n$ to obtain the bound on $q(m)$. Summation proves the tail estimate.

Strong convergence gives convergence of each Gram entry. Cauchy--Schwarz gives $|(C_S)_{m,m'}|^2\le q_S(m)q_S(m')$. For each fixed offset $h=m'-m$, this is bounded by $C|m|^{-2/3}|m+h|^{-2/3}$ on the nonzero indices, a summable sequence. Dominated convergence followed by summation over the finitely many offsets proves \eqref{eq:finite-band-fourth}.
\end{proof}
Thus the contribution of each fixed-width band to the fourth moment converges. Uniform control of the complementary entries follows from Theorem~\ref{thm:global-coupled-four}.

Correlations between indices of sufficiently different moduli satisfy an exponential bound independently of oscillatory cancellation.
\begin{proposition}[Multiplicative localization of Gram correlations]
Under $S\theta_S\to c$, there exist $K>1$, $C>0$ and $\kappa>0$ such that, uniformly for sufficiently large $S$,
\begin{equation}\label{eq:mult-gram}
 |(C_S)_{m,m'}|\le C e^{-\kappa\max(|m|,|m'|)}
 \quad\text{if }\max(|m|,|m'|)\ge K\min(|m|,|m'|).
\end{equation}
The sum of squared Gram entries on this region converges to the corresponding sum for $C_c$, with a uniform exponentially small tail in the maximal index.
\end{proposition}
\begin{proof}
Choose $b\ge1$ such that $4\pi S|\theta_S|\le b$ eventually and put $B=2b\sinh 1$. The Bessel arguments in the overlap formula are bounded by $b|n|$ and $b|m|$, respectively. The contour estimate $|J_k(x)|\le\exp(-|k|+|x|\sinh 1)$ and the bound $|J_k(x)|\le1$ imply
\[
 |M_S(n,m)|\le e^{-\max(|n|,|m|)/2}
 \quad\text{if }\max(|n|,|m|)\ge B\min(|n|,|m|).
\]
Suppose $|m|\ge B^2|m'|$. In the Gram sum, the terms with $|n|\le |m|/B$ contribute at most $C|m|e^{-|m|/2}$. For $|n|>|m|/B$, we have $|n|>B|m'|$, and summation of the bound $e^{-|n|/2}$ gives at most $Ce^{-|m|/(2B)}$. Interchanging the columns handles the other ordering. This proves \eqref{eq:mult-gram} with $K=B^2$ after absorbing the polynomial factor into the exponential. There are $O(r)$ index pairs with maximal modulus $r$, so the squared bound has an exponentially small summed tail. Entrywise Gram convergence and dominated convergence prove the assertion.
\end{proof}
The estimate reduces the analysis of the fourth moment to correlations between indices of comparable moduli, including indices of opposite signs. The uniform estimates below treat this region.

The preceding localization also permits a uniform estimate on the simultaneous turning regions of the two Bessel factors. This is an estimate on the overlap itself, rather than on individual Gram entries.
\subsection{Uniform estimates near Bessel turning curves}
The localization estimates reduce the analysis to comparable Fourier indices. Near a turning curve, absolute Bessel bounds and the restricted number of admissible indices suffice for Schatten estimates, without cancellation of oscillatory phases.
\begin{proposition}[Simultaneous turning-region estimates]
Put $X_S(k)=4S|\sin(\pi k\theta_S)|$, fix $B>1$, and let $R=2^j$, $j\ge0$. Let $A_{S,j}^{(\beta)}$ retain the entries of $M_S$ satisfying
\[
 R\le |n|<2R,\qquad B^{-1}|n|\le |m|\le B|n|,
\]
\[
 \big||m|-X_S(n)\big|\le R^\beta,\qquad
 \big||n|-X_S(m)\big|\le R^\beta.
\]
For $\beta\ge0$ and $p>2$, uniformly in $S$,
\begin{equation}\label{eq:double-turning}
 \|A_{S,j}^{(\beta)}\|_{\mathcal S_p}^p
 \le C_{B,p} R^{(p-1)\beta-(2p-3)/3}.
\end{equation}
Consequently the series of these blocks converges in $\mathcal S_p$, with uniformly vanishing tails, if $\beta<(2p-3)/(3(p-1))$. In particular, for $0\le\beta<5/9$,
\[
 \sup_S\left\|\sum_{j\ge J}A_{S,j}^{(\beta)}\right\|_{\mathcal S_4}
 \le C_{B,\beta}2^{-J(5-9\beta)/12}.
\]
\end{proposition}
\begin{proof}
The uniform order bound for Bessel functions proved above gives $|A_{S,j}^{(\beta)}(n,m)|\le C_B R^{-2/3}$. For each row the first turning restriction allows at most $C R^\beta$ columns, including both signs. For each column the second restriction allows at most $C R^\beta$ rows. Schur's test therefore gives $\|A_{S,j}^{(\beta)}\|\le C_B R^{\beta-2/3}$. There are at most $4R$ rows, hence at most $C R^{1+\beta}$ retained entries. Summing their squares gives $\|A_{S,j}^{(\beta)}\|_{\mathcal S_2}^2\le C_B R^{\beta-1/3}$. The inequality $\|A\|_{\mathcal S_p}^p\le\|A\|^{p-2}\|A\|_{\mathcal S_2}^2$ proves \eqref{eq:double-turning}. Taking $p$th roots and summing the geometric series proves the tail assertions.
\end{proof}
At the natural turning width $\beta=1/3$, the bound holds for every $p>2$. In particular the simultaneous turning region has uniformly small tails in $\mathcal S_4$. The next proposition treats neighborhoods of either turning curve; the complementary oscillatory region is treated in the subsequent subsection. The estimates concern norms of restricted matrices and require no convergence of their indicator functions on the boundary.

The $\mathcal S_4$ estimate can be strengthened to include single turning regions by resolving both distances to the turning points.
\begin{proposition}[Single and double turning regions]
Assume $S\theta_S\to c$, and retain comparable indices as in the preceding proposition. Write $\Delta_1=||m|-X_S(n)|$ and $\Delta_2=||n|-X_S(m)|$. For $1/3\le\beta<1$, let $A_{S,j}^{\mathrm{near},\beta}$ retain entries for which $\min(\Delta_1,\Delta_2)\le R^\beta$, where $R=2^j$. Uniformly for sufficiently large $S$,
\begin{equation}\label{eq:single-turning}
 \|A_{S,j}^{\mathrm{near},\beta}\|_{\mathcal S_4}
 \le C_{c,B,\beta}(1+j)^2 2^{-j(1-\beta)/4}.
\end{equation}
In particular the sum over $j\ge J$ has $\mathcal S_4$ norm tending to zero uniformly as $J\to\infty$.
\end{proposition}
\begin{proof}
For $k\asymp R$ and $0\le x\le C R$ we first establish
\begin{equation}\label{eq:distance-bessel}
 |J_k(x)|\le C R^{-1/4}(R^{1/3}+|x-k|)^{-1/4}.
\end{equation}
By parity take $k>0$. Put $d=|x-k|$. For $d\le R^{1/3}$ use the uniform order estimate above. If $x<k$ and $d>R^{1/3}$, the first derivative of the phase $ku-x\sin u$ is at least $d$, and integration by parts on the two monotonicity intervals gives $C/d\le C(Rd)^{-1/4}$. If $x>k$ and $d>R^{1/3}$, put $u_0=\arccos(k/x)$. On $[u_0/2,(\pi+u_0)/2]$ the second derivative is at least a constant times $x\sin u_0=\sqrt{x^2-k^2}\asymp\sqrt{Rd}$. The second derivative estimate proved above gives $C(Rd)^{-1/4}$. On the two complementary intervals in $[0,\pi]$, the first derivative is monotone and has modulus at least a constant times $d$: at the left endpoint of the central interval this follows from $\cos(u_0/2)-\cos u_0\ge c(1-\cos u_0)$, and at its right endpoint from $\cos u_0+\sin(u_0/2)\ge c(1-\cos u_0)$. Integration by parts gives $C/d$. Reflection treats the negative half-period. This proves \eqref{eq:distance-bessel}.

Since $S\theta_S$ is bounded, both arguments are $O(R)$ on comparable indices. Partition the retained entries into dyadic distance shells $R^{1/3}+\Delta_1\asymp D$ and $R^{1/3}+\Delta_2\asymp E$, starting at $R^{1/3}$ and ending at $CR$. Each shell matrix $A$ has entries bounded by $CR^{-1/2}(DE)^{-1/4}$ by \eqref{eq:distance-bessel}. Each row has at most $CD$ entries and each column at most $CE$ entries, including both signs, because the corresponding order lies within distance $O(D)$ or $O(E)$ of a fixed argument. Both index sets have size $O(R)$, so there are at most $CR\min(D,E)$ entries. Schur's test and the sum of squared entries yield
\[
 \|A\|\le CR^{-1/2}(DE)^{1/4},\qquad
 \|A\|_{\mathcal S_2}^2\le C\frac{\min(D,E)}{\sqrt{DE}}.
\]
Consequently $\|A\|_{\mathcal S_4}^4\le C\min(D,E)/R$. The retained shells satisfy $\min(D,E)\le CR^\beta$, and there are at most $C(1+j)^2$ shell pairs. The triangle inequality gives \eqref{eq:single-turning}; summation over $j$ proves the uniform tail assertion.
\end{proof}
Thus even a single turning restriction of any fixed sublinear power width suffices for control of tails in $\mathcal S_4$. The complementary region, where both distances exceed $R^\beta$, requires the oscillatory estimates developed next. These estimates are combined with the turning-region bounds in Theorem~\ref{thm:global-coupled-four}.

\subsection{Oscillatory cancellation at intermediate and macroscopic scales}
Away from the turning curves, absolute bounds alone do not give summable estimates on dyadic blocks. We therefore use the mixed derivatives of the stationary phases to obtain operator-norm decay, treating intermediate and macroscopic scales separately.
\begin{proposition}[Oscillatory cancellation on intermediate rectangles]
Suppose $S\theta_S\to c$, $a=4\pi|c|>1$, and $R\to\infty$, $R/S\to0$. Let $I\times J$ be a compact rectangle of positive coordinates contained in $x<ay$, $y<ax$, disjoint from $x=y$. Retain the entries with $m/R\in I$, $n/R\in J$. The resulting block $A$ satisfies
\begin{equation}\label{eq:intermediate-cancellation}
 \|A\|\le C\sqrt{\log(2+R)/R},\qquad
 \|A\|_{\mathcal S_4}^4\le C\log(2+R)/R.
\end{equation}
The constants are uniform for sufficiently small $R/S$ and sufficiently small $|4\pi S|\theta_S|-a|$.
\end{proposition}
\begin{proof}
On positive indices the phases $\exp(i\pi mn\theta_S)$ and $\exp(-i\pi mn\theta_S)$ in the complex Bessel coefficients cancel. Remaining factors are diagonal unitaries. Put $b(y)=4\sin(|4\pi S\theta_S|(R/S)y/4)/(R/S)$. This converges smoothly on compact intervals to $ay$. The oscillatory Bessel expansion on the compact rectangle (the stationary-phase expansion used in the supercritical divergence proof) expresses the block, up to an entrywise $O(R^{-2})$ remainder, as a sum of four matrices $R^{-1}w(x,y)e^{iR H(x,y)}$. The amplitudes have uniformly bounded derivatives and the phases are signed sums of
\[
 \phi_b=\sqrt{b(y)^2-x^2}-x\arccos(x/b(y)),\qquad
 \psi_b=\sqrt{b(x)^2-y^2}-y\arccos(y/b(x)).
\]
At $b(y)=ay$ their mixed derivatives are respectively
\[ -\frac{x}{y\sqrt{a^2y^2-x^2}},\qquad -\frac{y}{x\sqrt{a^2x^2-y^2}}. \]
Equality of their absolute values is equivalent to
\[
 (x^2-y^2)[a^2(x^4+x^2y^2+y^4)-x^2y^2]=0.
\]
Thus all four mixed derivatives are bounded away from zero on the rectangle, also for the perturbed phases by smooth convergence. Subdivide the column interval into finitely many smaller intervals so that $|H_y(x,y)-H_y(x',y)|\le\pi/2$ within each. For a branch matrix $B$, the entries of $B^*B$ involve the sum over $n$ of a smooth bounded amplitude times $e^{iR(H(x',n/R)-H(x,n/R))}/R^2$. For $h=|m-m'|>0$, successive phase increments have constant sign and modulus between $c h/R$ and $\pi/2$, and their successive differences are $O(h/R^2)$, by the mean value theorem and the uniform derivative bounds. Discrete summation by parts, using $z_n=(z_n-z_{n+1})/(1-z_{n+1}/z_n)$, bounds the unnormalized sum by $CR/h$: the endpoint and amplitude variation terms are $O(R/h)$ and the variation of the reciprocal denominator is $O(R/h)$ as well. The diagonal sum is $O(R)$. Consequently $|(B^*B)_{m,m'}|\le C/[R(1+h)]$. Schur's test gives $\|B\|^2\le C\log(2+R)/R$. The finite subdivision and the four branches preserve this bound up to constants. The remainder has Hilbert--Schmidt norm $O(R^{-1})$, and the entire block has bounded Hilbert--Schmidt norm by its entrywise $O(R^{-1})$ bound. Interpolation proves the $\mathcal S_4$ estimate.
\end{proof}
This result controls fixed intermediate rectangles separated from the turning curves and the diagonal. It does not give constants uniform as these boundaries are approached, or as $R/S$ stays away from zero. The global convergence theorem below supplies the missing uniform estimates.

The diagonal restriction can now be removed on compact interior rectangles by retaining the order of vanishing of the mixed phase.
\begin{proposition}[Uniform interior cancellation across the diagonal]
Under the hypotheses of the preceding proposition, let $I\times J$ be any compact positive rectangle strictly inside the double oscillatory domain, possibly meeting $x=y$. Then, uniformly for sufficiently small $R/S$ and coupling error,
\[
 \|A\|\le C R^{-1/10},\qquad \|A\|_{\mathcal S_4}\le C R^{-1/20}.
\]
\end{proposition}
\begin{proof}
Write $U=x/(y\sqrt{a^2y^2-x^2})$ and $V=y/(x\sqrt{a^2x^2-y^2})$. Rationalizing $V-U$ gives $\partial_{xy}(\phi-\psi)=-(x-y)G_a$, where
\[
G_a=\frac{(x+y)[a^2(x^4+x^2y^2+y^4)-x^2y^2]}
{x^2y^2(a^2y^2-x^2)(a^2x^2-y^2)(U+V)}.
\]
This is smooth and strictly positive in the interior; on the diagonal $G_a(t,t)=(3a^2-1)/(t^2(a^2-1)^{3/2})$. The perturbed mixed difference is antisymmetric under exchange of $x,y$, hence vanishes on the diagonal. Division by $x-y$ near the diagonal is justified by integrating its first derivative along the segment from $(y,y)$ to $(x,y)$ in a slightly larger interior neighborhood. Smooth convergence implies uniform convergence of the quotient there; away from the diagonal ordinary uniform convergence suffices. Thus the mixed difference has modulus at least $\kappa|x-y|$, and the same-sign branches have mixed derivative bounded away from zero.

Set $d=R^{-1/10}$ and partition both coordinate intervals into intervals of length at most $d$ using a common grid. Discard cells whose distance to the diagonal is less than $d$. Their union lies in $|x-y|\le3d$. The entrywise bound $C/R$ and Schur's test bound this part in operator norm by $C(d+R^{-1})$. Its $\mathcal S_4$ norm is also $O(d^{3/4})$ by interpolation, but for the full matrix we will use its operator norm only. On each remaining cell the mixed derivative of each branch has constant sign and modulus at least $\kappa d$. For two columns separated by $h>0$, the successive phase increments have modulus between $\kappa dh/R$ and $Ch/R\le Cd$, and their successive differences are $O(h/R^2)$. Discrete summation by parts as in the preceding proof bounds the unnormalized sum by $CR/(d^2h)$: the reciprocal denominator variation is bounded by the number of summands times $C(h/R^2)/(dh/R)^2$. Thus the operator norm of a cell is at most $Cd^{-1}\sqrt{\log(2+R)/R}$. Summing over at most $Cd^{-2}$ cells and four branches gives $Cd^{-3}\sqrt{\log(2+R)/R}$. The stationary-phase remainder has Hilbert--Schmidt norm $O(R^{-1})$. The full operator norm is therefore $O(R^{-1/10})$. Since its Hilbert--Schmidt norm is bounded, interpolation gives $\|A\|_{\mathcal S_4}=O(R^{-1/20})$.
\end{proof}

The macroscopic regime requires a different argument because the sine derivative can vanish or change sign. Nevertheless, no branch has an identically vanishing mixed derivative on an open oscillatory region.
\begin{proposition}[Macroscopic cancellation]\label{prop:macro-cancellation}
Suppose $S\theta_S\to c$, $a=4\pi|c|\ge1$. For any fixed $\rho>0$, let $P_{\ge\rho S}$ project onto $|m|\ge\rho S$. Then
\[
 \|M_S P_{\ge\rho S}\|_{\mathcal S_4}+\|P_{\ge\rho S}M_S\|_{\mathcal S_4}\longrightarrow0.
\]
\end{proposition}
\begin{proof}
Use macroscopic coordinates $x=|m|/S$, $y=|n|/S$ and put $s(t)=4\sin(at/4)$, $b=|s|$. On the double oscillatory domain $x<b(y)$, $y<b(x)$, the mixed derivatives of the two stationary phases are
\[
 -\frac{x b'(y)}{b(y)\sqrt{b(y)^2-x^2}},\qquad
 -\frac{y b'(x)}{b(x)\sqrt{b(x)^2-y^2}}.
\]
If any signed sum vanished on an open set, squaring and clearing denominators would give the analytic identity
\begin{align*}
 x^2s'(y)^2s(x)^2(s(x)^2-y^2)
 &=y^2s'(x)^2s(y)^2(s(y)^2-x^2).
\end{align*}
Analytic continuation to the real plane and evaluation at $x=0$ would give $0=a^2y^2s(y)^4$, a contradiction. Each mixed derivative therefore has a null zero set. Here the elementary analytic zero-set fact follows locally by expanding in one coordinate: a nonzero Taylor coefficient is an analytic function of the other coordinate with isolated zeros, and Fubini applies to the remaining one-dimensional analytic sections.

By multiplicative localization and the exponential bound for orders exceeding $8S\sinh1$, it suffices to consider a fixed compact rectangle of positive coordinates bounded away from zero, in each sign quadrant. The omitted entries have exponentially small Hilbert--Schmidt norm: for separated moduli use the bound $e^{-\max(|m|,|n|)/2}$, and for orders exceeding $8S\sinh1$ use the same bound from the absolute argument bound $4S$. Signs of indices and of the sine on each oscillatory rectangle only change diagonal unitary factors in the exact Bessel formula, by $J_{-k}(z)=(-1)^kJ_k(z)$ and $J_k(-z)=(-1)^kJ_k(z)$; the bilinear exponential phases cancel as before.

Fix $0<d<1/2$. Remove entries within distance $dS$ of either turning curve, using the actual arguments at parameter $S$. The distance-shell estimate of the preceding turning-region proof, with $R$ comparable to $S$, gives a $\mathcal S_4$ norm at most
\[
 C\sum_{D\lesssim dS}(D/S)^{1/4}(1+\log(S/D))
 \le C d^{1/4}(1+|\log d|)
\]
for all sufficiently large $S$. Indeed, order the dyadic shell widths so that $D\le E$ and sum first over $E\ge D$; the remaining geometric sum has the displayed bound. This argument applies to arbitrary subsets of each shell, since the row and column counts only decrease. Where either argument lies below its order by at least $dS$, a sufficiently small fixed positive contour displacement gives exponential decay uniformly.

At $a=1$ the limiting double oscillatory domain is empty: $4|\sin(t/4)|<t$ for every $t>0$. On the compact positive coordinate rectangle this inequality has a uniform positive margin. Uniform convergence of the actual arguments therefore excludes simultaneous oscillation for all sufficiently large $S$. The turning and forbidden estimates above suffice in this case.

On the remaining double oscillatory region, the entries are bounded by $C_d/S$. For fixed $d$, discard a neighborhood of the zero sets of the four limiting mixed derivatives and the boundary curves, of arbitrarily small area. More explicitly, a sufficiently fine finite rectangular grid retains cells whose closures lie in the oscillatory domain, away from these zero sets and the turning boundaries at distance $d/2$. The uncovered portion of the region with both actual distances at least $dS$ can be made of arbitrarily small area, since the limiting zero sets and boundary curves have measure zero and the parameters converge uniformly. The grid can be chosen so the omitted portion is covered by finitely many cells of arbitrarily small total area (within the region with distances at least $dS$). Its Hilbert--Schmidt norm is bounded by $C_d$ times the square root of that area, up to $o(1)$ from lattice counting. Choose retained cells with closures inside the limiting region where both signed oscillatory distances are strictly greater than $d$. By uniform convergence and finiteness of the grid, all entries of each retained cell then have actual distances greater than $dS$ for sufficiently large $S$. Thus the retained full rectangles and the removed turning entries are disjoint; the uncovered oscillatory entries are confined to the discarded cells and a vanishing neighborhood of the boundary level sets. Those level sets are null since each is a graph in one coordinate. The stationary-phase expansion and discrete summation by parts of the intermediate-rectangle proof apply unchanged: smooth convergence on the cell and a mixed derivative bounded away from zero give operator norm $O(\sqrt{\log S/S})$ and bounded Hilbert--Schmidt norm. The finite sum tends to zero in $\mathcal S_4$. Rectangular cuts at $x=\rho$ or $y=\rho$ do not change these estimates. Let the discarded area tend to zero for fixed $d$, then let $d\downarrow0$. This proves both assertions.
\end{proof}
The macroscopic estimate controls the entire high-frequency tail at scales comparable to the covariant parameters. To pass from finite compressions to global convergence, we must also control the sum over intermediate dyadic scales uniformly in the parameters.

\subsection{Global coupled convergence and spectral consequences}
We now combine the turning-region estimates with oscillatory cancellation. Concavity of the sine supplies a lower bound for the mixed phase derivatives that remains effective near the turning curves, allowing uniform summation over intermediate scales.
\begin{theorem}[Global coupled convergence in the Schatten class of order four]\label{thm:global-coupled-four}
If $S\to\infty$ and $S\theta_S\to c\in\mathbb R$, then
\begin{equation}\label{eq:global-coupled-four}
 \|M_S-L_c\|_{\mathcal S_4}\longrightarrow0,\qquad
 \mathscr D(\theta_S,S,S)\longrightarrow\det_2(I-L_c^*L_c)>0.
\end{equation}
Moreover, with the gap notation of the coupled scaling results,
\begin{equation}\label{eq:coupled-gap-lower}
 \liminf_{S\to\infty}\lambda_0(\theta_S,(S,S))\ge (1+16\pi^2c^2)^{-1}.
\end{equation}
\end{theorem}
\begin{proof}
The subcritical case follows from the earlier Hilbert--Schmidt convergence. Assume $a=4\pi|c|\ge1$. Work in a fixed positive coordinate rectangle $[l,L]^2$, $0<l<L$, containing each comparable-modulus row shell $R\le |n|<2R$ and its admissible columns, with $x=|m|/R$, $y=|n|/R$. Exponentially small separated-modulus entries are already controlled. For a sufficiently small fixed $\delta_0>0$ and $R/S\le\delta_0$, $b(t)=4\sin(a_S(R/S)t/4)/(R/S)$, $a_S=4\pi S|\theta_S|$, is positive, increasing and concave there, with $b,b'$ bounded above and below and all fixed-order derivatives bounded uniformly.

Write $U=x b'(y)/(b(y)\sqrt{b(y)^2-x^2})$ and $V=y b'(x)/(b(x)\sqrt{b(x)^2-y^2})$. In the double oscillatory domain,
\begin{align*}
 \partial_x\log(U/V)={}&x^{-1}+b'(x)/b(x)-b''(x)/b'(x)\\
 &+\frac{b(x)b'(x)}{b(x)^2-y^2}+\frac{x}{b(y)^2-x^2}\ge x^{-1}.
\end{align*}
The interval joining $x$ to $y$ at fixed $y$ stays in the domain: monotonicity and the two oscillatory inequalities imply $b(y)>y$, and the admissible $x$ form an interval. Since $U/V=1$ at $x=y$, integration and the uniform positive lower bounds on $U,V$ give $|U-V|\ge k|x-y|$. Also $U+V\ge k$. These lower bounds do not deteriorate at the turning curves.

We give the details of the uniform cutoff argument. Put $d=R^{-\gamma}$ with a sufficiently small fixed $\gamma>0$. Entries with either turning distance at most $C dR$ have $\mathcal S_4$ norm $O(d^{1/4}(1+|\log d|))$ by the distance-shell summation in the macroscopic proof (take $\gamma<2/3$). If either argument is below its order by at least $dR$, the contour bound with displacement $u=k_0\sqrt d$, for a sufficiently small constant $k_0>0$, gives $\exp(-k_1 R d^{3/2})$. On the remaining region the entry bound is $C R^{-1}d^{-1/2}$. A band $|x-y|\le C d^2$ has at most $C R(1+Rd^2)$ entries, so its Hilbert--Schmidt norm is at most $C(d^{1/2}+R^{-1/2}d^{-1/2})$.

Write $Q=b(y)^2-x^2$ (and use its transposed counterpart). On the region with positive turning distances at least $d/2$, $Q\ge kd$ and its fixed-order derivatives are uniformly bounded. Differentiation gives $|\partial^\mu Q^{-r}|\le C_{\mu,r}d^{-r-|\mu|}$ for $r>0$. The mixed derivative formula and the product amplitude $w$, proportional to the product of the two discriminants raised to the power $-1/4$, consequently give
\[
 |H_{xy}|\le Cd^{-1/2},\quad |H_{xyy}|\le Cd^{-3/2},
 \quad |w|\le Cd^{-1/2},\quad |w_y|\le Cd^{-3/2}.
\]
The stationary-phase remainder also admits a polynomial loss. To see this directly, in the Bessel integral with phase $xt-b(y)\sin t$, the two stationary points have separation at least $k\sqrt d$ and second derivative of modulus at least $k\sqrt d$. Integrate on intervals of radius $r=R^{-2/5}$ about each stationary point. Taylor expansion to second order has integrated error $O(Rr^4)=O(R^{-3/5})$, since the third derivative is bounded. Extending each quadratic integral to the real line costs $O((R\sqrt d\,r)^{-1})$ by integration by parts. On the complement the first derivative has modulus at least $k\sqrt d\,r$ (for $r\ll\sqrt d$), and is monotone on a bounded number of intervals. Integration by parts gives the same bound. Thus each Bessel expansion has remainder $O(d^{-1/2}R^{-3/5})$, and leading amplitude $O(R^{-1/2}d^{-1/4})$. The product remainder on the full rectangle has Hilbert--Schmidt norm $O(d^{-K_0}R^{-1/10})$ for some finite $K_0$, since there are $O(R^2)$ entries. The separation condition $r\ll\sqrt d$ holds for $\gamma<4/5$. The product error is bounded by $C(d^{-3/4}R^{-1/10}+d^{-1}R^{-1/5})$ in Hilbert--Schmidt norm, so one may take $K_0=1$ for $0<d<1$.

Partition the coordinate rectangle into a grid of side at most $d^3$, with at most $Cd^{-6}$ cells. Its diameter is $o(d^2)$ and its width times the mixed derivative bound is $O(d^{5/2})$. Use full cells whose closures have both turning distances at least $d$ and diagonal distance at least $d^2$. To justify the discarded cells, write $g_1=b(y)-x$, $g_2=b(x)-y$, and $g_3=x-y$. Each varies by at most $Cd^3$ on a cell. If a cell fails one of the retention tests, every point in it satisfies either $g_i\le-d$ for some $i=1,2$, or $|g_i|\le2d$ for some $i=1,2$, or $|g_3|\le2d^2$, for sufficiently small $d$. Assign discarded entries first to the forbidden region, then to the turning region, and finally to the diagonal band. In the last region both signed turning distances exceed $2d$, so the stated diagonal Hilbert--Schmidt estimate applies. These assignments are disjoint. The turning estimates apply to arbitrary subsets by their row and column counts; the other two estimates are entrywise Hilbert--Schmidt bounds. Thus no contractivity of arbitrary entrywise restrictions in Schatten norms is required. The rectangular row-shell cut causes no change. One may use the whole comparable column interval rather than a slanted comparability cut, since any additional separated-modulus entries are exponentially small.

On each retained cell the four phase branches have mixed derivative of constant sign and modulus at least $kd^2$. For column separation $h>0$ the increments have modulus between $kd^2h/R$ and $\pi/2$, and successive differences are at most $Cd^{-3/2}h/R^2$. The reciprocal denominator variation is at most $Cd^{-11/2}R/h$, by summing over at most $CR$ increments. The Gram amplitude $W=\overline{w(x,y)}w(x',y)$ has supremum at most $Cd^{-1}$ and total variation at most $Cd^{-2}$. Discrete summation by parts thus bounds the Gram entry by $Cd^{-8}/(R(1+h))$, including the diagonal by direct summation. Schur's test gives operator norm $Cd^{-4}\sqrt{\log(2+R)/R}$ for each branch, while its Hilbert--Schmidt norm is at most $Cd^{-1/2}$. Interpolation and summation over the cells give
\[
 \|A_R^{\rm osc}\|_{\mathcal S_p}\le C_p d^{-10}
 \left(\frac{\log(2+R)}{R}\right)^{(p-2)/(2p)},\qquad p>2,
\]
for the sum of the leading stationary terms. Indeed the interpolated loss per cell is at most $d^{-4}$, and the number of cells is at most $Cd^{-6}$. In particular one may take $K_3=10$ for $p=4$. For clarity, put $r_k=2S\sin(\pi k\theta_S)$, which is signed. The exact entry formula and $B_j(i r e^{-i\varphi})=i^j e^{-ij\varphi}J_j(2r)$ for real $r$ give
\[
 M_S(n,m)=i^{n-m}(-1)^m J_m(2r_n)J_n(2r_m).
\]
The bilinear phases cancel for all signed indices. In each quadrant, reindex by positive moduli and use $J_{-k}(z)=(-1)^kJ_k(z)$ and $J_k(-z)=(-1)^kJ_k(z)$. On a retained rectangle the signs of $r_n,r_m$ are constant (their arguments cannot vanish in the oscillatory region). All resulting parity factors are products of row and column signs, hence diagonal unitaries. Each quadrant therefore obeys the same estimates, and summation over the four quadrants costs only a fixed factor. This reasoning also applies to the retained macroscopic rectangles.

Choose $\gamma>0$ small enough that $\gamma K_0<1/10$, $\gamma K_3<1/4$ and $\gamma<2/3$. All displayed bounds are then summable on $R=2^j$, uniformly for $R/S\le\delta_0$. This proves uniform vanishing of the intermediate row-shell tails. For $R/S>\delta_0$, the macroscopic cancellation proposition gives vanishing $\mathcal S_4$ norm of the entire row tail. The proposition includes $a=1$ by the strict sine inequality on compact positive macroscopic coordinates. Combining the two estimates gives $\lim_{N\to\infty}\limsup_{S\to\infty}\|(I-P_N)M_S\|_{\mathcal S_4}=0$. The same argument with columns and rows exchanged gives the column-tail estimate. Since $L_c\in\mathcal S_4$ and finite compressions converge, the triangle inequality proves \eqref{eq:global-coupled-four}'s norm assertion. Schatten H\"older gives convergence of the Gram operators in $\mathcal S_2$, hence continuity of the regularized determinant. The shear minorization and the overlap gap bound give the asserted lower bound.
\end{proof}

The exponent four is natural for the regularized determinant, because the associated Gram operator then belongs to the Hilbert--Schmidt class. Interpolation of the preceding estimates extends convergence to every Schatten exponent greater than two.
\begin{corollary}[Coupled convergence in every Schatten class above two]\label{cor:global-coupled-p}
If $S\to\infty$ and $S\theta_S\to c\in\mathbb R$, then for every fixed $p>2$,
\begin{equation}\label{eq:coupled-all-p}
 \|M_S-L_c\|_{\mathcal S_p}\longrightarrow0.
\end{equation}
\end{corollary}
\begin{proof}
It suffices to treat $2<p<4$, since the preceding theorem handles $p\ge4$. Put $\nu=(p-2)/(2p)>0$. For a distance shell with $D\le E$, the operator and Hilbert--Schmidt bounds in the turning-region argument give
\begin{align*}
 \|A_{R;D,E}\|_{\mathcal S_p}^p
 &\le \|A_{R;D,E}\|^{p-2}\|A_{R;D,E}\|_{\mathcal S_2}^2\\
 &\le C_p(D/R)^{(p-2)/2}(E/D)^{(p-4)/4}.
\end{align*}
Put $\beta=(4-p)/(4p)>0$. Taking the $p$th root gives
\[
 \|A_{R;D,E}\|_{\mathcal S_p}\le C_p(D/R)^\nu(D/E)^\beta.
\]
For fixed $D$, the dyadic widths $E\ge D$ give a geometric sum bounded by $C_p(D/R)^\nu/(1-2^{-\beta})$. Interchanging $D,E$ when necessary, the portion within distance $dR$ of either turning curve has smaller width at most $CdR$, provided $R^{-2/3}\le d<1/2$. Summing over these smaller dyadic widths gives
\[
 \|A_R^{\mathrm{turn}}\|_{\mathcal S_p}
 \le \frac{C_p d^\nu}{(1-2^{-\beta})(1-2^{-\nu})}.
\]
The estimate applies to arbitrary subsets of the shells, since the entry and counting bounds used above remain valid under such restrictions. The constants need not be uniform at either endpoint $p=2,4$.

In the macroscopic proof the discarded small-area sets and forbidden regions are controlled in Hilbert--Schmidt norm, which dominates the $p$-norm. On each retained rectangle the operator norm tends to zero and the Hilbert--Schmidt norm stays bounded. The same interpolation inequality therefore proves convergence to zero in $\mathcal S_p$. Taking the discarded area to zero and then $d$ to zero proves the macroscopic tail estimate in $\mathcal S_p$ (also at $a=1$, where the limiting double oscillatory domain is empty).

For intermediate scales retain the grid, forbidden-region and diagonal estimates of Theorem~\ref{thm:global-coupled-four}. The latter two estimates and the stationary-phase remainder are in Hilbert--Schmidt norm. On each retained cell interpolation now gives a bound $C_p d^{-K_p}(\log(2+R)/R)^\nu$ after summation over the cells, with $K_p=10$, independently of $R,S,d$. Indeed the operator bound has the square-root factor and the Hilbert--Schmidt bound has only a polynomial loss in $d^{-1}$. Choose $d=R^{-\gamma}$ with $\gamma>0$ satisfying the previous remainder restrictions and $\gamma K_p<\nu$. Every contribution is then summable on dyadic scales, including the turning contribution $C_p R^{-\gamma\nu}$. This proves uniform row and column tail control in $\mathcal S_p$. The limit belongs to $\mathcal S_p$ by the preceding classification, and finite compressions converge. The same triangle inequality as in the theorem on convergence in $\mathcal S_4$ completes the proof. The subcritical case follows directly from Hilbert--Schmidt convergence.
\end{proof}
For $4\pi|c|\ge1$ the restriction $p>2$ is sharp: the limit is not Hilbert--Schmidt, and the finite-parameter Hilbert--Schmidt norms diverge. No uniformity as $p\downarrow2$ is asserted.

\begin{corollary}[Fractional spectral moments]\label{cor:fractional-moments}
If $S\to\infty$ and $S\theta_S\to c\in\mathbb R$, then for every fixed real $q>1$,
\begin{equation}\label{eq:coupled-fractional-moments}
 \lim_{S\to\infty}\operatorname{Tr}((M_S^*M_S)^q)
 =\operatorname{Tr}((L_c^*L_c)^q).
\end{equation}
\end{corollary}
\begin{proof}
Apply Corollary~\ref{cor:global-coupled-p} with $p=2q$ and use the reverse triangle inequality for the Schatten norm. Taking the continuous power $2q$ proves the assertion.
\end{proof}
At and above threshold the first spectral moment diverges, although every fixed spectral moment of order greater than one converges.
Table~\ref{tab:balanced-regimes} collects the conclusions of this section. In particular, the loss of Hilbert--Schmidt summability does not imply loss of a positive spectral gap; the last row records a lower bound, not an exact gap limit.
\begin{table}[htbp]
\caption{Balanced commutative scaling $S\theta_S\to c$, with $a=4\pi|c|$. Determinant limits refer to the original overlaps.}\label{tab:balanced-regimes}
\centering
\begin{tabular}{llll}
Property & $a<1$ & $a=1$ & $a>1$\\
\hline
$L_c\in\mathcal S_2$ & Yes & No & No\\
Convergence in $\mathcal S_p$, $p>2$ & Yes & Yes & Yes\\
Ordinary determinant limit & Positive & Zero & Zero\\
Regularized determinant limit & Positive & Positive & Positive\\
Gap lower bound (liminf) & $(1+a^2)^{-1}$ & $1/2$ & $(1+a^2)^{-1}$
\end{tabular}

\end{table}

\section{Quantum Markov dynamics and fixed-point structure}
The geometric and spectral results have a dynamical consequence. The
self-adjoint operator constructed in Proposition~\ref{prop:common-form}
generates a symmetric tracial quantum Markov semigroup, as we now prove. We identify its fixed points with the common covariant kernel
and translate positive spectral bounds into quantitative $L^2$
relaxation.

The construction uses the following closure property of tracial quantum
Markov maps under $L^2$ convergence.

\begin{lemma}[Normal Markov limits of tracial $L^2$ approximants]
\label{lem:markov-limit}
Let $(M,\tau)$ be a finite von Neumann algebra with faithful normal
tracial state. Suppose $\Phi_N:M\to M$ are normal, unital,
completely positive and trace-preserving maps and that, for every
$x\in M$, the vectors $\Phi_N(x)$ converge in $L^2(M,\tau)$
to $Tx$. Then $T$ is the $L^2$ implementation of a unique normal,
unital, completely positive, trace-preserving map $\Phi:M\to M$.
\end{lemma}
\begin{proof}
Unital completely positive maps are contractions in operator norm.
Thus $\|\Phi_N(x)\|_\infty\le\|x\|_\infty$. The operator-norm ball
of radius $\|x\|_\infty$ is weak-* compact in $M$ and closed under
$L^2$ convergence on uniformly bounded sets. Consequently $Tx$
belongs to $M$ and $\|Tx\|_\infty\le\|x\|_\infty$.
The same argument in $M_k(M)$, using entrywise $L^2$ convergence,
shows that $\Phi$ is completely positive; positivity is closed in
$L^2$ on uniformly bounded self-adjoint sets. Since
$\Phi_N(1)=1$ and $\tau\circ\Phi_N=\tau$, the limit is unital and
trace-preserving.

It remains to verify normality.
If $0\le x_\alpha\uparrow x$ is an increasing
bounded net in $M$, then $\|x-x_\alpha\|_2\to0$ by normality of
$\tau$ and the estimate
$\|x-x_\alpha\|_2^2\le \|x\|_\infty\tau(x-x_\alpha)$.
The Kadison--Schwarz inequality and trace preservation imply
$\|\Phi(y)\|_2^2\le\tau(\Phi(y^*y))=\|y\|_2^2$
for $y\in M$. Hence
$\|\Phi(x)-\Phi(x_\alpha)\|_2\to0$.
As $\Phi$ is positive, $\Phi(x_\alpha)$ is an increasing bounded
net with supremum $y\le\Phi(x)$ in $M$. The $L^2$ convergence just
proved implies $\tau(\Phi(x)-\Phi(x_\alpha))\to0$; normality
of $\tau$ then gives $\tau(\Phi(x)-y)=0$. Faithfulness yields
$y=\Phi(x)$. Hence $\Phi$ preserves suprema of bounded
increasing positive nets and is normal.
\end{proof}

The terminology ``ergodicity'' requires a specified dynamical object.
The next result supplies that object and separates the fixed-point
assertion from any unproved uniformity in the parameters.
\begin{theorem}[Conservative quantum Markov dynamics]
For real $t=(t_1,t_2)$, let $\mathfrak q_t$ be the closed nonnegative
quadratic form on $\mathcal H$ defined by
\[
 \mathfrak q_t[x]=\|A_1(t_1)x\|_2^2+\|A_2(t_2)x\|_2^2,
 \qquad \operatorname{Dom}(\mathfrak q_t)
 =\operatorname{Dom}(D_1)\cap\operatorname{Dom}(D_2).
\]
Its nonnegative self-adjoint operator $\mathcal L_t$ generates a
strongly continuous, self-adjoint contraction semigroup
$P_s^t=e^{-s\mathcal L_t}$ on $L^2(A_\theta,\tau)$.
The semigroup is the $L^2$ implementation of a normal, unital,
completely positive, trace-preserving semigroup on the tracial von
Neumann algebra $M=A_\theta''$. Its fixed-point space satisfies
\[
 \operatorname{Fix}(P^t)
 =\ker\mathcal L_t
 =\ker A_1(t_1)\cap\ker A_2(t_2).
\]
In particular, for every real parameter pair,
$P^t$ is ergodic in the tracial $L^2$ sense: its fixed vectors are
exactly $\mathbb C1$. For each such real $t$ there is also a
parameter-dependent spectral gap $\gamma(t)=\lambda_0(t)>0$ on $\mathcal H_0$,
and
\[
 \|P_s^t x-\tau(x)1\|_2
 \le e^{-s\gamma(t)}\|x-\tau(x)1\|_2
 \quad(s\ge0).
\]
For general deformation no positive lower bound uniform over the entire
parameter plane is asserted. At fixed rational deformation such a bound
was established above; other uniform bounds hold on specified parameter sets.
\end{theorem}
\begin{proof}
Each $A_j(t_j)$ is a bounded self-adjoint perturbation of the
self-adjoint Fourier multiplier $D_j$, and hence is self-adjoint on
$\operatorname{Dom}(D_j)$. Proposition~\ref{prop:common-form} establishes the common form domain,
closedness, and compactness of the form embedding. The representation
theorem for closed forms supplies $\mathcal L_t$.

For real $r$, let $\alpha_j^r$ be the trace-preserving Fourier
rotation automorphism implemented by $e^{irD_j}$. Since $X_j^*=-X_j$,
$G_j(t_j)$ implements the normal inner automorphism
$\beta_j(x)=e^{t_jX_j}xe^{-t_jX_j}$ of $M$. The closed-domain gauge
identity \eqref{eq:gauge} and unitary functional calculus give
\[
 e^{irA_j(t_j)}=G_j(-t_j)e^{irD_j}G_j(t_j).
\]
Thus this group implements $\beta_j^{-1}\circ\alpha_j^r\circ\beta_j$,
a normal trace-preserving $*$-automorphism group. This directly
connects the Markov construction to the directional kernel reduction.

For $s>0$, the Gaussian functional calculus identity
\[
 e^{-sA_j^2}
 =\frac1{\sqrt{4\pi s}}\int_{\mathbb R}
 e^{-r^2/(4s)}e^{irA_j}\,dr
\]
shows that each one-directional heat semigroup is a normal, unital,
completely positive, trace-preserving map on $M$ (the integral is
understood ultraweakly on $M$ and strongly on $L^2$).
The form-product version of the Trotter--Kato theorem gives
\[
 e^{-s\mathcal L_t}x
 =\lim_{N\to\infty}
 \bigl(e^{-sA_1^2/N}e^{-sA_2^2/N}\bigr)^N x
 \quad\text{in }L^2.
\]
The approximants are normal unital completely positive maps and
preserve $\tau$. The passage from $L^2$ convergence to normality and
complete positivity follows from Lemma~\ref{lem:markov-limit}; no operator-norm convergence on $M$ is required.

The resulting maps form a semigroup because their $L^2$ implementations
do. For each $x\in M$, strong continuity in $L^2$ implies ultraweak
continuity in time: convergence against $L^2$ densities follows by
Cauchy--Schwarz, and arbitrary normal functionals in $L^1$ can be
approximated in $L^1$ by $L^2$ densities, using the uniform bound
$\|P_s^t x\|_\infty\leq\|x\|_\infty$.

For a nonnegative self-adjoint operator,
$\operatorname{Fix}(e^{-s\mathcal L_t}:s\ge0)=\ker\mathcal L_t$.
Moreover, $\langle x,\mathcal L_t x\rangle=\mathfrak q_t[x]$
for vectors in the operator domain, and the general form-kernel
criterion identifies $\ker\mathcal L_t$ with the common kernel
of $A_1,A_2$. Theorem~\ref{thm:universal} gives the scalar fixed-point assertion.

Finally, the form domain embeds compactly into $\mathcal H$:
its norm is equivalent to the weighted $\ell^2$ norm with weights
$1+m^2+n^2$, whose unit ball has uniformly small Fourier tails.
Thus $\mathcal L_t$ has compact resolvent. Since its kernel is
$\mathbb C1$ for every real parameter pair, the next eigenvalue is
strictly positive, yielding the stated exponential estimate by
spectral calculus.
\end{proof}
\section{Conclusion}
The classical geometry of pairs of subspaces and the theory of tracial Dirichlet forms provide the functional-analytic foundations. The specific contribution here is to make the relative geometry of the two gauge-transformed Fourier axes explicit through Bessel functions. This provides a common framework for the spectral and dynamical questions addressed here. For the specified covariant family, the exact Bessel representation yields universal scalar ergodicity, explicit Poincar\'e inequalities and entire Fredholm determinants. The associated tracial quantum Markov semigroup has scalar fixed points and relaxes exponentially in $L^2$ for every real parameter pair. The gap is uniform on bounded parameter sets and, at each fixed rational deformation, on the whole covariant parameter plane. These assertions concern the given inner connections rather than arbitrary perturbations.

The large-parameter results distinguish arithmetic and scaling effects. Rational deformation admits an exact finite-rank reduction and explicit parity-dependent limiting singular values. At fixed irrational deformation the anisotropic trace-norm limit leads instead to a diagonal spectral law with an elliptic-integral density. Strong convergence of the rescaled densities identifies the higher moments and the macroscopic ordered eigenvalue profile, while the quantitative Diophantine bounds specify sufficient conditions for simultaneous anisotropic growth. The rational joint limits and the irrational anisotropic limits are distinct statements with distinct hypotheses.

Balanced commutative scaling provides a further mechanism. The shear representation gives compactness and strict contractivity of the limiting overlap for every real coupling, including the critical and supercritical regimes. The uniform estimates for turning regions, discrete phase cancellation, and the control of intermediate and macroscopic frequency tails establish convergence in every fixed Schatten class of order greater than two. In particular, all fixed Gram spectral moments of order greater than one converge, even though the first moment diverges at and above the Hilbert--Schmidt threshold. The ordinary determinant then vanishes, while the regularized determinant has a strictly positive limit. At the same time the gap satisfies the lower bound in \eqref{eq:coupled-gap-lower}. The threshold therefore separates two summability regimes, not two regimes of ergodicity or spectral stability.

Several questions remain distinct from these conclusions. The balanced large-parameter limit at fixed irrational deformation is not settled by the coupled commutative theorem. The optimal rates of convergence and the endpoint singular-value asymptotics remain to be determined, and no uniformity as the Schatten exponent decreases to two is asserted. The gap estimate is a lower bound rather than an exact asymptotic formula. Extensions to more general inner connections would require additional control of the directional kernels and their overlaps. These limitations delineate the scope of the present results and indicate where further spectral analysis is needed.

\section*{Acknowledgments}
The author acknowledges the scientific environment of the International
Chair in Mathematical Physics and Applications (ICMPA--UNESCO Chair),
University of Abomey-Calavi.

\section*{Author Declarations}
\noindent\textbf{Funding.} No specific funding was received for this research.

\noindent\textbf{Conflict of Interest.} The author declares no conflicts of interest.

\noindent\textbf{Author Contributions.} Mahouton Norbert Hounkonnou is the sole author and assumes responsibility for the mathematical content and final manuscript.

\noindent\textbf{Data Availability.} No empirical research datasets were generated or analyzed.

\noindent\textbf{Use of Generative Artificial Intelligence.} ChatGPT (OpenAI) assisted with language editing, organization of the manuscript, and exploratory mathematical reasoning. The author has reviewed the scientific content and assumes full responsibility for the mathematical statements, proofs, and references presented in this work. 

%

\end{document}